\documentclass[11pt,a4paper]{article}

\usepackage[utf8]{inputenc}
\usepackage[T1]{fontenc}
\usepackage{lmodern}
\usepackage{amsmath,amssymb,amsfonts}
\usepackage{graphicx}
\usepackage{booktabs}
\usepackage{longtable}
\usepackage{multirow}
\usepackage{tabularx}
\usepackage{threeparttable}
\usepackage[table]{xcolor}
\usepackage{microtype}
\usepackage[labelfont=bf]{caption}
\usepackage{subcaption}
\usepackage{enumitem}
\usepackage{titlesec}
\usepackage{appendix}
\usepackage{float}
\usepackage{array}
\usepackage{needspace}
\usepackage[section]{placeins}
\usepackage[round]{natbib}
\usepackage{url}
\usepackage{hyperref}

\providecommand{\bysame}{\leavevmode\hbox to 3em{\hrulefill}\thinspace}
\newcolumntype{L}{>{\raggedright\arraybackslash}X}

\counterwithin{figure}{section}
\counterwithin{table}{section}

\usepackage[margin=1in]{geometry}
\usepackage{setspace}
\hypersetup{
    colorlinks=true,
    linkcolor=blue!80!black,
    citecolor=blue!80!black,
    urlcolor=blue!70!black,
    pdftitle={Useful, Ubiquitous, Uneven: Findings from Google's AI \& Economy ATLAS 2.0},
    pdfauthor={Rossi Abi-Rafeh, Zanna Iscenko et al.}
}

\makeatletter
\g@addto@macro{\UrlBreaks}{\do\_\do\-\do\/\do\.\do\=\do\?}
\makeatother

\newcommand{\abreveacute}{%
  \leavevmode\vbox{\offinterlineskip\ialign{\hfil##\hfil\cr
    \hidewidth\'\relax\hidewidth\cr
    \noalign{\vskip-1.15ex}\u{a}\cr}}%
}

\newcommand{\fignotes}[1]{%
  \par\vspace{0.2cm}%
  \noindent\parbox{\textwidth}{\setstretch{1.0}\footnotesize \textit{Notes:} #1}%
}

\newcommand{\glosstarget}[2]{\raisebox{\ht\strutbox}[0pt][0pt]{\hypertarget{gloss:#1}{}}#2}
\newcommand{\glossterm}[2]{\hyperref[app:glossary]{\textit{#2}}}

\title{%
    \textbf{%
    \Large Useful, Ubiquitous, Uneven: \\[0.2em]
    Findings from Google's AI 
    \& Economy ATLAS 2.0\thanks{We extend our sincere thanks to Diane Coyle (University of Cambridge), Michael Spence (Stanford University), and David Autor (MIT) for their invaluable guidance and review. We are also grateful to the following contributors who made this report possible: Alon Halevy, Preston McAfee, Dave Hotchkiss, Andrew Kim, and Michael Pisa.}%
    }%
    \vspace{-0.5em}%
}

\author{%
    \fontsize{10.5pt}{13pt}\selectfont
    \begin{tabular}{c c c}
        Rossi Abi-Rafeh$^{1,}$\thanks{Corresponding authors. Emails: \href{mailto:drrossi@google.com}{drrossi@google.com}, \href{mailto:zannai@google.com}{zannai@google.com}} & Guillaume Aimard$^1$ & Yiyuan Chen$^1$ \\
        Mihai Codreanu$^1$ & Zanna Iscenko$^{1,\dagger}$ & Joseph Levine$^2$ \\
        Shree Pandya$^1$ & Vivek Sampathkumar$^1$ & Scott Strand$^1$ \\
        Jacob Light$^3$ & Natalia Ordaz Reynoso$^1$ & Arthur Turrell$^1$ \\
        Daniel Rock$^1$ & Anu Madgavkar$^1$ & Fabien Curto Millet$^1$ \\
        & James Manyika$^1$ & \\
    \end{tabular} \\[0.6em]
    \fontsize{9.5pt}{12pt}\selectfont
    $^1$Google, AI \& Economy Program \quad $^2$Google DeepMind \quad $^3$Stanford University, Hoover Institution
}

\date{\normalsize December 2026}

\begin{document}

\maketitle
\vspace{-1.0em}

\begin{abstract}
\noindent This paper presents Google's AI \& Economy ATLAS 2.0 (Activity, Task, Landscape, and Adoption Study). Using privacy-preserving methods, we analyze 60 million de-identified interactions, four times the scale of ATLAS 1.0, from the Gemini App, Google AI Mode, and Gemini API across 151 countries. We find that AI diffusion remains broad but shallow: at work, AI touches most jobs, but rarely most of a job. Just 250 of 2,083 O*NET detailed work activities generate 73\% of work-related AI usage. They appear in 78\% of occupations, yet cover at least half of a job's activities in only 11\% of jobs. Nine in ten consumer conversations happen outside work, with growing productive household use. We also present new findings on international and subnational diffusion, and on the use of AI for adult learning. Over 90\% of cross-country differences in conversational AI usage per capita reflect weekly users per capita (AI reach), rather than conversations per user (AI depth). Controlling for Internet access reduces the AI reach gap between the top and bottom 20\% of countries from 26x to 7x.
Globally, young adults aged 18--34 adopt AI at twice the per capita rate of adults aged 45--64, and up to more than three times the rate in lower-adoption countries. Within the US and Europe, subnational gaps in AI reach are smaller: urban areas average 1.3 to 1.7x as many weekly users per capita as rural areas, and work-related AI usage mirrors local economic activity. Finally, over 70\% of US adult learning and education queries involve self-directed learning rather than formal coursework, particularly around languages and history.
\end{abstract}
\clearpage

\section*{Executive Summary}
\label{sec:exec_summary}
The early stages of a technological revolution rarely reveal themselves all at once; they unfold like a kaleidoscope, where each turn uncovers a new aspect of the puzzle. When we released the Google AI \& Economy Activity, Task, Landscape, and Adoption Study (\glossterm{atlas}{ATLAS}\footnote{AI \& Economy Activity, Task, Landscape, and Adoption Study; Key technical terms and acronyms used in this report are defined in Appendix~\ref{app:glossary}: Glossary of Key Terms in ATLAS 2.0 and italicized the first time they appear.}) 1.0 report in July 2026, its large-scale de-identified AI product telemetry data revealed a striking early picture: \glossterm{conv_ai}{conversational AI} was spreading widely across jobs and daily life, yet remaining shallow within most occupations and steeply unequal across countries. Key questions remained. Why can AI usage for work touch most jobs without deeply changing them? What does productive AI adoption look like beyond work? Why do stark cross-country adoption gaps persist? And how is this landscape evolving over time?

ATLAS 2.0, the largest dataset on AI use in work and daily life at the time of writing, provides new insights on these open questions. The dataset draws on 60 million de-identified interactions from the Gemini App, \glossterm{aim}{Google AI Mode in Search}, and the Gemini API in September 2026, a fourfold increase over ATLAS 1.0. We introduce three new analytical scopes. First, we map work interactions to \glossterm{onet}{O*NET} work activities and international occupational classifications to trace shared activities across job boundaries and compare AI use against national employment worldwide. Second, we add privacy-preserving age-bracket data for adult users, and \glossterm{subnational_regions}{sub-national} data across all 50 US states, over 1,400 European regions, and provinces in more than 80 economies. Third, we develop a classifier, adopting the academic subject taxonomy from \citet{light2026exposed}, to analyze adult lifelong learning. Because ATLAS is an ongoing study, we also retain the core lenses of our first report, mapping AI interactions from 151 countries to work occupations, and time-use activities outside of work.

We view the contours of AI diffusion in higher resolution now: the technology is remarkably ubiquitous and useful to people's economic and personal priorities, yet its diffusion remains uneven. People across the global workforce are using it, led by younger adults and \glossterm{white_collar}{white-collar} professionals, but also extending into manual workers. Users everywhere are adapting AI to local needs, shaped by regional economic activities, personal learning, and everyday household tasks. Yet, work-related usage remains concentrated in a handful of cognitive activities that, while common across most occupations, rarely represent more than a thin slice of any of them. Furthermore, Internet availability and affordability constrain access in many parts of the world, even as those who do adopt AI show comparable levels of usage regardless of where they are. Ultimately, AI's diffusion seems linked to improvements in infrastructure in the younger developing world and further expansion of applications to a broader range of tasks, including those in physical, manual, and interpersonal work.

Fourteen findings organize this picture by two broad areas: What held steady and what changed since ATLAS 1.0; and new insights in ATLAS 2.0 leveraging our new lenses.

\textbf{\textit{What held steady and what changed since ATLAS 1.0:}} \textit{Reinforcing our earlier findings on work and household usage of AI.}

\textit{In work:}

\textbf{1. Work-related AI use broadens.} We observe meaningful AI usage in the majority of occupations, representing more than 90\% of global employment and 95\% of US employment. On a like-for-like basis, this is a 3.4 percentage point increase from ATLAS 1.0. The top 10\% of occupations with the highest AI use per worker, including software developers, now make up a smaller share of all work conversations as other jobs catch up (63\% of global work AI use, down from 69\% in ATLAS 1.0). Together, these trends point to steady diffusion rather than sudden, wholesale upheaval.

\textbf{2. Work-related AI use remains shallow, and concentrated in a small set of ubiquitous cognitive activities.} Nearly three-quarters of all work-related AI use concentrates in just 250 \glossterm{onet_work_activities}{detailed work activities (DWAs)} out of more than 2,000 in the O*NET workplace taxonomy, such as writing administrative or regulatory documents, creating visual materials, or analyzing data. From this new lens, we see again the \glossterm{broad_shallow}{broad and shallow} finding from ATLAS 1.0: although nearly 80\% of occupations involve at least one of these ubiquitous activities, they cover at least half of a job's activities in only 11\% of jobs.

\textbf{3. AI usage is concentrated in white-collar roles but by no means restricted to them.} White-collar roles, including professionals, technicians, and clerical workers, still generate around 90\% of work-related AI usage both in the US and globally. Yet, echoing the ATLAS 1.0 findings, ATLAS 2.0 shows that AI is reaching beyond the office into hands-on work: physical and manual occupations generate just under 10\% of global work-related AI conversations. This adoption is led by skilled trades including electricians, plumbers, carpenters, and mechanics who are using AI to complement their hands-on work (e.g., diagnosing faults, verifying part specs and safety codes, and drafting maintenance reports). However, \glossterm{blue_collar}{blue-collar roles} continue to be under-represented in AI use as they make up nearly 60\% of global employment.

\textit{In the household:}

\textbf{4. Beyond work, AI use remains deeply embedded in everyday life and is shifting toward productive household tasks.} Echoing ATLAS 1.0, nine in ten AI conversations involve pursuits outside of work, with learning remaining the second-largest category globally at 16.9\% of all AI conversations, behind only leisure and well ahead of work (9.7\%). Within non-work use, \glossterm{productive_household}{productive household tasks} rose from an average of 19.2\% to 24.2\% across most countries between April and September 2026. These tasks are economically valuable activities a household could pay someone else to perform, and span household management, DIY repair, and researching purchases. This suggests that people are finding practical utility in AI beyond novelty or simple experimentation.

\textbf{5. Tasks relating to government and civic services, along with financial, healthcare, and legal services, are over-represented in AI use.} A majority of these interactions take place outside weekday 9-to-5 hours, potentially extending access to these services. The share of AI conversations Americans dedicated to government and civic tasks rose between April and September 2026, reaching 25 times the share of time they report spending on these tasks in survey data, up from 20 times in ATLAS 1.0. These government-related conversations split roughly equally between three categories: taxes, licenses, and fees; civic obligations and participation; and social services (such as Social Security, Medicaid, and SNAP). Overall time spent on such tasks is modest, but the disproportionately high use of AI suggests people are leaning on it as an on-demand guide for these infrequent but consequential and high-friction needs.

\textit{Globally:}

\textbf{6. National adoption levels still vary almost one-for-one with wealth, with consistent regional outperformers.} Across countries, a 1\% increase in GDP per capita is associated with approximately a 1\% increase in per capita AI usage, close to 0.9\% in ATLAS 1.0. Yet, as in ATLAS 1.0, outperformers in Latin America and the Middle East adopt AI well above what their national income predicts.

\textbf{\textit{New insights in ATLAS 2.0:}} \textit{Granular light on the global, local, and demographic dimensions of AI usage.}

\textbf{Patterns and determinants of global diffusion:}

\textbf{7. Conversational AI is reaching mainstream adoption across most countries.} Nearly 100 countries in ATLAS 2.0 have crossed the 16\% of adult-population adoption threshold, the point marking the start of \glossterm{rogers}{early majority} adoption in Everett Rogers' diffusion of innovations model \citep{rogers1962diffusion}. All OECD countries far exceed this threshold (with a median of 43\% adult adoption), alongside many non-OECD economies, and regional standouts like Brazil, Uruguay, the United Arab Emirates, and Saudi Arabia. However, many populous economies, spanning most of Sub-Saharan Africa and parts of South Asia, remain below 16\% in a conservative estimate.

\textbf{8. Adopters use AI at similar rates no matter which country they are in; the disparity between countries in their AI adoption is largely due to the gap in AI's reach into the population.} Over 90\% of cross-country disparity in AI use comes from differences in the number of weekly users per capita (\glossterm{adoption_reach}{AI reach}), which is 26 times higher in the top fifth of countries than the bottom fifth; whereas among people who adopt AI, weekly \glossterm{adoption_depth}{conversation depth} differs by just 1.3 times across those quintiles. This stands in contrast with other modern technologies like mobile broadband, where subscribers in high-income countries today consume roughly 8 times more data per month than their low-income peers.

\textbf{9. Internet access and cost are a constraint on AI's reach.} When we look only at Internet users rather than the whole population, the AI reach gap between \glossterm{high_low_adoption}{high- and low-adoption countries} falls from 26 to 7 times. In the low-adoption countries (the bottom fifth), only 28\% of residents are online, versus 92\% in the top fifth, and basic mobile data costs 7\% of monthly income, versus under 0.5\% at the top. Part of the remaining gap comes down to domestic job mix: countries with more office workers see higher overall AI use, suggesting that expanding affordable connectivity and further adapting AI to manual occupations together can reduce the divide.

\textbf{The demographics of AI users:}

\textbf{10. Young adults lead in AI usage everywhere, and even more so in low-adoption countries.} Globally, adults aged 18 to 34 adopt AI at twice the per capita rate of adults aged 45 to 64, up to more than three times in lower-adoption countries. Because low-adoption countries are younger on average, this offers an opportunity to narrow diffusion gaps over time if generational adoption habits persist, especially if connectivity improves in parallel.

\textbf{11. The rural-urban AI adoption gap is surprisingly modest where Internet access is widely available.} In the US and European sub-national regions with generally high Internet connectivity, rural areas are similar to urban centers in depth of AI adoption (conversations per AI user) and are only modestly lagging behind in terms of AI adoption reach (weekly active users per capita), with urban-to-rural reach ratios of 1.3 times across US states and 1.7 times across European regions on a population-weighted basis. However, in low-income countries, where rural Internet access is sparse, around two-thirds of active users concentrate around the single largest metropolitan area within each country.

\textbf{Usage patterns based on local adaptation and personal interest:}

\textbf{12. Globally, AI usage for work reflects specifics of regional and local economic activities.} Rural European regions devote nearly 1.3 times as large a share of work-related AI conversations to farming, construction, repair, and manufacturing as urban centers (9.6\% versus 7.6\% of work AI conversations), led by farming, fishing, and forestry at 2.7 times the urban share. Similarly, petroleum and geological engineering work conversations are 10 times more common than the global average in oil, gas, and mining regions like Western Australia, Alberta, and Antofagasta, while hospitality tasks appear up to 6 times more often in tourism hubs like Phuket, Bali, and Algarve. AI helps knowledge and expertise transcend borders, but human users tend to apply it to things that matter to their local lives and livelihoods.

\textbf{13. Device type shapes how people use AI, with multimodality facilitating use beyond typed English text.} Globally, AI conversations on computers are 4 times as likely to be work-related as those on mobile phones, signalling more friction for work adoption in mobile-first economies where fewer households own a computer. On phones, \glossterm{multimodal}{multimodal} tools may be easing text-entry and script frictions: outside the OECD, mobile users rely 1.2 times more on image uploads and 1.3 times more on multimodal prompts than OECD users, with an additional lift in economies using non-Latin scripts.

\textbf{14. AI acts as an on-demand informal tutor for adults learning out of personal interest, where the alternative is often no tutor at all.} A new deep dive into US adult Gemini App users reveals that 70\% of learning and education conversations are driven by personal interest rather than \glossterm{coursework_vs_personal}{formal coursework}. Using AI for personal-interest learning skews toward languages and the humanities, led by foreign languages (17\% of personal-interest learning conversations), English as a second language, and history, whereas formal coursework concentrates in quantitative subjects, led by mathematics (24\% of formal coursework conversations, more than four times its share of US college enrollments).

We acknowledge that these findings---while produced on the best effort basis with the available information---may evolve over time, as the AI technology, its use, our ability to measure its impacts, and the scope of our data improve. In particular, the methodological limitations highlighted in the original ATLAS 1.0 still apply to the current report. The ATLAS 2.0 dataset does not include many of Google's AI-enabled products, including those with billions of users, such as Google Workspace, Google Translate, and AI Overviews. Enterprise API \glossterm{ai_surfaces}{surfaces} and agentic coding tools are also currently excluded from this report, although we have already started to integrate agentic telemetry data in topic-specific research, for instance our \textit{AI in Science: Early Insights} \citep{codreanu2026science}. As a result, we cannot offer a fully comprehensive picture of all AI use in the economy in ATLAS 2.0. We also are only able to study what people do with AI in the included products, not the ultimate outcome of those interactions, such as the amount of time saved or degree of quality improvement. Finally, the extension of our sample to 60 million interactions from 15 million in the original report, while bringing considerable benefits in terms of granularity of analysis, has made certain metrics from the original report that are very sensitive to sample size---most notably occupational AI task saturation---not comparable over time, necessitating new, more robust, measurement approaches. As ATLAS is an ongoing research initiative, we will be continuing to work on addressing these methodological limitations and sample coverage gaps in the future.

The rest of the report is structured as follows. Section~\ref{sec:data_methods} describes the dataset, taxonomies, limitations, and privacy safeguards. Section~\ref{sec:work_household} examines AI usage at work and at home. Section~\ref{sec:international} analyzes international reach, depth, access, affordability, \glossterm{task_fit}{task fit}, and age. Section~\ref{sec:subnational} maps sub-national diffusion and local specialization. Section~\ref{sec:education} explores adult lifelong learning and formal coursework. Section~\ref{sec:discussion} concludes.

\section{Data and Methods}
\label{sec:data_methods}
\textbf{In this report, we present findings from the largest global sample of AI interactions, at the time of writing to our knowledge.} ATLAS 2.0 is more than four times larger than ATLAS 1.0: it spans 60,311,896 AI interactions across four-week samples per surface, including 46,274,504 conversations from the Gemini App and AI Mode (from August 29 to September 25, 2026) and 14,037,392 developer API calls from the Gemini API (from September 12 to October 9, 2026). Expanding the dataset to this scale lets us look more deeply into how AI use is spreading across the global economy. Specifically, we can now measure AI use not only across 151 countries, but also more granularly at the sub-national level: 50 US states, over 1,400 European regions, and provinces in more than 80 economies. This level of granularity also enables us to explore AI usage within specific activities in more detail, as well as provide demographic insights (e.g., by age group).

\begin{figure}[htbp]
  \centering
  \caption{ATLAS 2.0 is 4 times larger than ATLAS 1.0}
  \includegraphics[width=0.88\textwidth,height=0.40\textheight,keepaspectratio]{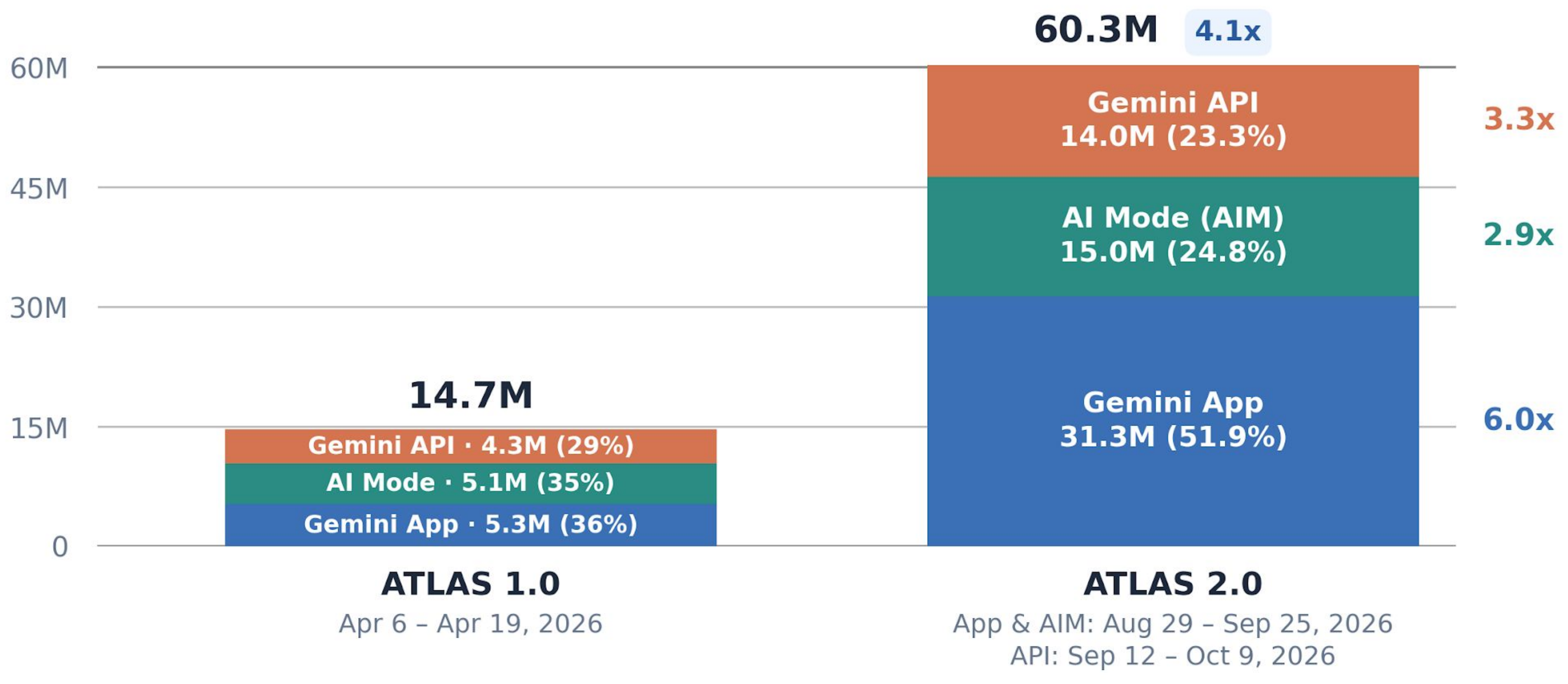}
  \label{fig:1_1}
  \fignotes{ATLAS 1.0 and 2.0 dataset compositions. We report unweighted sampled AI interactions by surface, after privacy filtering. Surface proportions do not reflect underlying product traffic shares. Empirical analyses apply country/region-surface representation weights.}
\end{figure}

The analyses presented in this paper and the ATLAS 2.0 dataset rely on the methods, classifiers, and the fully automated privacy-preserving data processing pipeline established in ATLAS 1.0. These are described in \citet{iscenko2026atlas}, which presents the data preparation and classification steps in full, along with a discussion of our approach to privacy and data governance. In this section, we describe how the underlying observational sample has expanded and how its composition has changed relative to \citet{iscenko2026atlas}; we also detail the new classification methods that we have developed.

\subsection{Data Sampling and Surface Coverage}
We draw weekly samples of active users and their conversations from three distinct Google AI products (also referred to as ``surfaces''): the Gemini App, Google AI Mode in Search, and the Gemini API. On the Gemini App, we analyze web and mobile conversations from signed-in accounts. On Google AI Mode in Search, we expand the scope of our coverage to now include signed-in Google users, as well as web users who are not signed in, giving us a more complete picture of how people use conversational AI inside Google Search. On the Gemini API, we analyze direct API calls and Google AI Studio interactions. As in ATLAS 1.0 \citep{iscenko2026atlas}, we do not currently cover enterprise Google Workspace accounts, Google Cloud Vertex AI, enterprise Gemini API, or NotebookLM.

\subsection{Classification and Clustering}
Our classification and clustering approach builds on the steps described in \citet{iscenko2026atlas} to summarize and structure AI interactions. First, an automated pipeline removes Personally Identifiable Information (PII) from all sampled AI conversations. Second, a top-level classifier separates AI conversations related to tasks performed at work, from personal activities (non-work), and writes a short task or activity-focused summary of each conversation. Third, we use \glossterm{octo}{Observation Clustering and Taxonomy Organisation (OCTO)}, a semantic clustering and taxonomy-mapping tool developed by Google DeepMind, to group similar summaries within work and non-work into clusters and match them to a taxonomy. The choice of taxonomy is different for work and non-work clusters: OCTO maps work clusters to the O*NET 30.2 task and O*NET-SOC occupation taxonomies, and non-work clusters to the 2024 \glossterm{atus}{American Time Use Survey} catalog \citep{bls_atus_lexicon_2024}.

\subsection{New Mappings}
We highlight four new mappings used for the analyses presented in this report:

\textbf{(1) To compare work-related AI usage against global and national employment figures, we map six-digit US SOC occupations to the International Labour Organization's International Standard Classification of Occupations (\glossterm{isco}{ISCO-08}).} The ISCO covers 433 civilian occupation groups linked to \glossterm{ilostat}{ILOSTAT} employment and wage records across more than 100 countries. We use the official US Bureau of Labor Statistics crosswalk \citep{bls2012isco, bls2017soc} to do the mapping, along with two assumptions. First, when a US occupation maps to multiple ISCO groups, we divide its AI usage equally across matched groups before aggregating,\footnote{This simplifying assumption should not have a material impact on the reported results. Over 85\% of US occupations map directly to a two-digit ISCO group. Weighting the remainders by employment instead of splitting them equally moves the white-collar share by less than one percentage point.} and second, we assume that matched occupation groups perform comparable core tasks across countries. Because ILOSTAT national surveys vary in year and coverage, when aggregating across countries we first compute within-country occupational shares from each country's latest ILOSTAT survey \citep{ilo2025ilostat} and then scale them by 2025 national employment (ages 15+) derived from World Bank World Development Indicators\footnote{Authors' calculations based on the World Bank's World Development Indicators. For each economy, the estimated number of employed people aged 15 and over in 2025 was calculated by multiplying the 2025 employment-to-population ratio for that age group (an ILO modelled estimate, expressed as a proportion) by the sum of the 2025 populations aged 15--64 and 65 and over.} \citep{worldbank2025wdi}.

\textbf{(2) We incorporate the O*NET Work Activities taxonomy, in line with \citet{massenkoff2026labor}, \citet{tomlinson2025working}, and \citet{chatterji2026organizations}.} AI usage for work can diffuse through narrow work activities specific to certain occupations, or through work activities broadly shared across occupations. To better describe this diffusion, we include this new mapping. O*NET tasks at the most granular level are some 19,000+ occupation-specific duties performed in a specific job. For example, ``Develop and execute software test plans'' for a software developer, ``Write press releases or other media communications to promote clients'' for a public relations specialist, or ``Write advertising material for use by publication, broadcast, or Internet media to promote the sale of goods and services'' for a writer or author. On the other hand, Work Activities form a hierarchy of general (41 GWA), intermediate (332 IWA), and detailed (2,000+ DWA) activities that can span multiple O*NET occupations. For instance, the occupation-specific tasks above roll up into DWAs such as ``Test software performance'' or ``Write advertising or promotional material,'' while broader IWAs capture economy-wide functions like ``Analyze business or financial data'' or ``Create visual designs or displays.'' We use the official crosswalks to map O*NET tasks to DWAs, splitting quantities equally when a task maps to multiple DWAs.

\textbf{(3) Outside of work, beyond mapping AI conversation clusters to categories from the American Time Use Survey \citep{iscenko2026atlas}, we also zoom into the Education category in particular to examine how adults use AI for learning.} Following the ATUS Education sub-categories, ATLAS 2.0 separates formal coursework (for a degree, certificate, or license, as defined by ATUS) from self-directed learning for personal interest. To see which subjects people study, we match these education task clusters to a taxonomy of 171 academic sub-disciplines constructed by \citet{light2024student, light2026exposed} from course catalogs and schedules across more than 1,000 US two- and four-year colleges and universities. We then compare AI conversation shares in both coursework and personal-interest learning against \citeauthor{light2026exposed}'s (\citeyear{light2026exposed}) US course enrollment shares from the same dataset, to observe which fields are over- or under-represented in our data.

\textbf{(4) Geographically, we also map AI use to states, provinces, and local regions so we can compare how adoption spreads within individual countries.} This regional view covers first-level states and provinces across 87 economies, all 50 US states, and 1,445 European regions at the Eurostat NUTS2 and NUTS3 levels---allowing us to compare major capital cities, industrial and tourist hubs, and rural communities.

\subsection{Scope and Limitations}
The findings in this report are subject to several limitations.

\textbf{First, ATLAS 2.0 is based on AI log data, and while this is informative about observed behavior, it cannot alone measure realized or potential outcomes.} Telemetry alone cannot directly capture user intent, productivity outcomes, or gains versus counterfactual approaches to discovering information or getting things done. While survey data can help as an additive ingredient, we do not incorporate survey data in this report. Combining survey instruments with AI behavioral logs \citep[for example, as in][]{codreanu2026science} remains an area of active and ongoing research for our team.

\textbf{Second, ATLAS 2.0 does not cover several Google products and user segments.} Specifically, we do not cover enterprise Google Workspace accounts, Gemini Enterprise, Google Cloud Vertex AI, Paid Gemini API use, AI Overviews, NotebookLM, or agentic use cases. As a result, despite the scale of our sample, corporate and enterprise-level professional AI adoption, as well as youth and formal-schooling usage, may be understated.

\textbf{Third, ATLAS 2.0 relies on automated, probabilistic classification of summaries of clusters of summarized de-identified conversations under fixed statistical taxonomies.} Because the assigned labels are inferred from aggregated conversational content rather than directly observed job titles or worker surveys, every automated classifier carries measurement error. This uncertainty is amplified by mapping open-ended interactions, including emerging AI workflows that potentially blur traditional occupational boundaries, into standardized taxonomies. While our extensive classifier validation in ATLAS 1.0 showed robust performance and approval from human raters across core taxonomy tiers \citep[see][Appendix~B]{iscenko2026atlas}, exact-match accuracy with synthetic ground truth data declined at the most detailed taxonomic tiers (e.g., O*NET task levels). Consequently, highly granular estimates carry more uncertainty than broad trends, motivating our focus on aggregated economic groupings, where possible, to reduce classification noise.

\textbf{Fourth, some of the comparisons between ATLAS 1.0 and ATLAS 2.0 are sensitive to changes in sample scale, surface coverage, and underlying model infrastructure.} Expanding the sample fourfold (from 15 million to 60 million interactions) and incorporating additional Search AI Mode sessions improves the level of granularity possible with the data, but also alters clustering results and pushes more low-volume activities past fixed privacy and materiality thresholds (such as our \glossterm{k_anonymity}{k-anonymity} minimum of 10 unique users). Furthermore, updates to underlying serving checkpoints for the same model (Gemini 3.1 Flash Lite) over time can also shift classification outputs on the margin. These effects are most consequential for granular metrics that depend on specific O*NET task assignments. To reduce the impact of this limitation, comparisons between ATLAS 1.0 and 2.0 focus on metrics at higher levels of aggregation and introduce sample-size adjusted thresholds (see Section~\ref{sec:work_ai}).

\subsection{Privacy}
We protect user privacy at every step so that no individual person or conversation can be identified, following the exact same multi-layered privacy rules detailed in ATLAS 1.0. We automatically strip personal details before summarizing, perform analyses at \glossterm{conv_cluster}{conversation cluster} level and do not analyze activity segments with fewer than 10 unique users. The underlying data processing is fully automated. Original conversation texts are not retained in the final ATLAS dataset, and access to the final data is tightly restricted to a small team of researchers under the oversight of internal Privacy Working Groups.

\section{Work and Household AI Use}
\label{sec:work_household}
\subsection{AI usage for work}
\label{sec:work_ai}
In ATLAS 1.0 \citep{iscenko2026atlas}, we analyzed a sample of roughly 15 million de-identified AI interactions across various Google surfaces. In work-related conversations, we found that AI usage was observed broadly across a variety of occupations but that use was shallow within occupations, and concentrated primarily in white-collar cognitive work.

The findings using the substantially larger sample of ATLAS 2.0 from September 2026 are consistent with the earlier results. Enriching the new data with a standard international occupational taxonomy, we find that work associated with a subset of white-collar occupations is most over-represented in AI usage relative to global employment. We find that AI use generally remains broad but shallow. We observe additional broadening of work-related AI interactions across occupations, but usage is predominantly concentrated in a narrow subset of work. We also find that usage is not just concentrated in certain tasks within occupations but in cognitive activities involving mental processes and complex technical outputs that are common across, primarily, white-collar work.

\subsubsection*{International occupational usage}
\begin{figure}[htbp]
  \centering
  \caption{Roughly 90\% of work-related AI usage is associated with white-collar roles}
  \includegraphics[width=0.98\textwidth,height=0.50\textheight,keepaspectratio]{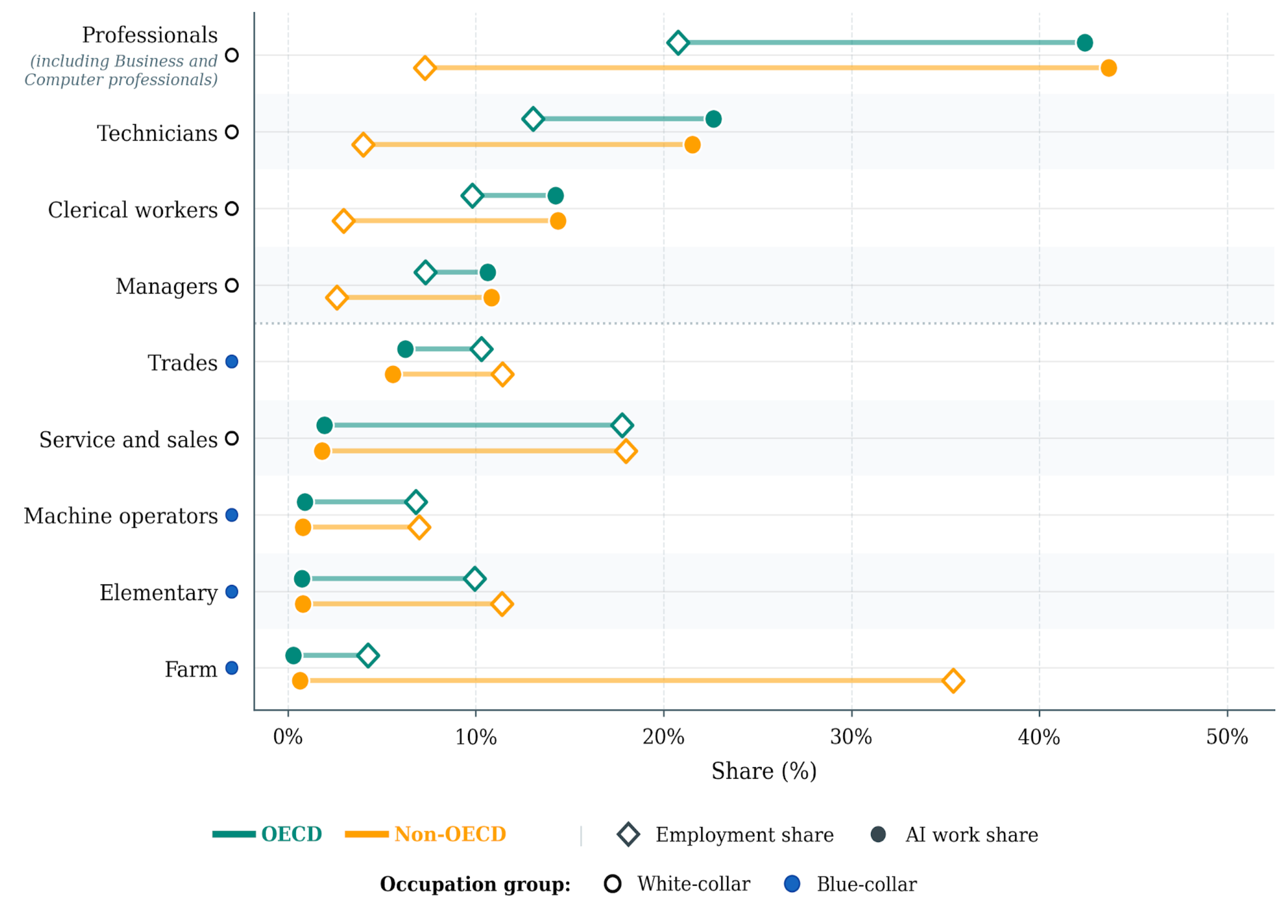}
  \label{fig:2_1}
  \fignotes{This figure compares occupational shares of total employment (hollow diamonds) and AI work interactions (filled circles) for OECD (teal) and Non-OECD (gold) economies. Y-axis dots denote white-collar (ISCO 1--5, white with black outline) and blue-collar (ISCO 6--9, blue) roles following the definition in \citet{eurofound2026ewcs}; the dotted divider separates occupations over-represented in AI usage (ISCO 1--4) from those under-represented (ISCO 5--9). AI work interactions pool Gemini App, AI Mode, and Gemini API, mapped from 6-digit US SOC 2018 to ISCO-08 via the official BLS crosswalk (equal-split weights). Employment shares scale each economy's latest ILOSTAT 2-digit ISCO-08 distribution by World Bank national employment. The nine civilian major groups sum to 100\% (excluding Armed Forces, ISCO 0; merging agricultural laborers, ISCO 92, into Farm), ordered by global AI share.}
\end{figure}

In ATLAS 1.0, we mapped work conversations to US occupation categories (the US Standard Occupational Classification, or SOC). In ATLAS 2.0, we translate those category assignments into the International Labour Organization's global standard (ISCO-08).\footnote{Note that the results using the ISCO-08 international taxonomy in ATLAS 2.0 data are not directly comparable to US SOC results from ATLAS 1.0. US SOC categories do not map one-to-one into ISCO-08. For instance, IT support maps to Technicians, and mathematicians map to Science and Engineering Professionals. The ATLAS 2.0 sample also differs in size and scope to the ATLAS 1.0 sample in the ways described in the Data section.} This extension allows us to compare country-level occupational AI usage with the relevant national employment shares in 135 countries and territories, across OECD countries and non-OECD countries (Figure~\ref{fig:2_1}).

Figure~\ref{fig:2_1} shows that under this new international lens, AI usage is still most common within white-collar occupation groups.\footnote{In defining white-collar occupations, we follow \citet{eurofound2026ewcs} in designating ISCO 1--5 ([1] Managers, [2] Professionals, [3] Technicians and Associate Professionals, [4] Clerical Support Workers, and [5] Service and Sales Workers) as belonging to that group. In the European Working Conditions Survey Overview \citep{eurofound2025ewcs}, Eurofound further divides this group, with ISCO 1--3 assigned as high-skilled white-collar and ISCO 4--5 as low-skilled white-collar. We may cover the topic of AI usage and job market skills in future research, but it is not a focus of this report, so we refrain from making that distinction.} As the figure shows, the over-representation of white-collar work is mainly driven by four occupational groups (ISCO 1--4) associated with more conventional office and knowledge worker jobs: \textit{Professionals} (such as software developers, accountants, financial analysts, and marketing specialists), \textit{Technicians} (such as lab and IT support technicians, executive secretaries, and commercial sales representatives), \textit{Clerical workers} (such as office clerks, bank tellers, and customer-support agents), and \textit{Managers} (such as administrative and commercial managers and production managers). These four groups dominate AI usage, each representing over 10\% of AI usage volume globally, and are over-represented by roughly three to four times their employment shares. Service and Sales (ISCO 5) is also defined as white-collar in \citet{eurofound2026ewcs}. However, it includes occupations such as waiters, child care workers, and police officers where we do not observe intense AI usage, while more specialized sales or marketing roles are in ISCO 1 or 2.

Within the over-represented occupational groups, there are key subgroups that are particularly over-represented. Among \textit{Professionals}, \textit{Business Professionals} and \textit{Computer Professionals} (such as software developers and systems analysts) capture 13.5\% and 9.5\% of global work-related AI usage, respectively, substantially exceeding their shares of the workforce. Similarly under \textit{Technicians and Associate Professionals}, it is the Business \& administration and Information \& communication roles that are particularly over-represented in associated AI usage. This finding is consistent with \citet{iscenko2026atlas}, where we observed the over-representation of computer and mathematical, business and financial, and design and media roles in our data relative to their US employment shares.

Occupations more associated with physical and manual activities still exhibit substantial, albeit much lower, AI usage, totalling less than 10\% of global work-related AI interaction volume across ISCO groups 6--9. Trades, which spans skilled craft and technical roles such as electricians, plumbers, carpenters, and machinery mechanics, contribute 5.9\% of global work-related AI interactions. Lower shares are observed for global work-related AI interactions associated with Machine operators (such as factory operators, assemblers, and drivers) at 0.9\%, Elementary workers (routine manual roles like cleaners, packers, and construction laborers) at 0.8\%, and Agriculture workers\footnote{We consolidate ISCO farming categories into a single agricultural, or Farm, group because US SOC codes do not separately classify subsistence farming.} at 0.5\%. This finding aligns with \citet{iscenko2026atlas} and \citet{bick2026arapid}, who also document non-trivial AI usage among blue-collar workers. However, relative to employment, physical roles remain largely under-represented: collectively, these four groups account for 56.9\% of global employment, meaning their share of AI usage is less than one-seventh of their share of the global workforce. Service and sales work (including retail, hospitality, and personal care workers) is also heavily under-represented, associated with just 1.9\% of global AI usage for work while accounting for 17.9\% of employment.

Notably, these patterns of white-collar over-representation and manual under-representation hold across developed and developing economies (Figure~\ref{fig:2_1}). Across both OECD and non-OECD countries, the occupation groups \textit{Professionals, Technicians, Clerical Workers, and Managers} generate roughly 90\% of AI work conversations, even as these roles shrink from 51\% of employment in OECD countries to just 17\% in non-OECD countries. The sharpest divergence between usage and employment shares appears with agriculture workers, especially in non-OECD countries, where over a third of workers belong to this category but less than one percent of AI usage is associated with agricultural employment.

\subsubsection*{Broadening usage across occupations but still concentrated}
Next, we turn to an assessment of the breadth of occupations whose tasks we observe in our sample. For this purpose, the more fine-grained categories available in the US SOC taxonomy are more practical, but we will return to the international taxonomy where feasible. Across every metric and taxonomy we consider, we observe slightly more occupational breadth than in \citet{iscenko2026atlas}.\footnote{In addition to usage expanding to additional occupations, this result is in part due to more expansive size and scope of the ATLAS 2.0 sample as well as improved classification allowing us to identify more occupational tasks in the tail of the distribution.}

There are 761 \glossterm{oews}{OEWS} detailed SOC civilian occupations for which we have employment data \citep{bls2025oews}.\footnote{These are aggregated up from the 923 O*NET SOC, excluding ``All Other'' occupations, as described in \citet{iscenko2026atlas}. Results at the title level hold when analysis is carried out with the O*NET SOCs.} In ATLAS 1.0, we defined occupations as having meaningful AI usage if they contained at least 50 distinct users in our data. Using this same threshold, the occupational reach of AI rises from 521 detailed occupations (68.5\%, representing 88.4\% of US employment) in the ATLAS 1.0 sample for April 2026 to 591 occupations (77.7\%, 95.1\% of US employment) in the ATLAS 2.0 sample from September 2026. Not all of this increase reflects behavioural change, however: a larger sample naturally pushes more low-volume occupations past fixed user count thresholds. When we adjust for a larger sample size by scaling the threshold proportionally to the difference in number of users with work-related interactions between the two samples, the number of reached occupations in ATLAS 2.0 is virtually unchanged from the original report at 522 (68.6\%), but the share of US employment they cover rises from 88.4\% to 91.8\%. This small increase could be indicative of new meaningful AI experimentation in some larger-employment occupation groups offsetting smaller occupations that fall below the threshold.\footnote{As a robustness check against threshold-scaling approximations and finite-sample variance, we also estimate ATLAS 2.0 occupation coverage breadth using 100 independent, surface-stratified random subsamples matched to ATLAS 1.0's sample scale and re-evaluated at the original 50-user threshold. On conversational surfaces, we subsample by distinct work users as the threshold is in terms of work users. Because developer API user identifiers differ across editions, we apply ATLAS 1.0's identifier definition consistently to ATLAS 2.0 and scale the API stratum by work-conversation volume. Across the 100 subsamples, global reach averages 523.7 occupations (68.8\%; 95\% interval 68.2\%--69.3\%), covering 91.9\% of US employment (95\% interval 91.2\%--92.2\%), closely matching our threshold-adjusted estimate.}

Using the global ISCO-08 taxonomy and comparing to global employment, we also see broad diffusion and further broadening: global reach at the sample-size-adjusted equivalent of the 50-user threshold increases from 384 of 433 civilian 4-digit unit groups in ATLAS 1.0 to 402 in ATLAS 2.0. This corresponds to an increase from 86.5\% to 92.4\% of global employment in occupations where AI is already meaningfully used somewhere in the world. We believe this extensive reach under ISCO-08 partly reflects that it is a coarser taxonomy than US detailed SOC (433 vs.\ 761 occupations) and relies on a many-to-many crosswalk that can map a single SOC occupation to multiple ISCO unit groups.\footnote{ILOSTAT reports employment at the 2-digit ISCO-08 sub-major group level (40 civilian groups) rather than the 4-digit unit-group level (433 civilian groups). To map our 4-digit global reach into a global employment share without mechanically inflating coverage by pooling users into coarse 2-digit buckets, we multiply each economy's 2-digit employment by the fraction of that 2-digit category's constituent 4-digit unit groups that clear the 50-user threshold globally---implicitly weighting 4-digit unit groups equally within each 2-digit category---and aggregate across economies weighted by total national employment. If using instead directly the coarser 2-digit level, global reach covers all 40 civilian sub-major groups (100\% of global employment in ATLAS 2.0 under both unadjusted and sample-size-adjusted specifications, up from 39 groups and 99.53\% in ATLAS 1.0).}

\begin{figure}[htbp]
  \centering
  \caption{Work-related AI usage is broadening beyond the top user occupations}
  \includegraphics[width=0.98\textwidth,height=0.46\textheight,keepaspectratio]{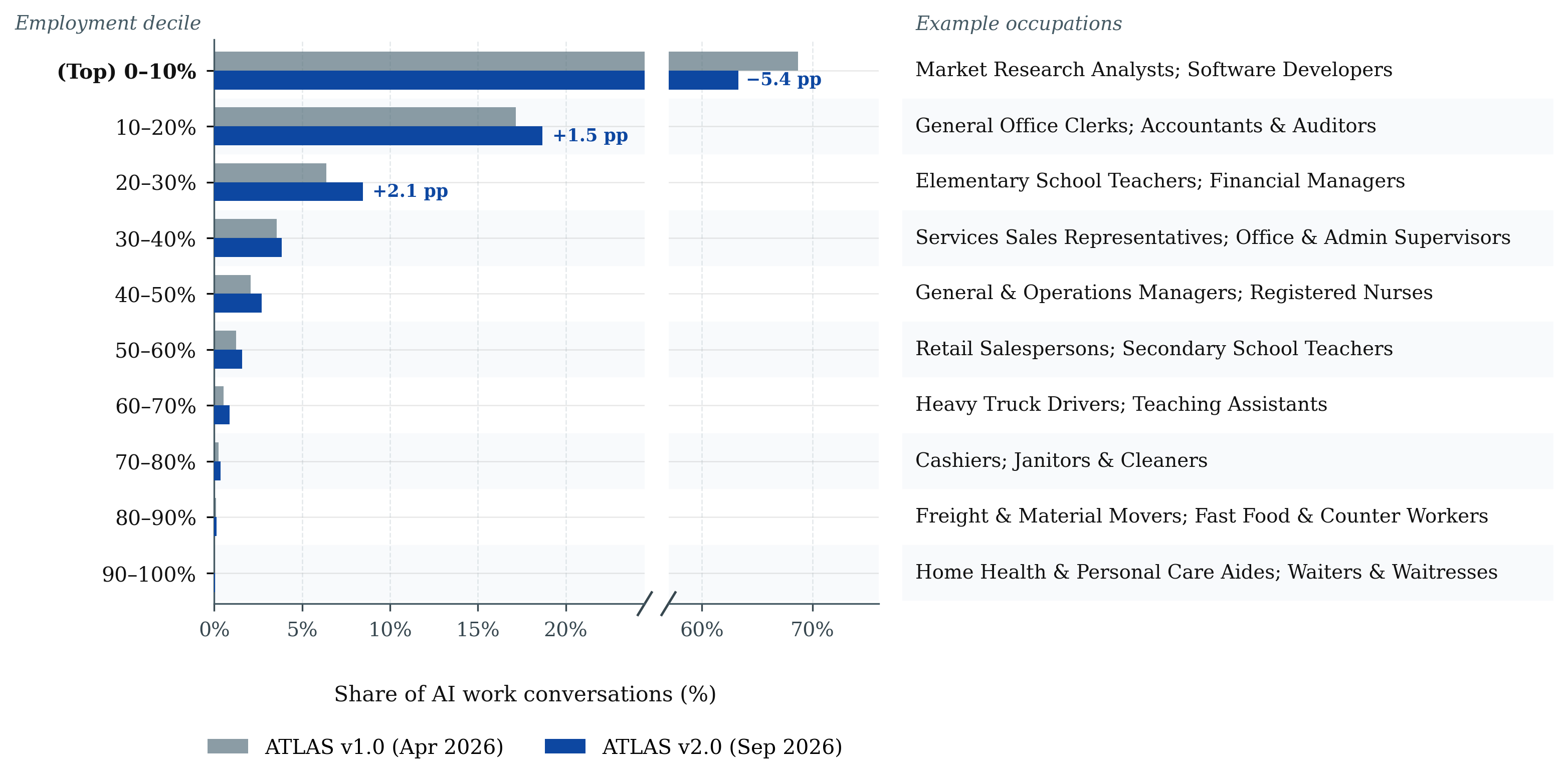}
  \label{fig:2_2}
  \fignotes{Figure~\ref{fig:2_2} shows the share of global pooled work-related AI conversations across equal-sized deciles (10\% slices) of US civilian employment in ATLAS 1.0 (April 2026) (steel gray) and ATLAS 2.0 (September 2026) (navy blue), covering 761 detailed OEWS occupations (148.3 million workers, excluding ``All Other'' and military occupations; \citealp{bls2025oews}). Within each wave, occupations are ranked from highest to lowest AI usage intensity per worker (share of global AI work conversations divided by share of US employment) to form 10\% workforce deciles; example occupations shown on the right reflect the top two occupations by AI conversation volume in each ATLAS 2.0 decile. Top-decile usage fell from 68.7\% to 63.3\% ($-$5.4 percentage points), while every other decile increased and the employment-weighted OEWS Gini declined from 0.812 to 0.778. The same broadening pattern holds when restricting to US-only AI usage, or when weighting by global ISCO-08 employment.}
\end{figure}

Metrics that are less sensitive to sample size changes and instead look at the number of occupations driving the bulk of usage also show a genuine, if slight, broadening. For the top 10\% of occupations based on AI usage volume, we see their share of AI interaction volume drop from 73.13\% to 71.58\% while the share of every other decile increased, indicating that AI usage is broadening. Adjusting for employment shows an even clearer shift: the occupations in the most AI-intensive 10\% of the US workforce drop from 68.7\% to 63.3\% of global AI work conversations while every other workforce decile increases (Figure~\ref{fig:2_2}). The relatively larger drop in the employment-weighted distribution suggests that AI usage volume has spread out of specialized early-adopter roles into occupations that employ a greater share of the workforce, primarily through wider adoption in large occupations that already saw some AI usage previously (such as office clerks, accounting clerks, and school teachers), and new entry in large occupations crossing our sample-size-adjusted threshold for the first time (such as stockers and food preparation workers).

A more formal way to summarize how uneven AI usage is across the workforce in a single number is with a \glossterm{gini}{Gini coefficient}, where 0 means completely equal usage everywhere and 1 means all usage is concentrated in a single occupation. The Gini\footnote{This is a measure of distributional inequality. For the employment weighted version, this is based on the Lorenz curve against the cumulative employment share, with occupations ordered by descending AI usage intensity.} coefficient, calculated such that all occupations contribute equally regardless of size, dropped slightly from 0.833 in the April 2026 ATLAS 1.0 snapshot to 0.820 in the September 2026 ATLAS 2.0. An employment-weighted Gini changed more noticeably from 0.812 to 0.778. In both cases, these values indicate that AI usage is highly unequal, concentrated in certain white-collar occupation categories, but becoming slightly less so between our samples.

The same pattern emerges in the global occupational data. Under the ISCO-08 international taxonomy, the most AI-intensive 10\% of the global workforce (including information and communications technicians and ICT professionals) contributed 62.1\% of AI usage volume in ATLAS 2.0, down from 65.5\% previously. Similarly, the employment-weighted Gini coefficient fell from 0.804 to 0.787.

All of these results are consistent with a slight broadening of usage outside of a core set of early adopting occupations, but still concentrated in knowledge work and white-collar occupations.

\subsubsection*{Work Activities}
A limitation of using O*NET tasks is that they are occupation-specific. As AI diffusion occurs, these tools may first be used for particular activities that are common across various occupations. This may be an informative lens through which to measure the spread of AI. To allow for this, and to increase robustness to internal methodological changes, as well as improving comparability with other AI lab data releases, we connect our task classification to O*NET Work Activities.\footnote{Both ATLAS 1.0 and 2.0 data pipelines rely on Gemini 3.1 Flash Lite, but there has been a change in model endpoints between the two analysis periods. Although the effects are only consequential at the highest level of granularity (tasks), this change, as well as the sample size differences between reports, make it difficult to make precise cross-report comparisons for ATLAS 1.0 metrics that relied critically on specific task assignments (occupational task saturation, share of end-to-end task automation). To increase robustness to these issues, in this report we focus on comparisons based on higher levels of aggregation. However, for the sake of transparency we note that based on our best effort approximations of comparable measures over time, we do not believe that task saturation within occupations or degree of end-to-end automation have increased substantially between ATLAS 1.0 and the current data snapshot. As far as we can measure, AI use remains shallow and collaborative on the task basis.} This approach sheds additional light on the nature of AI diffusion within and across jobs.

First, we find wide AI reach across occupations. We observe AI usage in at least one Detailed Work Activity (DWA) associated with each of the 923 O*NET occupations that have mapped tasks and in 1,858 of 2,083 (89.2\%) DWAs overall.

\begin{figure}[htbp]
  \centering
  \caption{Work-related AI usage is more prevalent in cognitive activities related to mental processes and complex technical output common across the US workforce}
  \includegraphics[width=0.98\textwidth,height=0.48\textheight,keepaspectratio]{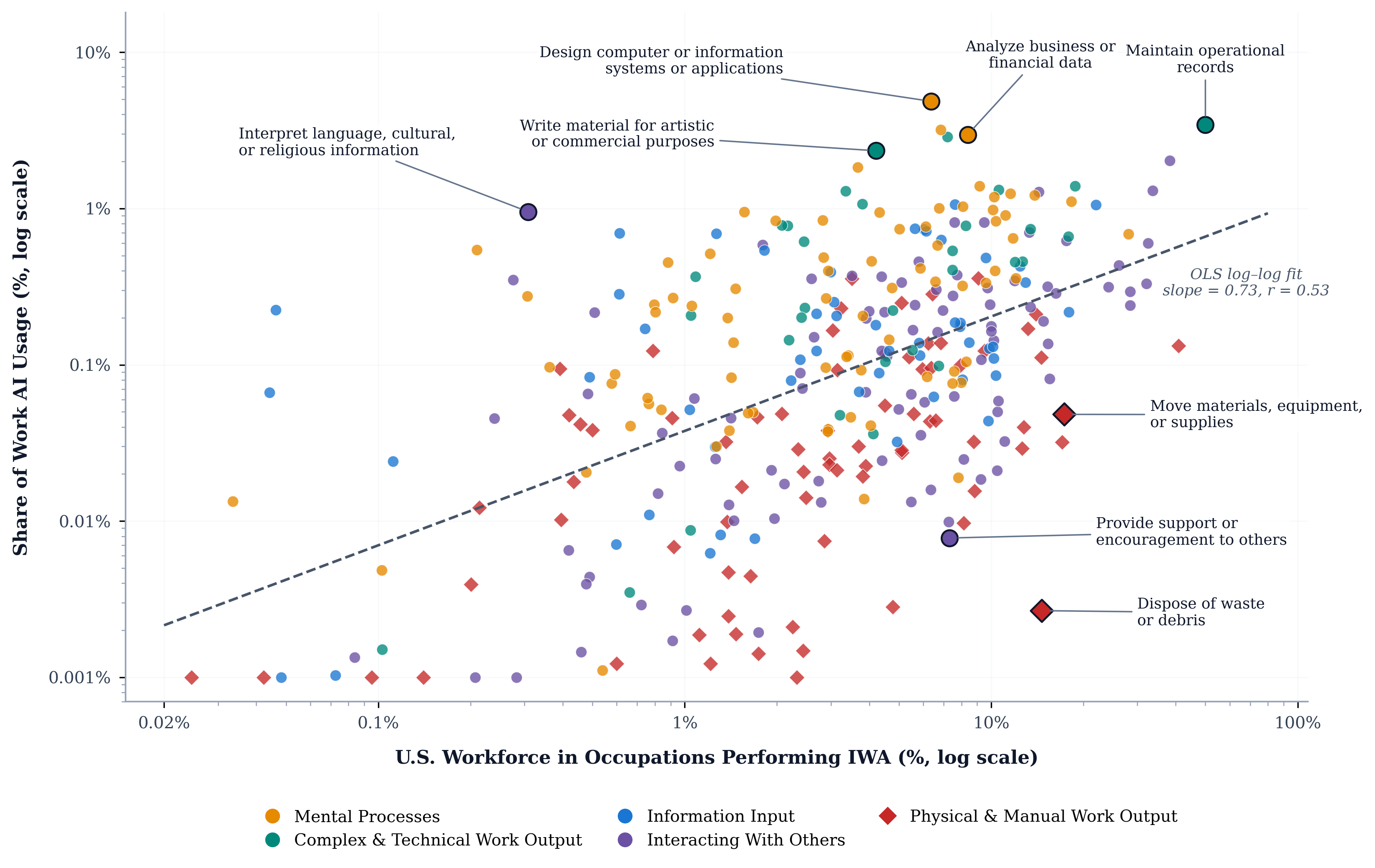}
  \label{fig:2_3}
  \fignotes{Each point represents one of the 331 O*NET 30.2 Intermediate Work Activities (IWAs) linked to US civilian employment (761 detailed OEWS occupations covering 148.3 million workers, excluding ``All Other'' and military occupations; \citealp{bls2025oews}). The horizontal axis shows the share of the US workforce employed in occupations performing at least one task associated with the IWA (log scale); the vertical axis shows each IWA's share of global pooled ATLAS 2.0 work-related AI usage across Gemini App, AI Mode, and Gemini API (log scale, with IWAs below 0.001\% winsorized to that floor). The dashed line plots the OLS log--log fit (slope = 0.73, r = 0.53). Callouts highlight eight illustrative IWAs using their O*NET 30.2 IWA titles. Points are colored by their native O*NET Content Model domain (Mental Processes, Complex \& Technical Work Output, Information Input, Interacting With Others, and Physical \& Manual Work Output in red diamonds).}
\end{figure}

Second, AI usage is particularly prevalent in widely applicable and cross-cutting work activities. The DWAs where we see AI usage are connected to a median of 7 occupations (mean 9.35). By contrast, the 225 DWAs without measurable AI usage are connected to a median of 4 occupations (mean 4.36). This shows that AI usage is currently spread the most to work activities that are common to many different occupations. We see this correlation between AI usage and how ubiquitous an activity is in Figure~\ref{fig:2_3}, which plots IWAs in a scatterplot: each IWA is a dot showing its share of AI usage and the share of US workforce in an occupation that performs this IWA. This shows that AI usage is currently adopted the most in work activities that are ubiquitous, i.e., common to many different occupations.

\begin{figure}[htbp]
  \centering
  \caption{Nearly three-quarters of work AI usage concentrates in just 250 work activities, found in roughly 80\% of occupations}
  \includegraphics[width=0.98\textwidth,height=0.48\textheight,keepaspectratio]{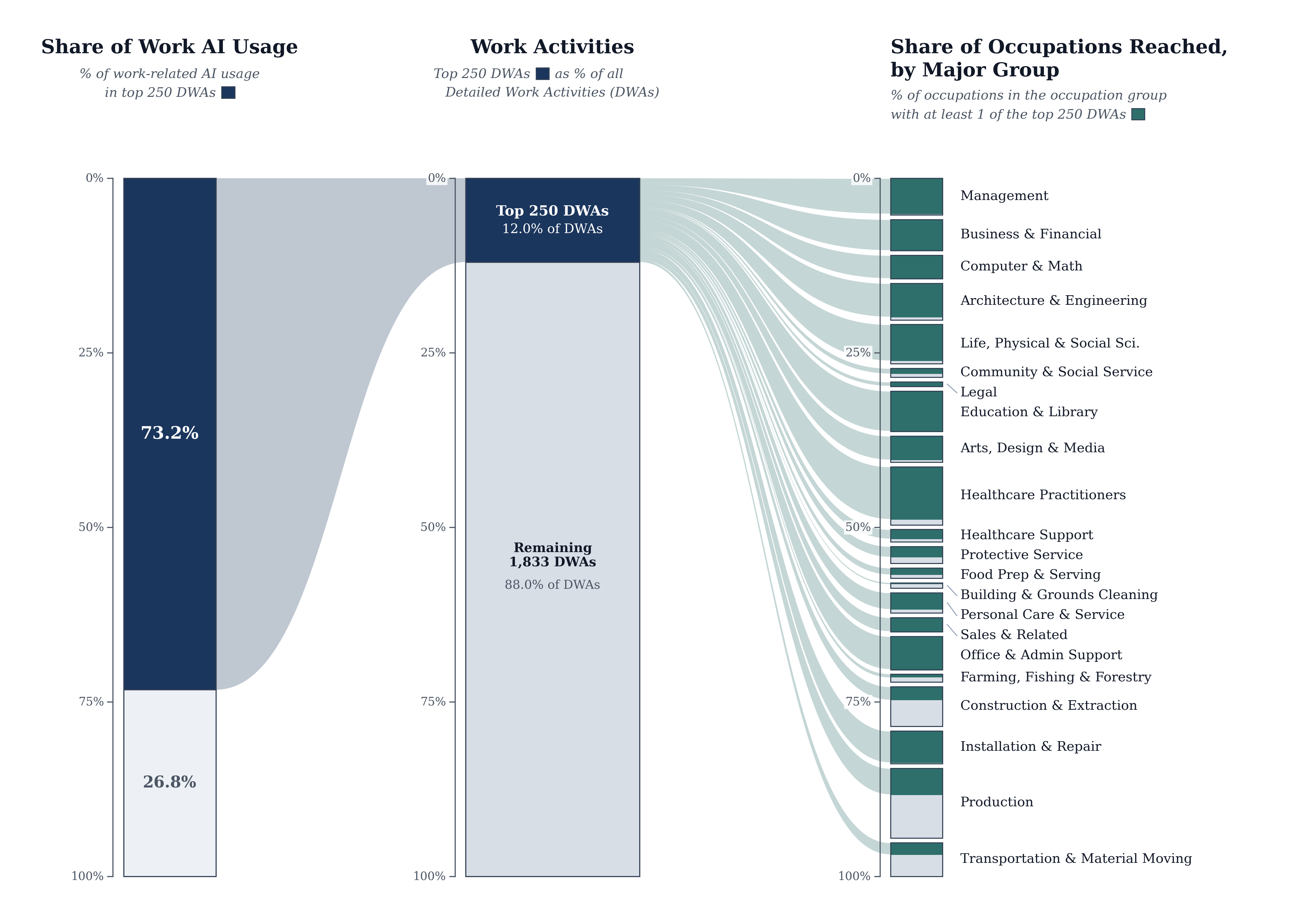}
  \label{fig:2_4}
  \fignotes{This figure connects the top 250 Detailed Work Activities (DWAs) by work-related AI usage (middle bar) to their share of work AI usage (left bar) and the share of occupations performing at least one of these DWAs (right bar). The top 250 DWAs (12.0\% of DWAs) account for 73.2\% of work AI usage (navy) and appear in 78.2\% of all occupations (722 of 923; teal). On the right, each major occupation group box is proportional in height to its share of all 923 O*NET-SOC occupations, split between occupations performing at least one top DWA (teal) and those performing none (grey). Source: ATLAS 2.0 pooled work conversations (AI Mode, Gemini App, and Gemini API) mapped to O*NET 30.2 (2,083 task-linked DWAs across 923 O*NET-SOC occupations).}
\end{figure}

Finally, even though AI usage is broadly connected to most occupations, it is concentrated in a small number of commonly used DWAs. The top 100 DWAs by AI usage are responsible for just over half of AI interactions and are connected to just over half of O*NET occupations. As shown in Figure~\ref{fig:2_4}, the top 250 DWAs are responsible for just under three-quarters of AI usage and connected to nearly four-fifths of occupations. Nonetheless, those 250 DWAs account for at least half of work activities for only 10.8\% of occupations, showing yet again that AI use touches a part of almost every occupation, but rarely covers the bulk of what that occupation involves.

The top 10 DWAs by AI usage (Table~\ref{tab:2_1}) appear closely aligned with white-collar cognitive\footnote{We generally use the terms from the O*NET content model in this section because there is a simple mapping between those categories and the Work Activities. In \citet{iscenko2026atlas}, we used the prompt of \citet{autor2025expertise} to assign O*NET tasks to one of: routine cognitive, non-routine cognitive, routine manual, non-routine manual, or non-routine interpersonal. Using the same prompt with the DWA label text, the \textit{Mental Processes} and \textit{Complex and Technical Work Output} categories map overwhelmingly to the cognitive labels in the \citet{autor2025expertise} taxonomy. \textit{Mental Processes} tilts towards non-routine cognitive and \textit{Complex and Technical Work Output} is more routine cognitive.} and technical tasks, as they fall under \glossterm{onet_domains}{O*NET categories} of Mental Processes (analyzing data, reasoning, thinking creatively) and \textit{Complex \& Technical Work Output} (working with computers, maintaining technical equipment, documenting information) \citep{onet2026database}.

\begin{figure}[htbp]
  \centering
  \caption{The top 5\% of employment-weighted activities attract half of all AI usage for work}
  \includegraphics[width=0.98\textwidth,height=0.48\textheight,keepaspectratio]{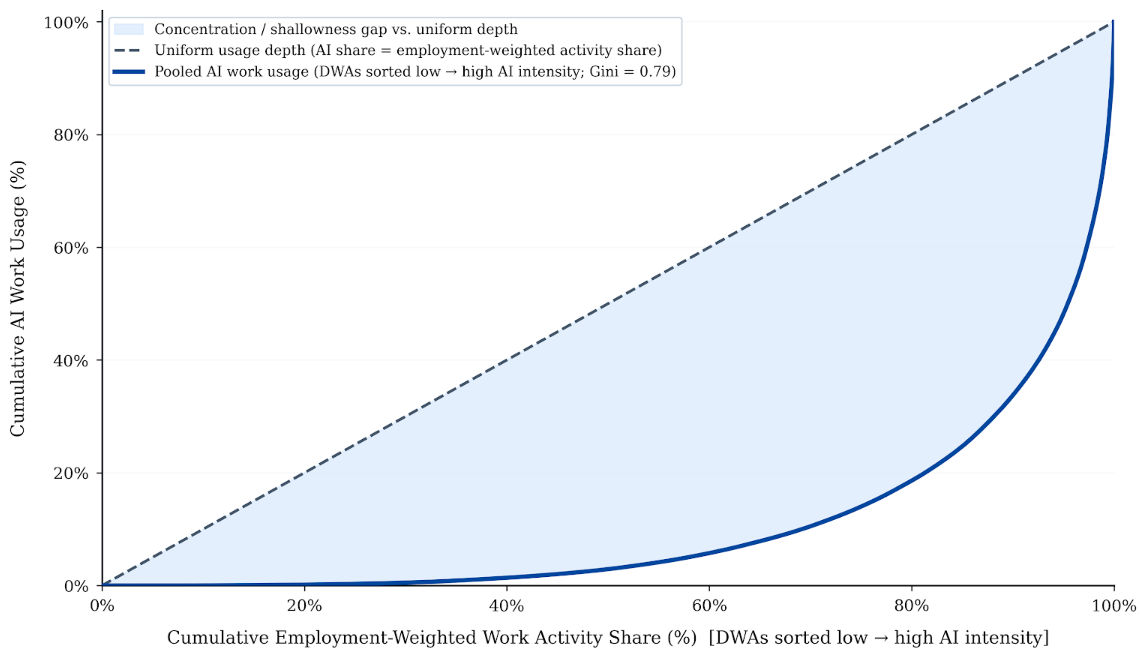}
  \label{fig:2_5}
  \fignotes{This figure plots the employment-weighted Lorenz curve of AI work usage across Employment-Weighted DWAs. Global ATLAS 2.0 work-related AI usage (pooled from Gemini App, AI Mode, and Gemini API) against O*NET 30.2 importance-weighted US work activity shares across 2,076 Detailed Work Activities (DWAs) linked to 761 detailed civilian OEWS occupations (excluding ``All Other'' and military occupations; \citealp{bls2025oews}). Activities are sorted from lowest to highest AI usage per unit of employment-weighted work. The dashed 45-degree line marks equality (AI usage proportional to employment-weighted work share); the resulting Gini coefficient is 0.79. The top 4.6\% of employment-weighted work (232 DWAs) accounts for 50\% of work-related AI usage, while the bottom 50\% of employment-weighted work (856 DWAs) receives 2.9\%.}
\end{figure}

\begin{table}[htbp]
  \centering
  \caption{Top 10 DWAs by AI Usage Volume}
  \label{tab:2_1}
  \small
  \begin{tabularx}{\textwidth}{r >{\raggedright\arraybackslash}X >{\raggedright\arraybackslash}X}
    \toprule
    \textbf{Rank} & \textbf{Detailed Work Activity} & \textbf{Parent IWA} \\
    \midrule
    1 & Write advertising or promotional material. & Write material for artistic or commercial purposes. \\
    2 & Modify software programs to improve performance. & Design computer or information systems or applications. \\
    3 & Design websites or web applications. & Design computer or information systems or applications. \\
    4 & Design layout of art or product exhibits, displays, or promotional materials. & Create visual designs or displays. \\
    5 & Apply mathematical models of financial or business conditions. & Analyze business or financial data. \\
    6 & Analyze business or financial data. & Analyze business or financial data. \\
    7 & Prepare documentation for contracts, transactions, or regulatory compliance. & Prepare documentation for contracts, applications, or permits. \\
    8 & Maintain computer networks to enhance performance and user access. & Maintain electronic, computer, or other technical equipment. \\
    9 & Translate information for others. & Interpret language, cultural, or religious information for others. \\
    10 & Enter information into databases or software programs. & Process digital or online data. \\
    \bottomrule
  \end{tabularx}
  \fignotes{ATLAS 2.0 pooled global work conversations mapped to O*NET 30.2 DWAs (equal task-to-DWA splitting; \citealp{bls2025oews}).}
\end{table}
As we have noted, in O*NET there is typically not a 1-to-1 relationship between work activities, tasks, and occupations. Because the employment share numbers are only available at occupation rather than activity level, we take the following approach to get a rough approximation of the economic scale of different work activities:

\begin{enumerate}
  \item Map the 923 O*NET occupations to 761 US OEWS occupations (as in ATLAS 1.0)---since the latter is the level at which we have US employment data.
  \item Distribute each occupation's workforce across its individual tasks, based on task importance ratings.\footnote{When importance ratings are partially observed, missing values are imputed based on the mean of available ratings. When importance ratings are missing for all of an occupation's tasks, weighting falls back to splitting employment evenly across all tasks. The importance-weighted results are nearly identical to splitting employment equally among tasks for each occupation.}
  \item Map each task to its associated DWAs using the official O*NET crosswalk.
  \item Allocate the workforce attributed to an occupation-specific task (based on \#2) to its associated DWAs, split evenly.
  \item Sum those fractional worker counts up to DWA, IWA, or GWA to get a share of US employment associated with each work activity.\footnote{Of the 2,083 DWAs with linked tasks, 2,076 are associated with occupations outside of the excluded ``All Other'' set and Fishing and Hunting workers (45-3031), for which employment data are not available. 1,857 of the 1,858 observed DWAs persist after restricting to the matched set.}
\end{enumerate}
To visualize how unevenly AI is distributed across the set of Detailed Work Activities (DWAs), we consider a \glossterm{lorenz}{Lorenz curve} (Figure~\ref{fig:2_5}) in which DWAs are ordered and aggregated from lowest \glossterm{parity_ratio}{AI use intensity}\footnote{This is defined as before: AI usage share / US employment share.} to highest, comparing the cumulative share of employment allocated to these activities to their cumulative share of work-related AI interactions. If every activity used AI in proportion to its workforce size, the curve would sit on a straight 45-degree diagonal. Instead, we find a highly unequal distribution, with a Gini coefficient of 0.79. The bottom half of employment-weighted work activities (856 DWAs) by AI usage intensity account for just 2.9\% of work-related AI interaction volume. In contrast, the top 5\% of employment-weighted work activities (232 DWAs) by AI usage intensity account for half of AI interaction volume.

\begin{figure}[htbp]
  \centering
  \caption{Mental processes and complex technical work outputs receive more than twice their employment-weighted share of AI usage, while physical and manual activities receive one-fifth}
  \includegraphics[width=0.98\textwidth,height=0.50\textheight,keepaspectratio]{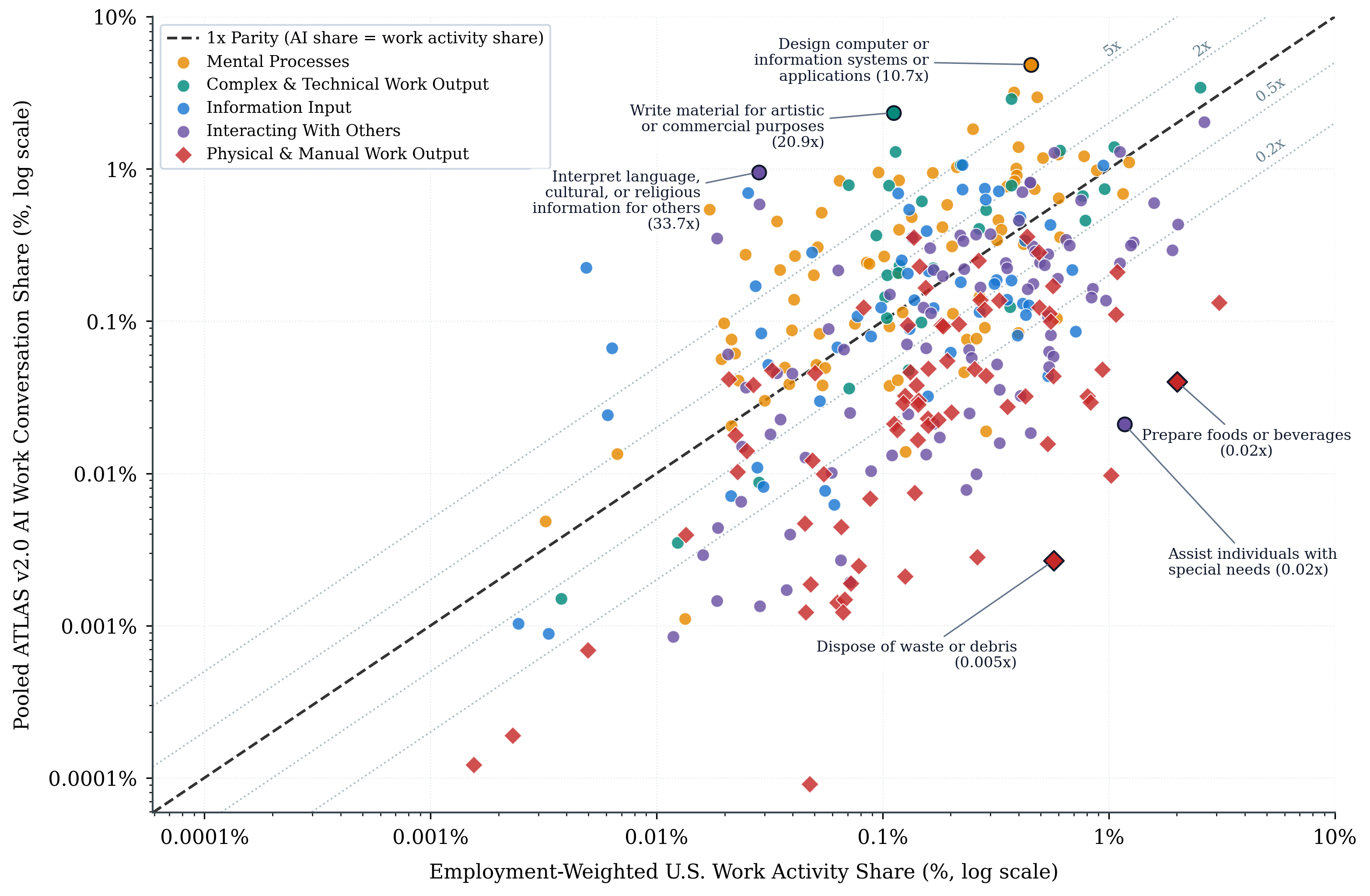}
  \label{fig:2_6}
  \fignotes{This figure compares each Intermediate Work Activity's (IWA) share of global pooled ATLAS 2.0 work-related AI conversations (vertical axis, log scale) against its O*NET 30.2 importance-weighted share of US civilian work activity (horizontal axis, log scale) across the 329 active IWAs linked to 761 detailed OEWS occupations (excluding ``All Other'' and military occupations; \citealp{bls2025oews}). The dashed diagonal marks 1x parity (AI share equals employment-weighted work activity share), with dotted guide lines at 5x, 2x, 0.5x, and 0.2x parity. Points are colored by O*NET Content Model domain, with active IWA counts and domain-level parity ratios (computed over all 331 OEWS-linked IWAs): Mental Processes (n = 78, 2.21x), Complex \& Technical Work Output (n = 31, 2.02x), Information Input (n = 53, 1.11x), Interacting With Others (n = 92, 0.56x), and Physical \& Manual Work Output (n = 75, 0.20x). Callouts highlight six illustrative IWAs across the parity spectrum using their official O*NET 30.2 titles.}
\end{figure}

To explore the characteristics of work activities where AI use is concentrated, we plot the IWA AI usage volume (aggregated from DWA level for greater tractability) against the associated employment-weighted share of work activity in Figure~\ref{fig:2_6}. The distance above (below) the 45-degree line represents the over (under) representation relative to employment-parity. For instance, \textit{Design computer or information systems or applications} is 10.7x more common in the AI usage volume than its employment share would predict. Meanwhile, the IWA \textit{Assist individuals with special needs} is under-represented, with AI usage at just 2\% of its US employment-weighted share. A clear pattern emerges. IWAs grouped under \textit{Mental Processes} (2.21x) and \textit{Complex and Technical Work Output} (2.02x) are over-represented in AI usage, while \textit{Physical and Manual Work Output} (0.20x) and \textit{Interacting With Others} (0.56x)\footnote{Although \textit{Interacting With Others} activities are generally under-represented, the substantial over-representation of \textit{Interpret language, cultural, or religious information for others} (33.7x) can be attributed to the presence of the DWA for translation-related tasks in this IWA.} work activities are substantially under-represented relative to US employment.\footnote{While we use US employment data and global usage data for determining the parity ratios, the patterns and the types of over and under-represented activities remain the same when restricting to US usage data.} \textit{Information Input} (1.11x) IWAs are closer to parity.

Taken together, we again observe AI usage that is touching the vast majority of occupations. However, AI usage is highly concentrated in a slice of cognitive activities in white-collar occupations and particularly conventional office or knowledge work roles. We observe some evidence that AI usage for work is broadening outside of the core set of occupational categories with the highest AI usage intensity we observed in \citet{iscenko2026atlas}, but AI use remains highly unequally distributed.

\subsection{In the household}
In this section, we draw on a sample of 46.3 million de-identified conversations from the Gemini App and Google AI Mode (AIM), sampled over four weeks between August 29--September 25, 2026.\footnote{For purposes of this section, we exclude Gemini API logs, which are far more likely to contain sophisticated work tasks that are not representative of household usage.}

We map clusters of user conversations to the American Time Use Survey (ATUS) \citep{bls_atus_lexicon_2024}, to analyze AI usage within a comprehensive, standardized classification of household daily activities. In the ATUS, a representative sample of the US population keeps a diary of a full 24-hour day, recording what they did, when, where, and with whom. Our algorithm has each conversation coded in the ATUS three-tier hierarchy. We match AI usage data sequentially to all three tiers, creating, to our knowledge, the most comprehensive overview of how AI is used across daily home activities.\footnote{We exclude a very small share of the sample related to sleeping, which we consider not AI-enhanceable (despite a few ATLAS conversations on the topic).}

\textbf{Three main patterns stand out.} First, as in ATLAS 1.0, roughly nine in ten AI conversations involve activities unrelated to formal work, perhaps unsurprisingly given the sample. Second, human time allocation continues to strongly predict where AI is used in the household. Third, productive household tasks, such as household management, DIY repair, and purchase research, represent a larger share in September 2026 than they did in April 2026, both in the US and globally. We walk through each of these findings below.

\begin{figure}[htbp]
  \centering
  \caption{About 90\% of global conversational AI usage occurs outside of work, dominated by leisure, education, and household activities}
  \includegraphics[width=0.98\textwidth,height=0.52\textheight,keepaspectratio]{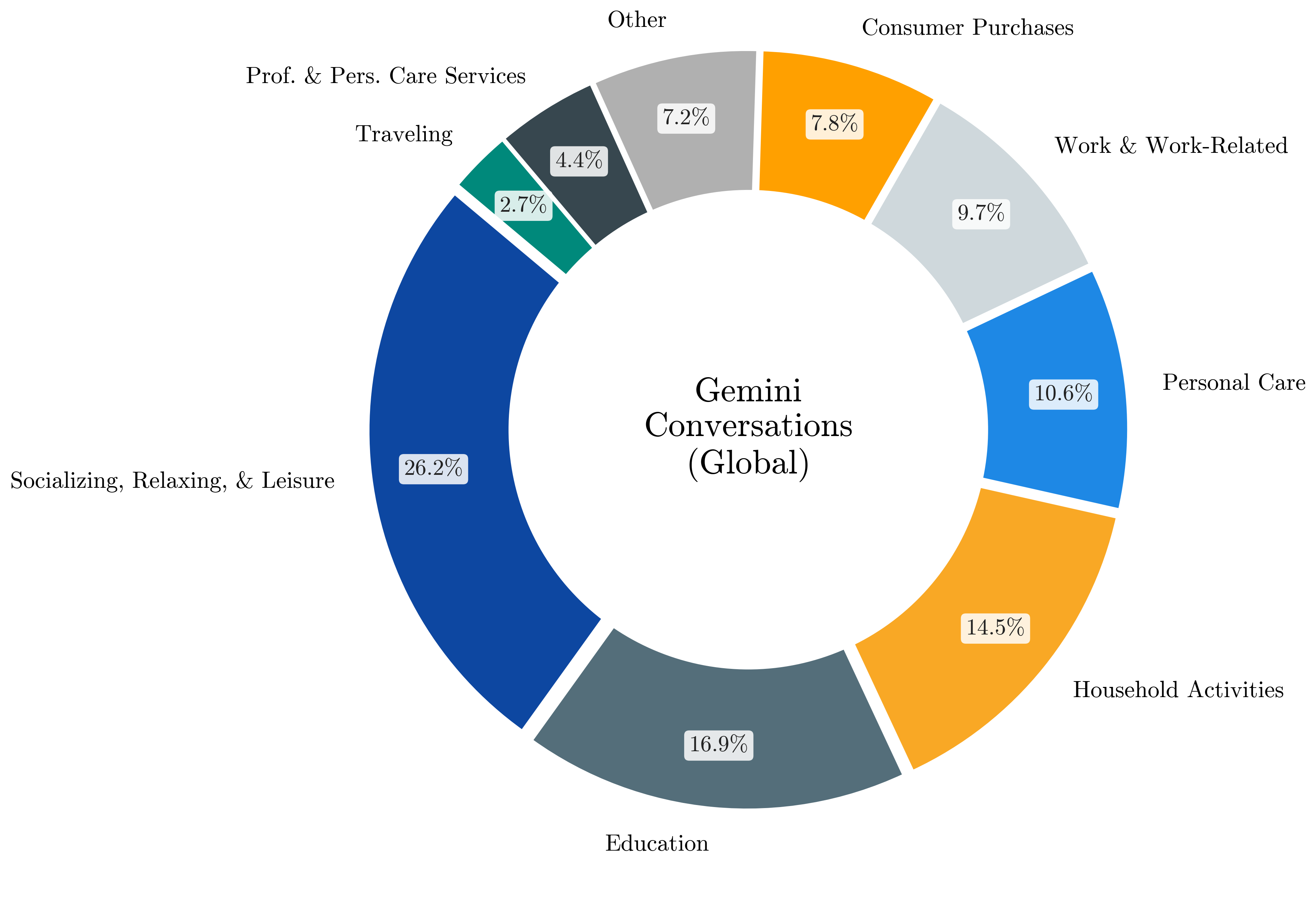}
  \label{fig:2_7}
  \fignotes{This figure shows the global share of conversational AI conversations (AI Mode and Gemini App, August 29--September 25, 2026) across major life activities, classified according to American Time Use Survey (ATUS) Tier 1 categories (excluding sleeping). Non-work interactions account for 90.3\% of all AI conversations, with over two-fifths concentrated in Socializing, Relaxing, \& Leisure (26.2\%) and Education (16.9\%). Household Activities (14.5\%), Personal Care (10.6\%), Consumer Purchases (7.8\%), and Professional \& Personal Care Services (4.4\%) account for 37.3\% of total usage. Categories below 2\% of conversations are grouped under ``Other''. Shares are weighted to reflect each country's and surface's conversation volume.}
\end{figure}

Figure~\ref{fig:2_7} shows the distribution of activities at the most aggregate ATUS level (Tier 1) globally. Non-work conversations still dominate: ``Work \& Work-Related'' tasks account for 9.7\% of conversations, meaning that roughly 9 in 10 AI conversations in our data relate to personal life, household production, and leisure. The share of non-work usage is 90.3\% in ATLAS 2.0, slightly higher than the 86.5\% of all conversations observed in April 2026.\footnote{These two samples are not 1:1 comparable due to differences in sampling window, surface coverage (see Section~\ref{sec:data_methods}), and other changes like seasonality (see more discussion within the subsection on government and civic tasks usage).} As in ATLAS 1.0, our data spans activities that account for about 98\% of Americans' average daily non-sleep time.

Over two-fifths of all global AI conversations fall in two areas of Socializing and Leisure, which spans activities such as gaming, watching TV and movies, reading, and other leisure activities/hobbies (the highest number, at 26\% of total conversations), and of Education (at just below 17\%), which includes taking classes, homework, and learning. Practical household and personal activities come next including in order Household Activities, Personal Care, as well as Consumer Purchases and Professional and Personal Care Services which together make up about 37\% of usage.

\textbf{Unsurprisingly, human time allocation remains a strong positive predictor of AI conversation shares.} For this part of the analysis, we focus on the US sample where we can compare household time use (coming from the American Time Use Survey) with AI conversation shares. At the most aggregate level of categories, time use explains about 56\% of the variance in AI conversation shares, with a slope of about 0.8 and a correlation of 0.75. The relationship remains robust at the most granular level, with slopes between 0.45 and 0.65, and correlations about 0.3--0.5 accounting and not accounting for between-group differences (fixed effects). All these numbers are similar to the sample in \citet{iscenko2026atlas}.

\begin{figure}[htbp]
  \centering
  \caption{Conversational AI is used across a wide range of productive household tasks and professional, government and civic activities in the US}
  \includegraphics[width=0.98\textwidth,height=0.42\textheight,keepaspectratio]{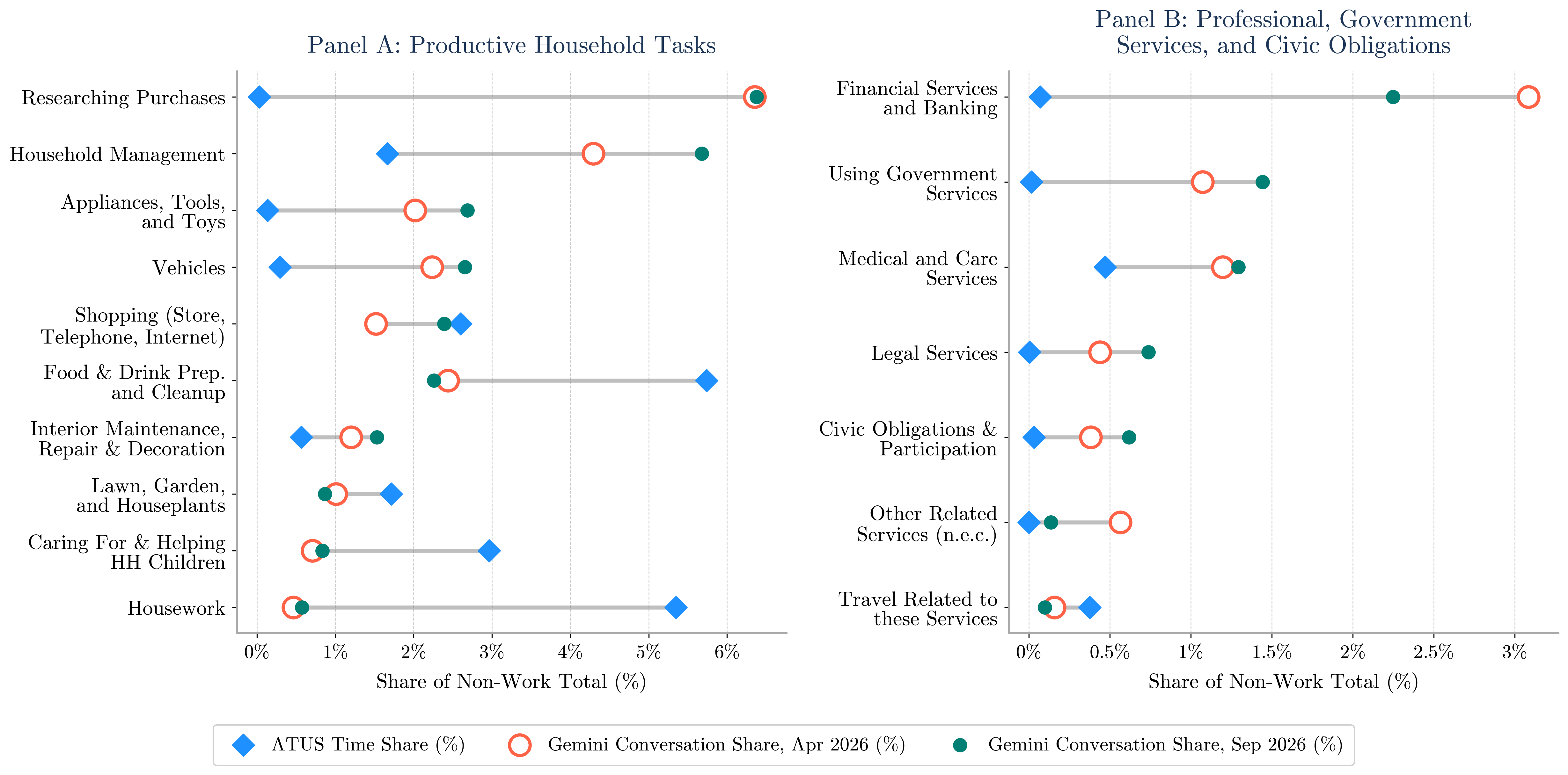}
  \label{fig:2_8}
  \fignotes{This figure compares US AI conversation shares across two snapshots, April 2026 (April 6--19, 2026) and September 2026 (August 29--September 25, 2026), with 2024 ATUS human time allocation across two sets of Tier 2 activities. All shares are calculated out of total US non-work active time and conversations (excluding work and sleep). Panel A (Productive Household Tasks) displays the top 10 activities meeting \citeauthor{reid1934economics}'s (\citeyear{reid1934economics}) economic ``third-person criterion''---tasks one could theoretically pay a third party to perform, such as cooking, cleaning, home maintenance, shopping, vehicle services, and childcare. Panel B (Professional, Government Services, and Civic Obligations) examines domains pertaining to Medical Care, Financial Services, Legal Services, and Government Services \& Civic Obligations.}
\end{figure}

\textbf{Productive household tasks are heavily represented in conversational AI usage.} These are activities satisfying \citeauthor{reid1934economics}'s (\citeyear{reid1934economics}) criterion of tasks one could theoretically pay a third party to perform, such as cooking, cleaning, home maintenance, shopping, vehicle services, and childcare (Figure~\ref{fig:2_8}). In April 2026, these productive tasks accounted for just about 23.1\% of US non-work AI conversations; in the September 2026 sample, this share increased to 26.7\%. While the two snapshots are not completely comparable due to sample changes (as outlined in earlier sections), this suggests that the benefits of AI usage may reflect not only broader adoption and intensity \citep{bick2026arapid, yotzov2026firm}, but also a higher share of more productive usage. In September 2026, Researching Purchases remained the largest productive task category at 6.4\% of non-work conversations, followed by Household Management at 5.7\% (compared with 4.3\% in April). Do-it-yourself repair and maintenance accounts for 6.9\% combined (versus 5.5\% in April), including ``Vehicles'', Appliances, Tools, and Toys, and Interior Maintenance, Repair and Decoration. The other top productive household tasks are Food \& Drink Prep.\ and Cleanup and Shopping.

\begin{figure}[htbp]
  \centering
  \caption{Bureaucratic compliance, civic obligations, and accessing social services dominate government-related US AI conversations}
  \includegraphics[width=0.98\textwidth,height=0.44\textheight,keepaspectratio]{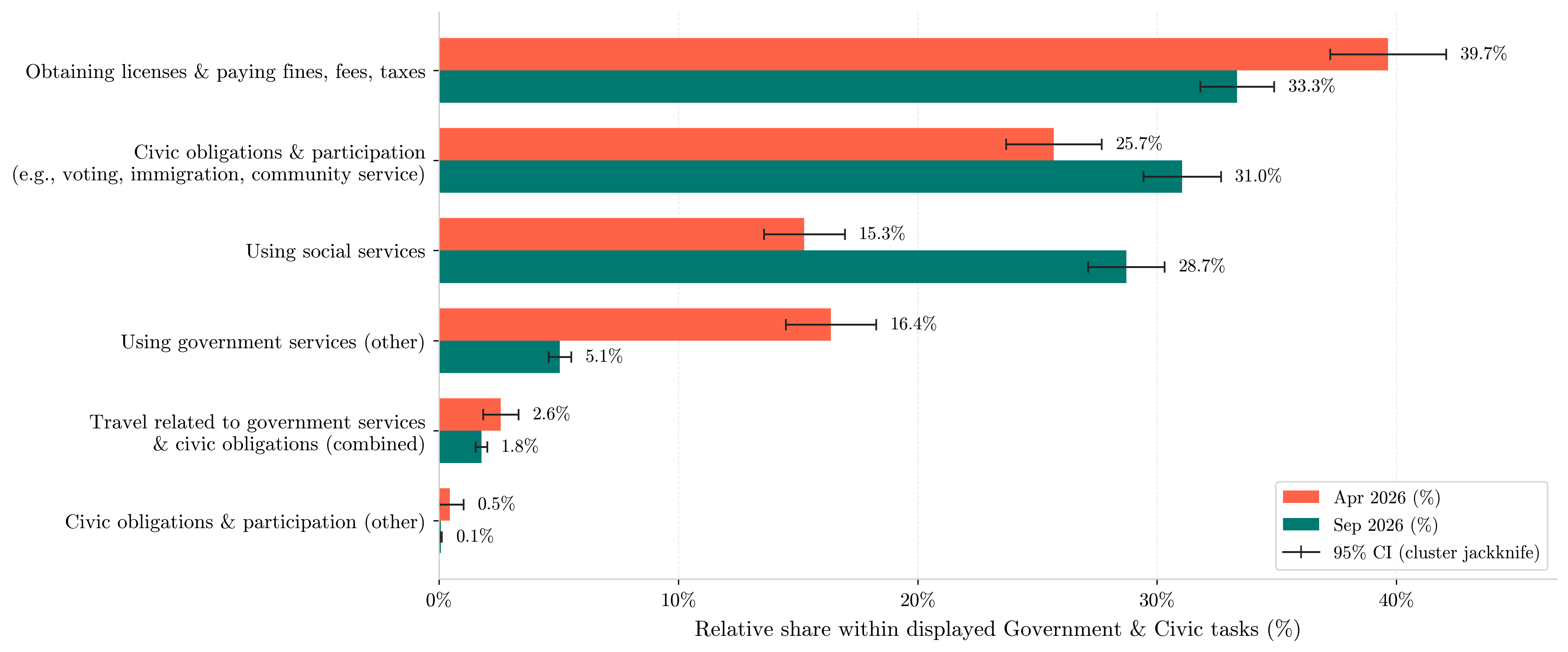}
  \label{fig:2_9}
  \fignotes{This figure compares the within-domain composition of US conversational AI interactions (Gemini App and Google AI Mode) across ATUS Tier 3 subcategories within Government Services \& Civic Obligations between April 2026 and September 2026. Each bar shows the subcategory's percentage share among the six displayed subcategories (summing to 100\%); it excludes ``Using police and fire services'' (ATUS 100101; 2.2\% in April and 5.3\% in September when included) as well as minor waiting, security, and residual subcategories as was done in \citet{iscenko2026atlas}. Error bars show 95\% cluster-jackknife confidence intervals. Note that the April and September 2026 snapshots are not directly 1:1 comparable due to differences in sampling window and coverage.}
\end{figure}

\textbf{Turning to professional and government services, the share of AI use for US government and civic tasks is also higher than in April, at more than 25 times their share of human time use.} This aggregate ratio compares ATUS Tier 1 code 10 and related travel (1810) as shares of total US non-work, non-sleep AI conversations and ATUS time.\footnote{Of course, this comes with caveats. For example, the share of declared government services activities is quite small in the American Time Use Survey, and measured with a lot of noise, which may increase variance in these ratios.} Figure~\ref{fig:2_9} shows the more granular Tier 3 breakdown of AI conversation shares within this domain across both ATLAS reports. Conversations related to obtaining licenses and paying fines, fees, and taxes make up a lower share in September than in April---consistent with the April snapshot overlapping the US tax-filing season. By contrast, the share of AI conversations related to accessing social services has almost doubled; conversations related to civic obligations and participation also account for a higher share of the total in September.\footnote{We do note that these shares may not be fully comparable, as the classifier has slightly shifted since April, primarily trying to re-classify conversations outside of ``other'', a category often chosen by LLMs.} Other examples of highly over-represented tasks in our paper are researching purchases, household management, questions about financial services, health-related self-care, or legal questions.

\begin{figure}[htbp]
  \centering
  \caption{Over 60\% of US AI conversations for medical, legal, financial, and government services occur outside weekday 9-to-5 work hours}
  \includegraphics[width=0.98\textwidth,height=0.44\textheight,keepaspectratio]{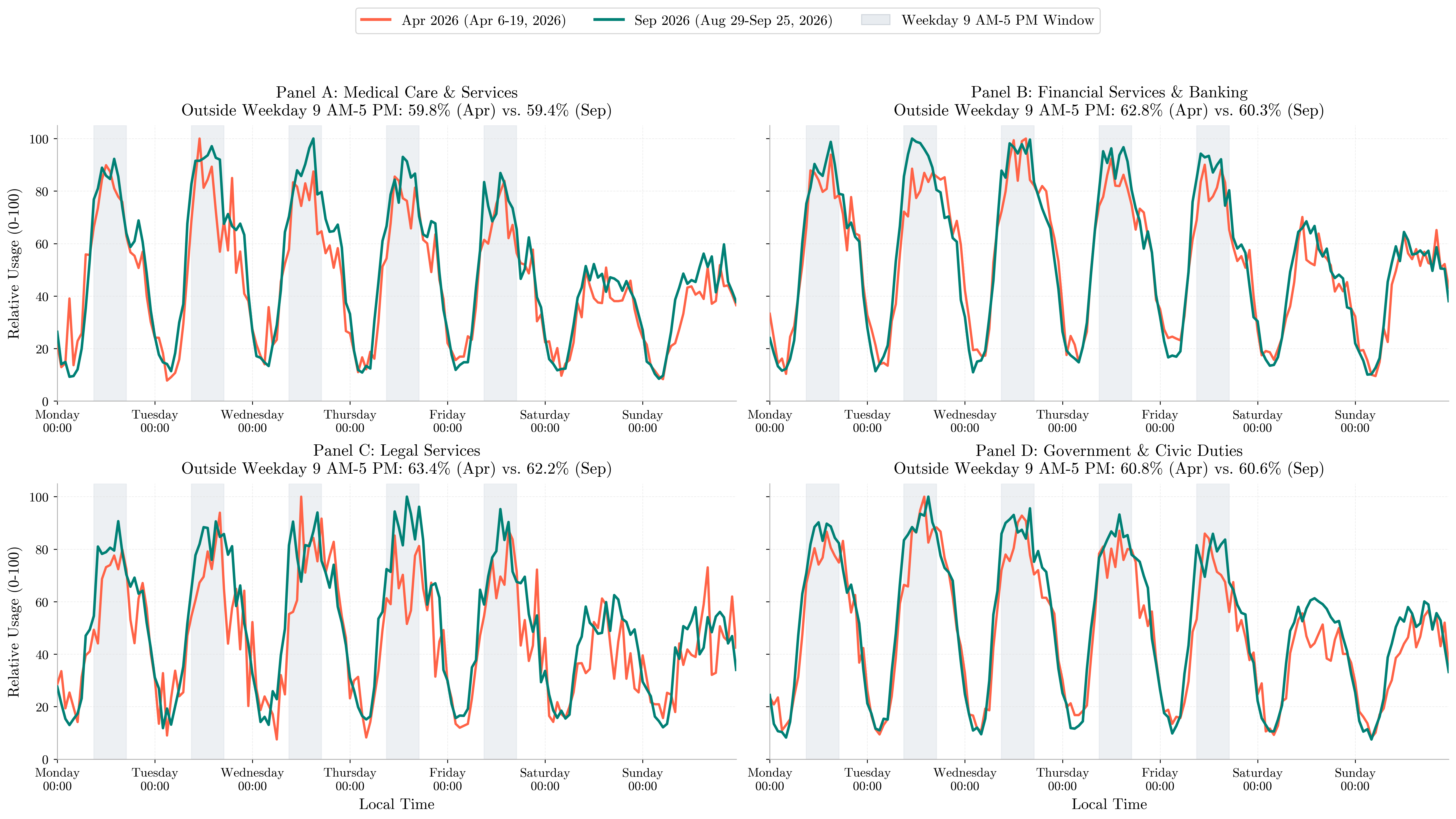}
  \label{fig:2_10}
  \fignotes{This figure tracks the relative hourly volume of US AI conversations across four service domains: Medical Care \& Services, Financial Services \& Banking, Legal Services, and Government \& Civic Duties. Hourly volumes are aggregated from Monday 00:00 to Sunday 23:59 in each conversation's local time and normalized to a 0--100 scale (100 is the peak hour slot). In September, between 45\% and 47\% of conversations in these domains occur on weekends or on weekday evenings (6pm--3am); measured against a work hours weekday 9am--5pm time window, the share outside working hours rises to between 59--62\% for the categories in our figure. The trends are very similar to those documented for April 2026.}
\end{figure}

In Figure~\ref{fig:2_10}, we show the time of day distribution of AI conversations. The pattern is very similar to that of the April 2026 sample used in our previous report. Pooled across medical care, financial services, legal services, and government and civic duties, about 60\% of September conversations are outside of the Monday to Friday 9--5pm traditional work hours. The off-hours share is the highest in legal services, followed by government and civic obligations and financial services. We also see a somewhat smaller share of medical questions, perhaps indicative of general higher availability of traditional medical offices around the clock.

Finally, we note that the increased share of productive household usage in September 2026 is a global pattern rather than a US-specific one. Across countries, the share of non-work AI conversations in productive household activities rises strongly with log GDP per capita in both ATLAS waves. In the September 2026 sample, however, the cross-country relationship sits higher than in April 2026: productive household shares are higher in most countries, averaging 24.2\% compared with 19.2\% in April. These differences are substantial and qualitatively similar across countries at all stages of economic development. Overall, these findings suggest that AI is highly used in household activities.

\section{The Determinants of International Diffusion of AI}
\label{sec:international}
Economic research has found that domestic productivity growth and cross-country income convergence depend heavily on cross-border technology spillovers \citep{keller2004international}, and that delays in adopting new technologies explain part of the income gap between countries \citep{comin2010exploration}. Conversational AI has diffused broadly around the world. In ATLAS 2.0, 151 countries or territories\footnote{Our cross-country sample covers the 151 economies with populations of at least 1 million inhabitants where Google conversational AI is available and usage exceeds minimum privacy thresholds (50 active weekly users and 200 conversations).} (hereafter ``countries'') with a total adult population of 4.4 billion show at least some AI usage. However, countries remain uneven in their adoption.

\begin{figure}[htbp]
  \centering
  \caption{98 countries, home to 3.4 billion adults, have crossed the 16\% `early majority' AI adoption threshold}
  \includegraphics[width=0.98\textwidth,height=0.44\textheight,keepaspectratio]{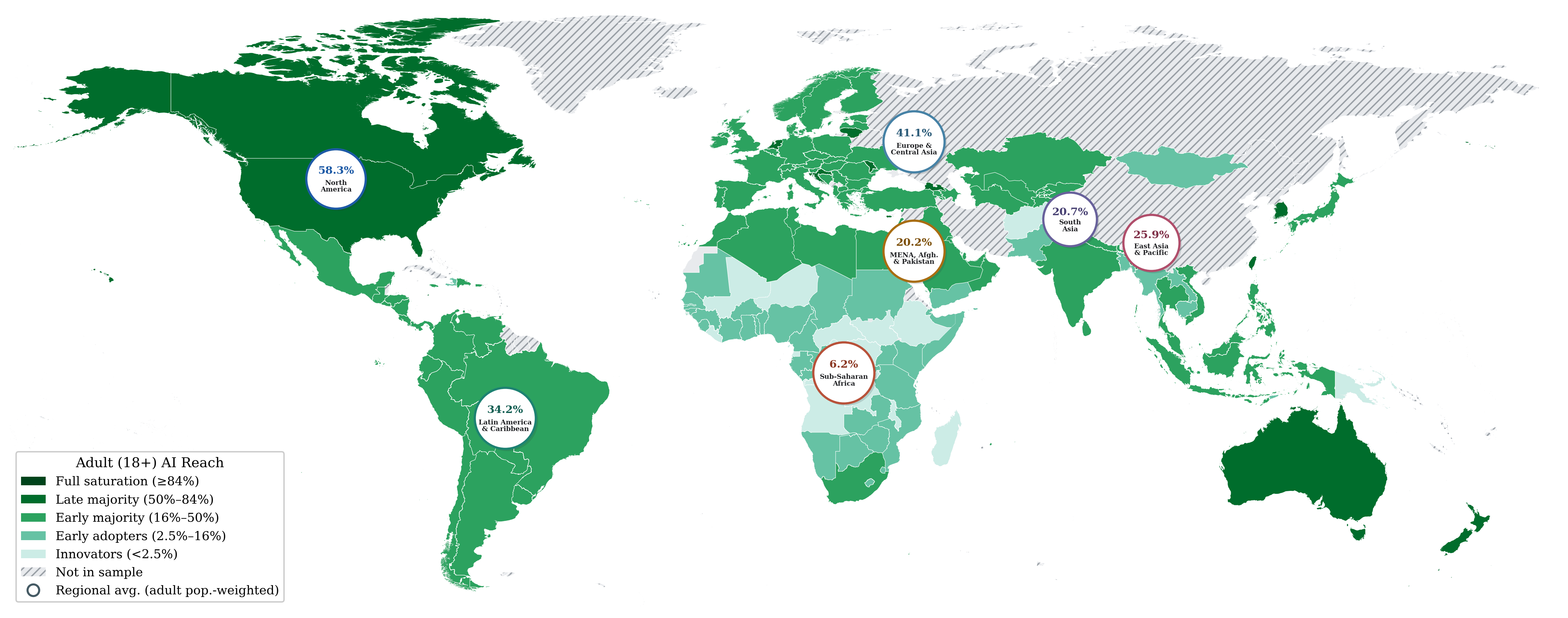}
  \label{fig:3_1}
  \fignotes{This map shows the share of adults (aged 18+) using conversational AI in an average week across 151 countries and territories (home to 4.4 billion adults) from August 29 to September 25, 2026, grouped by Everett \citeauthor{rogers1962diffusion}'s (\citeyear{rogers1962diffusion}) adoption stages. Each country's user count takes the larger of its Gemini App users (adjusted for Google's estimated local penetration) or its Search AI Mode users (unadjusted). Overall, 98 countries (3.4 billion adults) have crossed the 16\% ``early majority'' threshold, including all 36 OECD economies (median 43\%). Sources: ATLAS 2.0 data, \citet{worldbank2025wdi}, UN \textit{World Population Prospects} \citep{unwpp2024}.}
\end{figure}

We measure adult adoption as the estimated share of adults (aged 18+) using conversational AI at least once in an average week in our sample. We combine weekly active users across Google's conversational AI surfaces and adjust Gemini App counts for Google's estimated \glossterm{penetration_adj}{local penetration}. Everett \citeauthor{rogers1962diffusion}'s (\citeyear{rogers1962diffusion}) diffusion of innovations taxonomy divides adoption into five stages: innovators (below 2.5\% of adults), early adopters (2.5\%--16\%), early majority (16\%--50\%), late majority (50\%--84\%), and full saturation (above 84\%). We find that 98 countries, with a cumulative population of 3.4 billion adults, have crossed the 16\% adult population adoption (``early majority'') threshold.\footnote{This is the point where adoption moves beyond innovators (2.5\% adoption) + early adopters (13.5\% adoption). The estimates in the ATLAS data are based on a conservative estimate for the share of a country's population using conversational AI: we rely only on the AI surface (Gemini App or AI Mode in Search) with the larger number of weekly users in ATLAS 2.0 to attempt to avoid any potential double counting. Double counting within a surface is still possible. We adjust Gemini App counts with Google's estimated penetration rate in each country or territory to get to a market-wide estimate. We use World Bank population data for the denominator, supplemented on world maps (Figures~\ref{fig:3_1}--\ref{fig:3_2}) with UN \textit{World Population Prospects} (2025) population figures \citep{unwpp2024} where World Bank series are unavailable.} All 36 OECD countries in our sample exceed this threshold, with a median of 43\% of adults using conversational AI in an average sample week. Seven OECD economies (the Netherlands, Lithuania, Australia, the United States, Canada, New Zealand, and South Korea) have entered the ``late majority'' phase above 50\%. As Figure~\ref{fig:3_1} shows, many non-OECD countries are also well into the early majority phase, including regional standouts such as Brazil, Uruguay, the United Arab Emirates, Qatar, and Saudi Arabia, all crossing 30\% adult adoption (as Section~\ref{sec:intl_access} shows, higher Internet access helps explain part of why middle-income standouts exceed what their income alone would predict). Most economies in Sub-Saharan Africa and South Asia remain in the early-adopter or innovator phases below 16\%, with 14 countries still in the ``innovators'' phase below 2.5\% of adults. In this section, we first describe how conversational AI use differs across countries along distinct margins of adoption. We then examine what factors are associated with these differences including access, affordability, task fit, and age.

\subsection{Disparities in AI diffusion across countries and territories}
\label{sec:intl_disparities}
How should we describe the differences in adoption between countries? Economists attribute part of the lasting differences in productivity and income between countries to the delay between a technology's invention and its arrival in some countries, referred to as the adoption lag \citep{comin2010exploration}. Recent technologies like mobile phones and the Internet crossed borders faster, narrowing this lag across countries so that cross-country differences increasingly reflect how intensively technologies are used rather than when they arrive \citep{comin2018technology}, a pattern of rapid cross-border arrival alongside uneven uptake that is already visible with AI (\citealp{wipo2026wipr}; see also \citealp{curtomillet2026reflections}, on the speed and unevenness of AI diffusion). Economists are instead differentiating between the share of a population reached by the technology and how intensively and frequently adopters use it \citep{bick2026arapid, liu2025who}. Despite personal computers or the Internet reaching most countries, inequalities persist in the number of adopters in each country, and even when the majority of the population is using the technology, disparities show up in the frequency and sophistication of use \citep{dimaggio2001digital, hargittai2002second, pereira2024new}.

\begin{figure}[htbp]
  \centering
  \caption{The top quintile of countries average 34 times more AI conversations per capita than the bottom quintile}
  \includegraphics[width=0.98\textwidth,height=0.44\textheight,keepaspectratio]{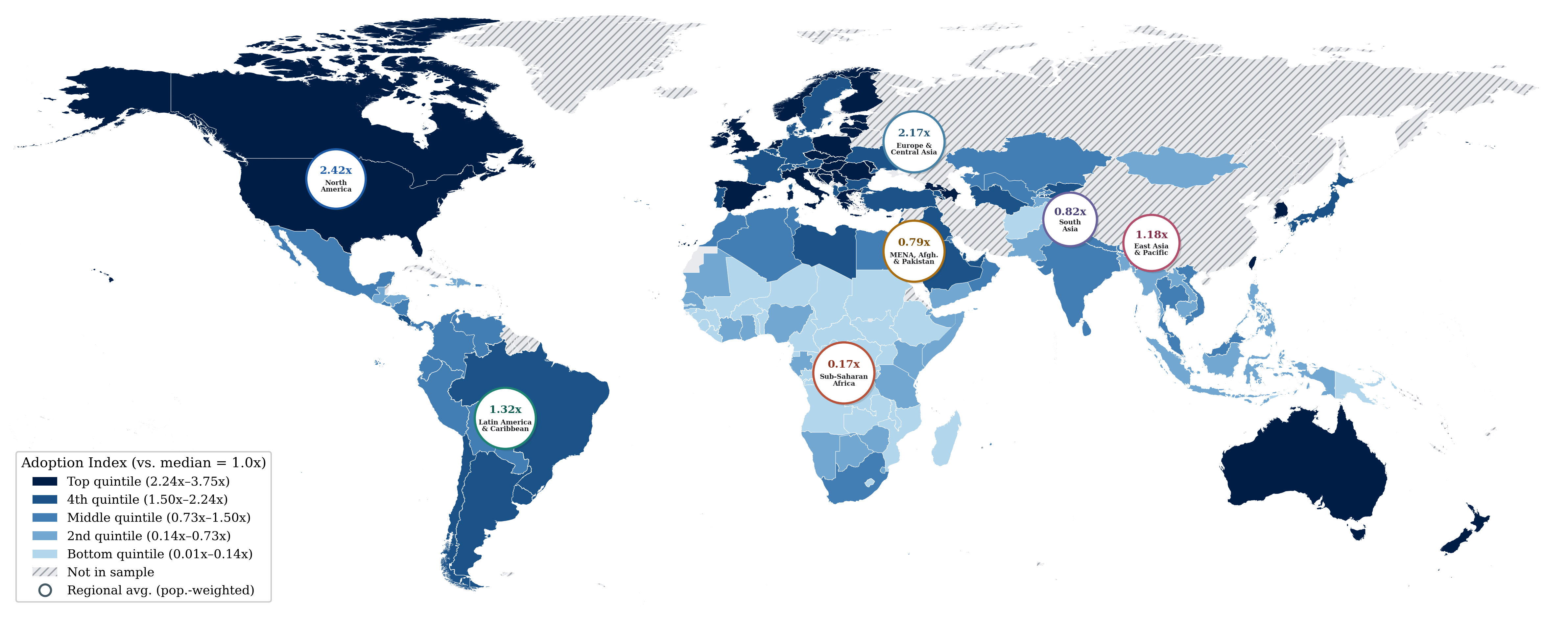}
  \label{fig:3_2}
  \fignotes{This map shows global quintiles (fifths) of the Conversational AI Adoption Index across 151 countries and territories with populations of at least 1 million over August 29--September 25, 2026 (31 countries in the bottom fifth and 30 in each of the top four fifths). The index measures estimated weekly conversational AI conversations per capita relative to the global median (1.0x), combining weekly active users (taking the larger of penetration-adjusted Gemini App users and unadjusted Search AI Mode users) with average weekly conversations per active user across both Google surfaces. Sources: ATLAS 2.0 data, \citet{worldbank2025wdi}, UN \textit{World Population Prospects} \citep{unwpp2024}.}
\end{figure}

In order to describe these disparities in diffusion, we first construct a \glossterm{adoption_index}{conversational AI adoption index} for each country, using the number of weekly AI conversations per capita. We find wide disparities across countries: the top quintile (fifth) of countries with the highest adoption have an unweighted average adoption index 2.6x that of the median country in our sample, and 34x as high as the bottom quintile. To ensure international comparisons reflect conversational AI use rather than just usage of Google's products, the conversational AI adoption index adjusts Gemini App adoption reach for Google's estimated local standalone-app penetration while leaving Search AI Mode unadjusted.\footnote{We estimate Google's local standalone-app penetration by combining mobile app monthly active-user shares (September 2026) and cumulative download shares (January 2025--September 2026) from \citet{sensortower2026app} with desktop and mobile web AI chatbot referral shares (September 2026) from \citet{statcounter2026aichatbot} across major competing AI assistants (Google Gemini, ChatGPT, Claude, Perplexity, Microsoft Copilot, and DeepSeek), weighted by country-specific fixed-broadband versus mobile-cellular device mix \citep[ITU data via][]{worldbank2025wdi} and Empirical Bayes smoothed with a 5\% minimum share floor. Consistent with the reach-times-depth decomposition below, penetration scaling applies to Gemini App weekly active user counts in the adoption reach component while leaving Search AI Mode and weekly conversations per user (depth) unadjusted.} Figure~\ref{fig:3_2} shows the quintile (or fifths) distribution of countries on the index.

Consistent with the ATLAS 1.0 data snapshot in \citet{iscenko2026atlas}, we find that national income continues to correlate strongly with per capita AI adoption, with an elasticity of approximately one ($\beta = 1.02$, $N = 146$) between the conversational AI adoption index and GDP per capita. The 36 OECD countries in our sample average 2.8 times the adoption index of non-OECD countries, with 34 sitting in the top two global quintiles, and only two, Colombia and Mexico, in the middle of the pack globally.\footnote{Iceland and Luxembourg are the two OECD countries excluded from our analysis as they stand below the one-million population threshold.}

Regional standouts in Latin America (LATAM) and the Middle East and North Africa (MENA) we highlighted in ATLAS 1.0 persist: in LATAM, five regional leaders (Chile, Uruguay, Costa Rica, Brazil, and Argentina) sit in the top 40\% worldwide on the ATLAS 2.0 adoption index (fourth quintile, 1.5x--1.7x the global median), while Colombia and Peru stand in the middle usage quintile (1.2x--1.4x the global median). In MENA, high-income leaders Israel and the United Arab Emirates (2.2x the global median), Saudi Arabia and Qatar (both 1.7x), and middle-income outliers Iraq and Lebanon (1.6x--1.7x) all sit in the fourth quintile (top 40\% of the adoption index).\footnote{These cross-country observations match external analyses. The Anthropic Economic Index reports a similar cross-country GDP elasticity of 0.7 for per capita Claude usage \citep{appel2025uneven, appel2026anthropic}, and the Microsoft AI Economy Institute's \textit{Global AI Diffusion} report (\citealp{microsoft2026diffusion}; methodology in \citealp{misra2025measuring}) places the UAE and Singapore at the top of global adoption and reports nearly twice the working-age adoption rate in the Global North as in the Global South. On the mechanisms behind those gaps, the World Bank's \textit{World Development Report 2026} highlights that, despite rapid initial consumer uptake in middle-income economies, broader diffusion faces bottlenecks in connectivity, foundational skills, and local-language adaptation \citep{worldbank2026wdr}.}

To better characterize cross-country adoption patterns, we decompose the total usage index into two margins that capture distinct economic stages of diffusion: AI adoption reach (or simply ``AI reach''), meaning weekly active users per capita, and AI adoption depth, meaning volume of usage per active user.\footnote{Hence, we use the following decomposition: \textbf{AI Adoption Index} \textit{(conversations per capita)} = \textbf{AI Adoption Reach} \textit{(users per capita)} $\times$ \textbf{AI Adoption Depth} \textit{(conversations per user)}.} Two countries with an identical adoption index can represent completely different realities: one where many people use AI lightly, and another where a smaller group relies on it heavily every day. We measure AI adoption reach by the number of weekly active conversational AI users in each country or territory in ATLAS 2.0, divided by total population, averaged across four 7-day windows. It captures how broadly cross-platform conversational AI is used in a population. Unless explicitly stated, this metric adjusts Gemini App adoption reach for Google's estimated local standalone-app penetration while leaving Search AI Mode unadjusted (taking the larger of the two surfaces to avoid double counting). AI adoption depth is measured as the average number of weekly conversations per active AI user observed in our sample. It captures the intensive margin of adoption---measuring whether individuals who have crossed the initial access threshold rely on AI as a recurring part of their weekly routines or merely experiment with it occasionally.

\begin{figure}[htbp]
  \centering
  \caption{AI adoption reach varies widely across countries and regions, while weekly usage depth per active user clusters closely around the global median}
  \includegraphics[width=0.98\textwidth,height=0.52\textheight,keepaspectratio]{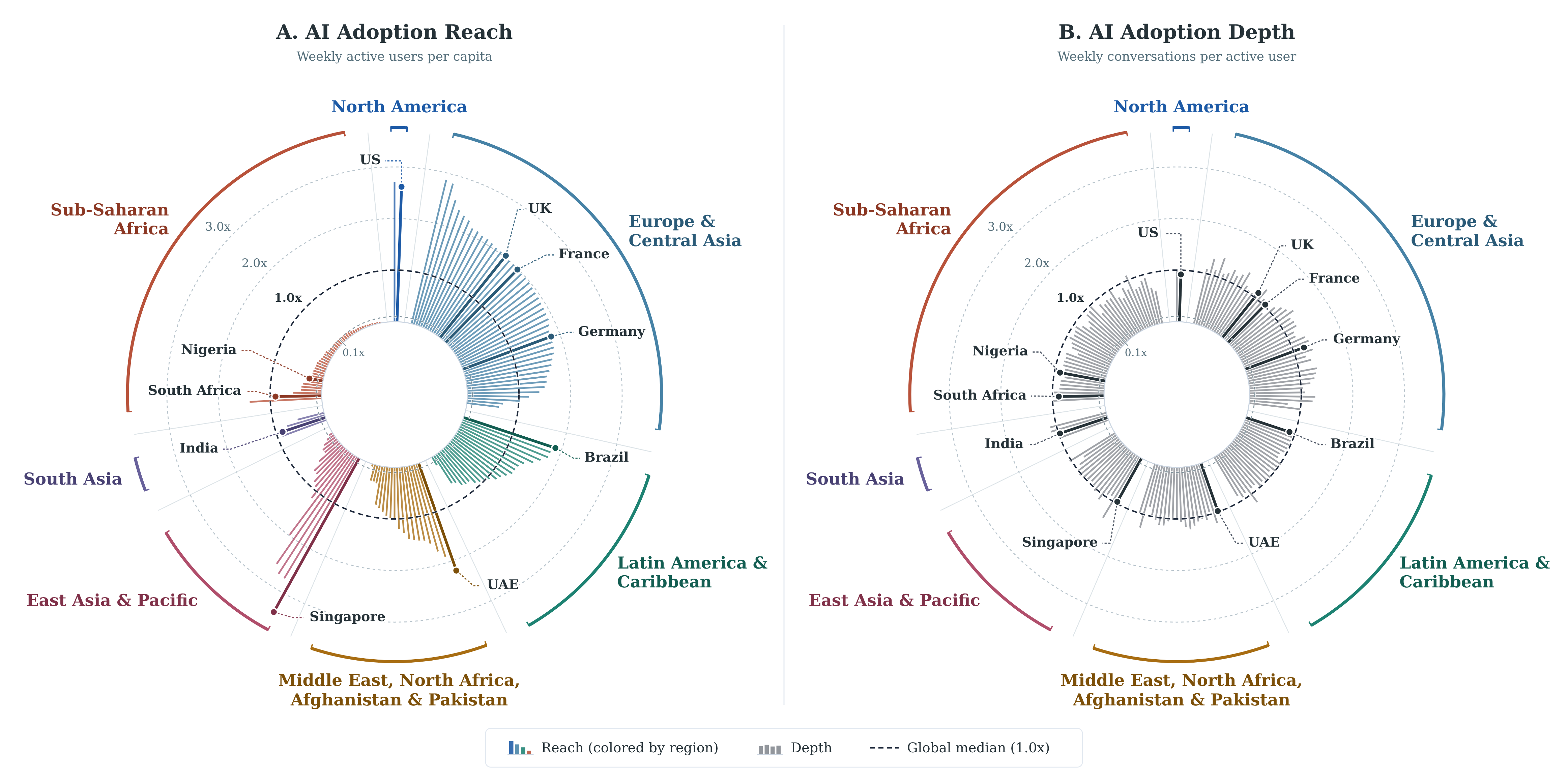}
  \label{fig:3_3}
  \fignotes{AI adoption reach (Panel A, colored bars) and usage depth (Panel B, gray bars) across 151 countries and territories (pop.\ $\geq$1M; Aug 29--Sep 25, 2026), grouped by \citet{worldbank2025wdi} region and sorted clockwise by reach. Bars start at zero on a shared linear scale relative to the global median (1.0x, dashed circle). Reach is weekly active AI users per capita (larger of penetration-adjusted Gemini App and Search AI Mode); depth is weekly conversations per active user across both surfaces. Sources: ATLAS 2.0 data, \citet{worldbank2025wdi}.}
\end{figure}

There are large disparities in AI adoption reach between countries. When we rank countries by AI adoption reach, or weekly users per capita (Figure~\ref{fig:3_3}, Panel A), the top quintile of countries by reach have an unweighted average 2.3x as many weekly users per capita as the median country in our sample, and 26x that of the bottom quintile, mirroring the disparities in our overall Conversational AI Adoption Index. The disparities range from more than three times the global median in Singapore (and nearly three times in other top-quintile economies like the Netherlands and Australia) to less than one-tenth of the median in bottom-quintile economies like Ethiopia. Because several of the world's most populous developing economies, e.g., India, Nigeria, Pakistan, and Egypt, sit below the global median of per capita reach, over two-thirds (67\%) of the population in our 151-country sample live in below-median countries. Similar to our overall Conversational AI Adoption Index, reach rises nearly one-for-one with national income (elasticity of 0.94 with respect to PPP GDP per capita), meaning that a country with twice the income per person has roughly twice the share of its population using conversational AI each week. The nearly one-for-one relationship between log AI reach and log GDP per capita aligns with recent web-traffic evidence for consumer generative AI tools \citep{liu2025who} and mirrors the cross-country diffusion of personal computers and residential Internet access, where national adoption rates scaled steeply with per capita income as well as other factors like complementary infrastructure and human capital that we explore in the following sections \citep{caselli2001crosscountry, chinn2007determinants, chinn2010ict}.

\begin{figure}[htbp]
  \centering
  \caption{Global AI inequality is driven by disparity in reach, while usage depth per active user is nearly equal}
  \includegraphics[width=0.98\textwidth,height=0.46\textheight,keepaspectratio]{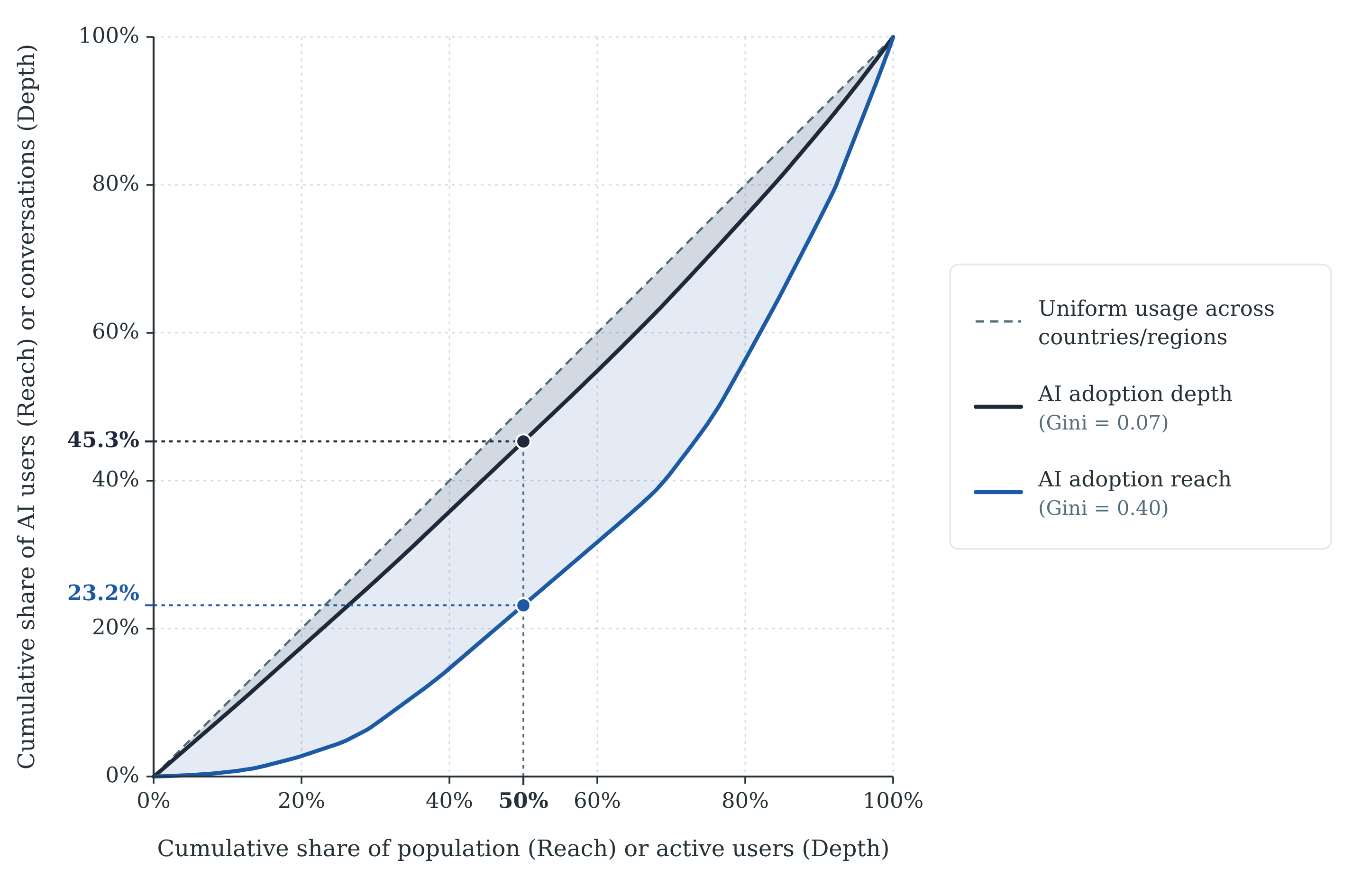}
  \label{fig:3_4}
  \fignotes{Population-weighted Lorenz curve for AI adoption reach (Gini = 0.40; bottom 50\% of population accounts for 23.2\% of active AI users) and active-user-weighted Lorenz curve for AI adoption depth (Gini = 0.07; bottom 50\% of active users accounts for 45.3\% of AI conversations), plotted against uniform usage across countries/regions. Sample covers N = 151 countries and territories with populations of at least 1 million and sufficient ATLAS 2.0 observations over August 29--September 25, 2026. Reach measures weekly active conversational AI users per capita (taking the larger of penetration-adjusted Gemini App users and unadjusted Search AI Mode users); depth measures unadjusted average weekly conversations per active AI user across both conversational AI surfaces. Sources: ATLAS 2.0 data, \citet{worldbank2025wdi}.}
\end{figure}

\textbf{In contrast, AI adoption depth, or the average number of weekly conversations per active AI user, is much more uniform across countries.} As Panel B of Figure~\ref{fig:3_3} shows, depth tracks closely around the 1.0x global median across both high-reach and lower-reach economies: AI adoption depth in the top fifth of countries is just 1.1 times that of the median country in our sample, and only 1.3 times that of the lowest fifth of countries. Figure~\ref{fig:3_4} formalizes this contrast by overlaying the Lorenz curves for AI adoption reach and depth against the line of uniform usage across countries: reach deviates markedly from equality, with the bottom 50\% of the sample population by reach accounting for 23.2\% of active AI users, whereas depth sits close to uniform equality, with the bottom 50\% of active users accounting for 45.3\% of AI conversations.

We also examine the distribution of AI adoption depth within each country. Specifically, we group active weekly users into three frequency tiers, light users (occasional weekly interactions), medium users (regular weekly use), and heavy users (intensive, near-daily use), and compare the composition across different quintiles of AI reach. We find that the mix of user habits is nearly identical worldwide: in every quintile of countries, between 61\% and 69\% of active users are light users, 24\% to 28\% are medium users, and 6\% to 11\% are heavy users. This is similar to a cut across income: users engaging with conversational AI have remarkably similar weekly intensity of engagement regardless of whether they live in a low-income or a high-income economy.

Cross-country differences in weekly conversational AI volume per capita therefore reflect how many people use AI far more than how frequently active users engage. Like personal computers and the early Internet, conversational AI reaches a much larger share of the population in richer countries than in lower-income ones, but unlike those earlier technologies---or modern mobile broadband, where users in lower-income countries continue to consume far less data per month once connected \citep{itu2025connectivity}\footnote{Mobile broadband exhibits large cross-country gaps even among active users. According to the International Telecommunication Union's \textit{Measuring Digital Development: Facts and Figures 2025} \citep{itu2025connectivity}, average monthly mobile-broadband traffic per subscription in high-income countries is roughly 8 times that in low-income countries (17.9 GB vs.\ 2.2 GB). This gap reflects bandwidth bottlenecks and per-gigabyte data rationing in lower-income markets.}---active AI users engage at nearly the same weekly depth worldwide. We can decompose the variance of AI adoption between reach and depth. Since a country's adoption index is the product of its reach and its depth, cross-country differences in log adoption decompose additively into log reach plus log depth. Over 90\% of the disparities in conversational AI adoption between countries today are through reach, rather than depth of AI usage.\footnote{Because a country's adoption index equals reach multiplied by depth, taking natural logarithms expresses each country's score as the sum of log reach and log depth. Using a standard covariance decomposition---each margin's covariance with log adoption divided by total log-adoption variance, normalized so the two shares sum to 100\%---reach accounts for 91.5\% of cross-country variation and depth for 8.5\% across all 151 unweighted countries. This holds regardless of country size or outliers: weighting countries by population puts reach's share at 95.1\%, and excluding the top and bottom 5\% of countries puts the unweighted share at 91.7\%.}

We suggest two complementary mechanisms help explain why conversational AI depth is so uniform across countries:

\begin{itemize}
  \item \textbf{Low data requirements and free tiers:} Unlike bandwidth-intensive online services such as video streaming, cloud gaming, or remote desktop software, conversational AI requires minimal bandwidth relative to modern mobile networks and carries zero marginal price per prompt on free tiers. This mirrors the classic within-country finding of \citet{goldfarb2008internet} for early US Internet adoption: while higher-income households were much more likely to adopt the Internet, conditional on having access, lower-income users spent at least as much time online because usage carried zero marginal cost and a lower opportunity cost of time.
  \item \textbf{Positive selection of early adopters in low-reach countries:} Active users are not a random draw of the population, especially in countries in the bottom two quintiles, where reach averages only a small fraction (0.09x in the bottom quintile and 0.42x in the second) of the global median. Consistent with both diffusion theory \citep{rogers1962diffusion} and economic models in which those with the highest net returns adopt first \citep{griliches1957hybrid, david2025contribution}, early adopters are disproportionately likely to be urban residents, connected office professionals, younger adults, and users focused on education and knowledge work (patterns documented in Sections~\ref{sec:intl_access}--\ref{sec:intl_age}, \ref{sec:subnational_regional}, and~\ref{sec:education}), whose tasks and workflows more closely resemble those of users in high-income economies. An important implication of this selection effect is that as connectivity and affordability improve and AI diffuses beyond urban professionals to a broader cross-section of the population in developing economies, cross-country differences in average depth may widen before converging.
\end{itemize}
Three types of factors shape how many people adopt conversational AI across countries: access, affordability, and how fitting the technology is to local tasks, or task fit. Access to a phone or computer and the Internet is a prerequisite for conversational AI usage, at least for now. Affordability also limits whether potential users can pay for the Internet access they need and the tools they seek to use. Task fit describes how well current AI capabilities suit the work and economic activities people carry out (and with potential spillovers into daily life). In the following section, we analyze how cross-country disparities in AI adoption correlate with each of these determinants. We find that access factors, particularly access to the Internet, explain much of why people in lower-income countries use conversational AI less; however, weaker task fit to local occupational structures could independently hold adoption down even if gaps in access and affordability are closed.

Finally, we look at how conversational AI use varies by age across countries. We find that young adults aged 18--34 account for the bulk of conversational AI usage across the world, and that the cross-country disparity in both reach and usage for these young adults is smaller than for older adults, which can result in substantial global convergence across countries should young cohorts sustain their AI usage habits through their working life and Internet access gaps close.

\subsection{Access and affordability}
\label{sec:intl_access}
Conversational AI requires access to the Internet, and connectivity varies enormously across countries: in the bottom quintile of countries by AI adoption reach (weekly active users per capita), 28\% of the population is online, against 92\% in the top quintile.\footnote{Share of individuals using the Internet, as a percentage of total population \citep[ITU, 2024 via the World Bank;][]{itu2024individuals}. Connectivity and per-Internet-user comparisons in this section cover the 145 countries with ITU Internet data while keeping the 151-country reach quintiles from Section~\ref{sec:intl_disparities}.} In this section, we examine how Internet access, data affordability, and device availability shape \textit{whether} people adopt conversational AI, and \textit{how} they interact with it. We show that while connectivity accounts for a large share of the cross-country reach gap, it does not explain all of it. Affordability and hardware constraints facing lower-adoption countries push users onto phones rather than computers, and shape the way in which people interact with AI tools. Throughout this section and those that follow, we frequently compare the top and bottom quintiles of countries by AI reach to describe the differences between them; for simplicity, we refer to the bottom quintile as low-adoption countries and the top quintile as high-adoption countries. Because 90\% of the variation in AI adoption in ATLAS 2.0 is driven by reach, we accept this small imprecision for the benefit of simpler language.

A direct way of measuring the importance of Internet access is to compare cross-country disparities in AI adoption reach per capita and per Internet user. Because reach is measured across the entire population, conditioning on Internet users isolates where the remaining disparities sit. We find that the unweighted average gap between the top and bottom quintiles of countries by AI reach narrows down by a factor of 4, down from 25.6x per capita to 6.9x per Internet user.\footnote{Per capita covers all 151 countries; across the 145 countries with ITU Internet data, the gap narrows from 25.2x to 6.9x.} In high-adoption countries, nearly everyone is already online \citep[92\% on average;][]{itu2024individuals}, so this adjustment makes little difference, whereas in low-adoption countries (28\% online) it is far more consequential. Expanding Internet access infrastructure and lowering device and data costs could therefore remove a major bottleneck to wider AI adoption, even if a sevenfold disparity persists among people already online.

Internet access helps explain part of why usage in regional standouts like Brazil, Chile, Colombia, Peru, Uruguay, Iraq, and Lebanon exceeds what their income levels would predict. Compared with countries at similar incomes, these countries have 1.3--2.9 times as many weekly users per capita. When compared instead to countries at the same income and the same share of people online, these multipliers fall to 1.1--1.9x.

To examine the relationship between AI adoption and access, we estimate cross-country log-log regressions of AI reach (weekly active users per capita) on GDP per capita and Internet access (see Appendix~\ref{app:cross_country} for details) in 101 countries with complete data on all covariates. We also include mobile data prices and the share of jobs in office and professional occupations, which we examine in more detail below. Country characteristics are tightly correlated with one another, making it difficult to isolate the causal effect of any single factor; we offer these results purely descriptively.

These results clarify the nearly one-for-one relationship between AI adoption and national income documented earlier in this section and in ATLAS 1.0 (where a 1\% increase in GDP per capita was associated with a 0.9\% increase in usage). In univariate regressions on our 101-country sample, Internet access is as strongly associated with AI reach as income. Separately, each accounts for about three-quarters of the cross-country variation (77\% vs.\ 75\%). In univariate regressions, a country with 1\% higher Internet access has 2.07\% higher AI reach, compared with 0.93\% higher AI reach for a country with 1\% higher GDP per capita, as Internet access varies far less across countries than income does. When we include income, Internet access, mobile data prices, and occupational mix together, the model explains 87\% of the cross-country variation in AI reach, with the income coefficient falling to 0.32 and the Internet access coefficient to 0.98. Holding income, data costs, and job mix constant, doubling the share of a country's population online is associated with roughly doubling weekly AI users per capita. This result is in line with cross-country web-traffic evidence showing that digital infrastructure and white-collar employment shares predict generative AI adoption beyond GDP per capita \citep{liu2025who}.

At the same time, Internet access alone is not sufficient to explain cross-country differences in AI adoption. Just as a sevenfold gap in AI reach still persists among people who are already online, our regressions show that connectivity accounts for only part of the broader cross-country relationship. Comparing the univariate and full specifications, the drop in the Internet access coefficient from 2.07 to 0.98 indicates that roughly half of the apparent cross-country association with connectivity reflects instead other correlated country characteristics. Beyond Internet access, occupational mix for instance accounts for a meaningful share of the remaining cross-country gap (which we examine in Section~\ref{sec:intl_task_fit}). Importantly, 13\% of the cross-country variation in AI reach remains unexplained even with income, Internet access, and occupational mix, pointing to differences not captured by these aggregate indicators, such as language or local digital ecosystems.

Individual country comparisons illustrate this point. Some countries with nearly universal Internet usage still see comparatively low conversational AI reach. In Thailand, for example, where 91\% of people are online, AI reach per Internet user sits well below the global median and at half the rate of Brazil, which has similar income and a lower share of Internet users (84\%). Even high-income Kuwait, with near-universal connectivity, falls below the global median in conversational AI reach.

One potential barrier beyond Internet use is the cost of data. Once people are online, they also need to be able to pay for data and the AI tools they're using. Free plans (including student tiers and trials) are a major driver of observed conversational AI use in lower-income countries. In India, Bangladesh, and Pakistan, for example, the share of observed conversations on paid plans is more than ten times lower than in some of the developed OECD countries. In these countries, Internet data is likely to be a very significant component of the cost of using conversational AI. In low-adoption countries (the bottom quintile of countries by reach), a basic mobile data plan costs about 7\% of monthly gross national income (GNI) per capita, compared with under half a percent in the top quintile \citep{itu2024ipb}. That 7\% figure is well over the UN Broadband Commission's target that entry-level broadband services cost less than 2\% of monthly GNI per capita. In contrast, every high-adoption country meets this target. The higher burden of data plans in monthly budgets is mostly due to people in these countries having lower incomes, rather than data being more expensive in these geographies. The comparison therefore does not reveal whether data costs reduce conversational AI use directly and separately from everything else that comes with having lower incomes. A similar pattern held for earlier technologies: income accounted for most of the gap in computer and early Internet penetration in the 2000s, while telecommunications access prices explained relatively less \citep{chinn2007determinants}.

Cost also shapes which device people use. Most conversational AI use is on phones, and that share is highest where AI adoption reach is lowest. Conversations on phones are more likely in lowest-reach countries than in the top quintile by reach. This reflects wide differences in hardware access at home: only about 7\% of households in bottom-quintile countries have a computer, against roughly 79\% in the top quintile.\footnote{Household computer ownership benchmarks refer to International Telecommunication Union (ITU) Core Household Indicator HH4 (proportion of households with a computer).} Phones cost less than computers and do not rely on rare fixed home Internet connections. Conversational AI on a phone shapes both how often people use it for work and how they interact with it.

Relying on phones rather than computers also sharply separates everyday personal assistance from desk-based work. Across conversational AI interactions globally, conversations on desktop and laptop computers are 4.0 times as likely to be work-related as conversations on mobile phones, and desktop sessions also average 1.5 times as many \glossterm{tokens}{tokens} per conversation. Tasks such as multi-document drafting, spreadsheet analysis, and software development remain anchored to keyboards and large screens, so scarce computer access in mobile-first economies could be adding additional friction in using conversational AI for work.

Multimodal AI capabilities can help mitigate device-format and even education constraints in human-AI interactions, however. ATLAS 2.0 shows that outside the OECD, mobile users rely 1.2x more on image file uploads and 1.3x more on multimodal prompts than users in the OECD.\footnote{Detailed modality indicators (camera/image uploads, multimodal prompts, and two-way spoken conversations) are available only for the subset of mobile conversations in ATLAS 2.0 and cover 149 of 151 sample countries with at least 100 logged mobile conversations.} There is emerging evidence to suggest that this pattern could at least in part be driven by attempts to overcome text-entry frictions or literacy limitations. The share of multimodal prompts among all conversations is higher in countries with fewer average years of adult schooling. Furthermore, even at the same income and schooling levels, multimodal prompts are 4.2 percentage points higher in economies using non-Latin writing scripts, with a larger lift (+5.0 percentage points) for image file uploads specifically.\footnote{Across the 140 countries with available UNDP adult schooling and World Bank PPP GDP per capita data, the share of logged mobile conversations with a multimodal component correlates negatively with mean years of schooling ($r = -0.27$, $p = 0.001$). Controlling for log PPP GDP per capita and schooling via heteroskedasticity-robust OLS, non-Latin-script economies exhibit +5.0 percentage points higher mobile camera uploads ($t = +4.28$, $p < 0.0001$) and +4.2 percentage points higher share of multimodal prompts ($t = +4.04$, $p < 0.0001$).} However, the modality of interactions could also be affected by more physical work and household environments, such as inspecting crops, equipment, or storefronts in the developing world. Further research is clearly needed to better understand the main factors that shape ways in which people interact with AI across different countries, and the degree to which multimodal features can help compensate for fundamental barriers to using technology such as literacy.

\subsection{Task fit}
\label{sec:intl_task_fit}
As discussed in Section~\ref{sec:intl_access}, connectivity accounts for a large share of the cross-country disparity in AI reach, but it does not explain it away entirely. If we measured conversational AI adoption per Internet user rather than per capita, the reach gap between the top and low-adoption countries narrows from 26x to 7x. In this section, we ask how much of this remaining disparity among people already online reflects task fit: how closely current AI capabilities align with the tasks people perform at work and at home. Unlike the access barriers examined in Section~\ref{sec:intl_access}, which can be addressed through investment in infrastructure such as expanding networks or lower device and data costs, gaps driven by task fit tend to be far more persistent. Where low usage reflects a mismatch with local tasks, disparities are likely to endure unless an economy's job mix shifts toward AI-intensive roles, or alternatively from the supply side, unless AI capabilities evolve to serve a broader range of local tasks.

Economic research on \textit{appropriateness} helps explain why such mismatches can prevent technology adoption from converging even after direct access barriers fall \citep{atkinson1969new, basu1998appropriate, acemoglu2001productivity}. Because commercial innovation is directed toward the largest and wealthiest markets, new technologies are typically designed for the skills and factor endowments of high-income economies \citep{acemoglu2001productivity, acemoglu2002directed}. Agricultural technologies and seeds developed for temperate climates, pests, and pathogens, for example, yield smaller productivity gains in ecologically dissimilar regions \citep{moscona2025inappropriate}, just as complex industrial equipment and software built assuming abundant college-educated labor generate lower returns where skilled workers are scarcer \citep{caselli2006world}. Conversational AI follows a similar pattern: despite some documented adoption in physical occupations (Section~\ref{sec:work_ai}), its current capabilities fit office work far more naturally than manual labor. This aligns with occupational \textit{exposure scores}, which consistently find that the roles most exposed to---and best suited for---AI augmentation or automation are high-skill, information-intensive jobs \citep{eloundou2024gpts, cazzaniga2024genai}.

\begin{figure}[htbp]
  \centering
  \caption{Among online populations, both work and non-work AI use scale steeply with office and professional job shares}
  \includegraphics[width=0.98\textwidth,height=0.44\textheight,keepaspectratio]{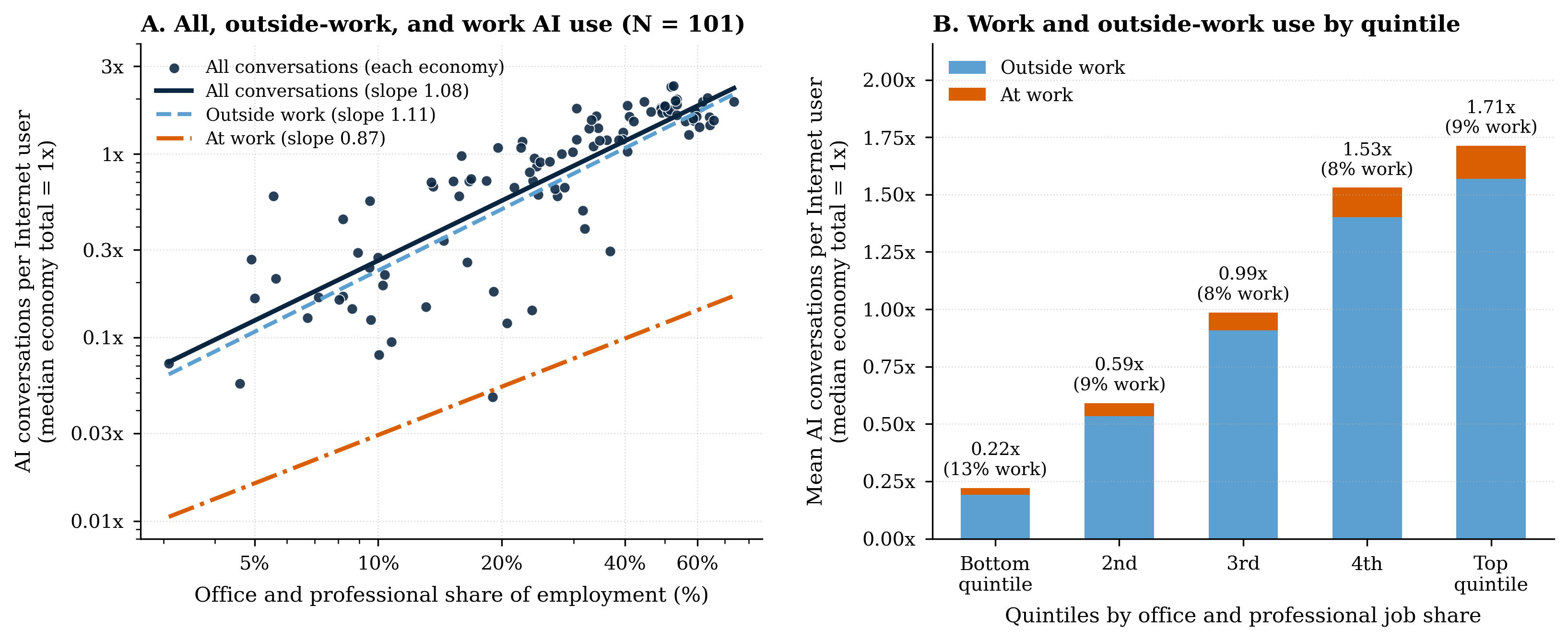}
  \label{fig:3_5}
  \fignotes{Cross-country relationship between AI conversations per Internet user (median economy = 1x) and each country/region's share of employment in office and professional occupations (ISCO-08 groups 1--4; N = 101 countries and territories, ILOSTAT (\citealp{ilo2025ilostat}) paired with ATLAS 2.0 conversational AI interactions, August 29--September 25, 2026, adjusted for Google's estimated local penetration). Panel A plots log--log OLS slopes for all (1.08), outside-work (1.11), and work-related (0.87) conversations; Panel B shows unweighted quintile means rising 7.8x from 0.22x (13\% work) in the bottom quintile to 1.71x (9\% work) in the top quintile. Office and professional occupations average 52\% of employment in high-income countries vs.\ 11\% in low-income countries. Sources: ATLAS 2.0 data, ILOSTAT (\citealp{ilo2025ilostat}), \citet{itu2024individuals}.}
\end{figure}

As discussed in Section~\ref{sec:work_ai}, office and professional roles, such as clerical workers and business professionals, have the highest AI usage relative to their share of employment, whereas manual and physical work, e.g., machine operators and farm workers,\footnote{The ISCO-SOC BLS crosswalk labels farmers and agricultural managers as Managers rather than Agriculture. We include them in the Agriculture or Farm workers in this and the following section.} remain under-represented. In this section, we focus on the four over-represented office and professional occupation groups, namely managers, professionals, technicians, and clerical workers.\footnote{``Office and professional occupations'' refers to ISCO-08 groups 1--4: managers, professionals, technicians, and clerical workers, respectively. These groups are over-represented in AI usage, as reported in Section~\ref{sec:work_ai}. The broader ``white-collar worker'' definition also includes ISCO group 5 (e.g., retail clerks, cooks, waiters, personal care workers, security guards). We exclude ISCO 5 here because it accounts for $<$2\% of global work-related AI conversations, and makes up a similar share of employment across country-groups, diluting the cross-country measure without affecting the findings in Section~\ref{sec:work_ai}.} Employment in these occupations varies across countries: they represent only 11\% of employment on average in low-income countries, compared with 52\% in high-income countries. For this reason, studies of AI exposure find that rich economies have higher exposure than emerging economies \citep{pizzinelli2023labor, cazzaniga2024genai}. Similarly, we find that conversational AI use per Internet user follows this occupational mix: in countries where more people work in office and professional jobs, more people use conversational AI for both work and non-work purposes (Figure~\ref{fig:3_5}).

Across all 101 countries in our sample with occupational employment data, office and professional occupations are the largest users of conversational AI for work, regardless of how large a share of the workforce they represent. Collectively, these occupations account for nearly 90\% of work-related AI conversations, compared with just 25\% of total employment. The pattern holds in both OECD and non-OECD countries. As a result, countries with large office workforces, such as France (59\% of workers) and the UK (64\%), generate far more work-related AI conversations per Internet user than economies dominated by manual labor. In India, office and professional workers make up 14\% of employment yet generate 91\% of work conversations. Conversely, in Bangladesh, India, Nigeria, and Pakistan, agricultural workers account for one-third to one-half of total employment, but agricultural tasks represent only 2\%--4\% of work-related conversations.

A country's share of office and professional jobs also tracks overall AI reach and AI usage outside of work, and appears to do so more closely than for consumer work usage.\footnote{In Table~\ref{tab:c_1}, the slope on office and professional jobs is significant for non-work conversations but not at 5\% for work AI conversations, likely reflecting excluded enterprise tools (Google Workspace, Gemini Enterprise, Vertex AI, Gemini API) in high-income offices, urban and institutional demand outside work, and ISCO 1--4 pooling.} Controlling for income, Internet access, and data prices, a country with twice the share of workers in office and professional occupations has 47\% more weekly AI users per capita (Appendix~\ref{app:cross_country}). One plausible mechanism linking occupational mix to non-work usage is a workplace spillover, in which computer-based office jobs introduce workers to AI tools that they subsequently adopt for personal tasks. Overall, these cross-country estimates are descriptive rather than causal, since income, job mix, schooling, and connectivity move closely together.

Even among non-work activities, the cross-country divide is uneven, reflecting differences in how homogeneous daily tasks are across economies. The volume of learning-related conversations per Internet user (such as studying and homework) is more uniform across adoption quintiles than other personal uses, indicating conversational AI fits students' and teachers' needs similarly across adoption levels. The share of Learning out of non-work conversations shrinks from 26\% in low-adoption countries to 13\% in high-adoption ones as other everyday AI uses expand. By contrast, non-work tasks tied to formal consumer markets and local institutions scale much faster: conversations about household matters, personal care, and shopping rise steeply with AI adoption and income tier, and queries on government services and civic obligations, led by permits, taxes, and public benefits, more than double their share of non-work use, from 1.0\% in low-income countries to 2.2\% in high-income ones.

Narrowing the adoption divide tied to task fit will take longer than closing the access gap, because it depends on how AI tools, institutions, and local economies evolve together. Expanding infrastructure and lowering device costs can bring people online relatively quickly (although they require substantial investment and coordination), whereas a country's sectoral and occupational mix reflects comparative advantage and transforms slowly---nor should countries be expected to converge on a single rich-world office job mix. There is also a feedback loop: as fast Internet reaches low-income countries, employment grows relatively more in higher-skill occupations \citep{hjort2019arrival}. Even so, because economies will rightly retain diverse mixes of agricultural, industrial, trade, and service work, narrowing usage disparities beyond connectivity is likely to depend both on developing AI tools to better fit non-office livelihoods and on institutional efforts, such as training the population, including non-office workers, in AI use or digital public infrastructure (e.g., digital ID, payment systems), that can broaden how AI can be useful in daily life. This aligns with the World Bank's \textit{World Development Report 2026} framework for lower-income economies: ``adopt, adapt, and advance''. It underscores that foundational infrastructure and off-the-shelf adoption must be paired with adapting AI tools to local languages, jobs, and institutions, because AI solutions cannot simply be transplanted from rich economies \citep{worldbank2026wdr}.

\subsection{Age}
\label{sec:intl_age}
This section summarizes differential AI use across age groups. For this analysis, we use signed-in adult (18+) Gemini App usage by age group with national population data.\footnote{Age-specific adoption reach is calculated from signed-in adult (18+) Gemini App users across the 150 of 151 sample countries with at least 100 age-classified conversations. Within each country, signed-in distinct-user age-bracket shares allocate penetration-adjusted weekly active Gemini App users across age brackets before dividing by World Bank 2025 population estimates.} Globally, adults aged 18 to 34 adopt AI at twice (2.0x) the per capita rate of adults aged 45 to 64. Adoption then drops sharply after retirement. This decline in adoption with age is in line with surveys of generative AI adoption \citep{bick2026arapid, humlum2025unequal} and echoes a familiar pattern from earlier technologies: younger adults build skills around the newest tools as they train and enter the workforce, whereas older workers closer to retirement have fewer working years ahead to recoup the upfront effort of learning a new technology \citep{chari1991vintage, friedberg2003impact}.

\begin{figure}[htbp]
  \centering
  \caption{Young adults outpace older cohorts nearly 4 times in AI usage across different levels of AI adoption reach}
  \includegraphics[width=0.98\textwidth,height=0.46\textheight,keepaspectratio]{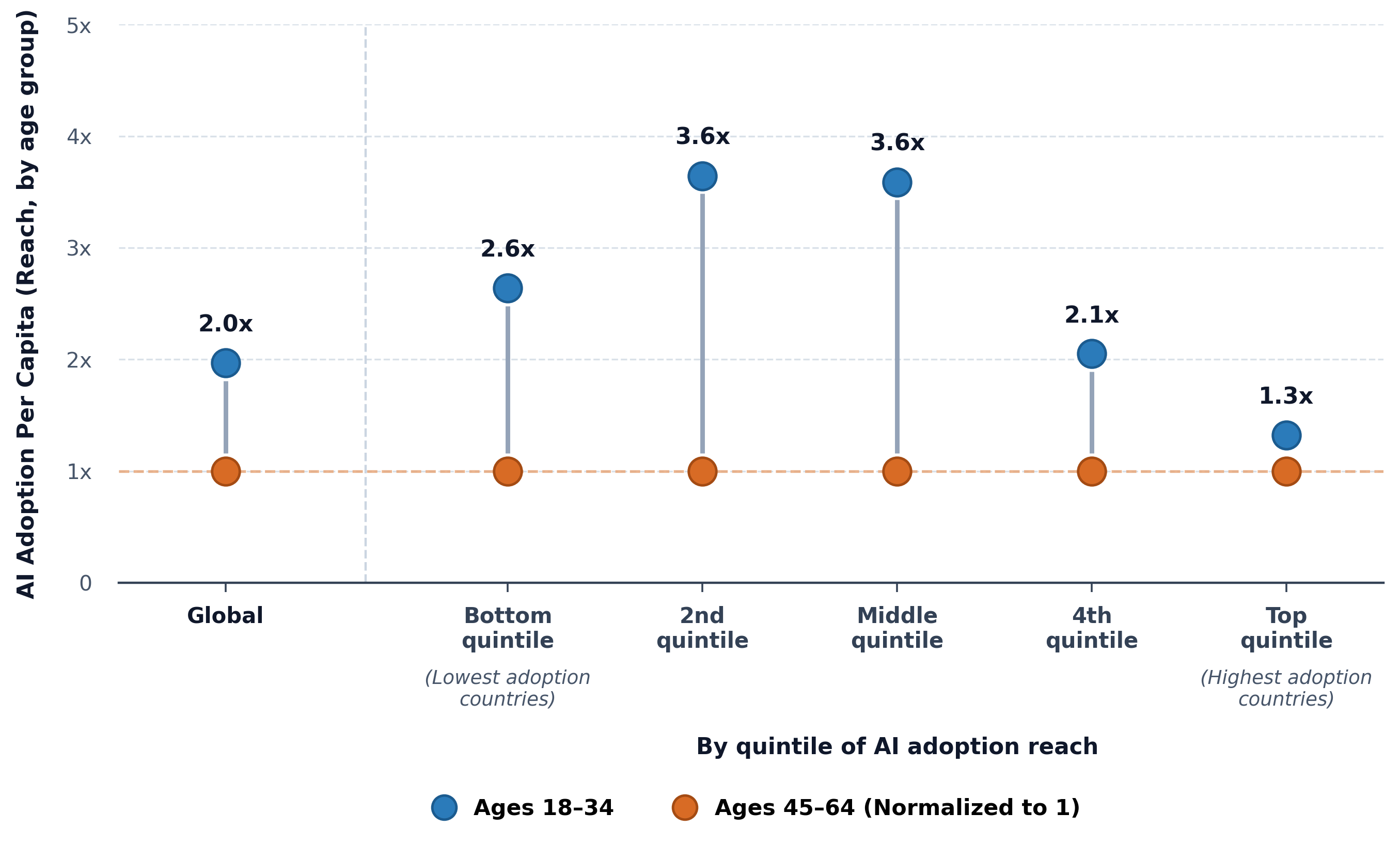}
  \label{fig:3_6}
  \fignotes{Blue dots show the ratio of AI adoption reach among adults aged 18--34 to reach among adults aged 45--64 (ages 18--34 / ages 45--64) globally (1.97x) and within each overall AI adoption reach quintile in September 2026 (2.64x, 3.64x, 3.59x, 2.05x, and 1.32x from Q1 to Q5 across N = 150 countries). Ratios are population-weighted within each quintile: for each age group, estimated weekly active users (allocated using signed-in distinct-user age shares) are summed across all countries in the quintile and divided by those countries' combined World Bank 2025 population in the same age group. Orange dots on the dashed 1x baseline normalize reach among ages 45--64 to 1.0x.}
\end{figure}

Younger adults' lead in AI use is consistent across countries, and is even starker in low-adoption countries than in high-adoption countries (Figure~\ref{fig:3_6}). In low-adoption countries, adults aged 18 to 34 adopt AI at 2.6x the rate of adults aged 45 to 64, rising to 3.6x in the second and middle quintiles.\footnote{Pooled across all 150 countries, reach among ages 18--34 is 1.97x reach among ages 45--64, and the ages 18--34 / ages 45--64 reach ratio is 2.00x higher in Q1 than in Q5 (2.76x higher in Q2 than in Q5).} In high-adoption countries, that ratio is only 1.3x. In other words, AI use in high-adoption countries extends broadly into middle age, while in low-adoption countries it is driven much more heavily by young adults.

\begin{figure}[htbp]
  \centering
  \caption{Cross-country AI reach gaps are narrowest among young adults (12x) vs.\ ages 45--64 (22x)}
  \includegraphics[width=0.98\textwidth,height=0.46\textheight,keepaspectratio]{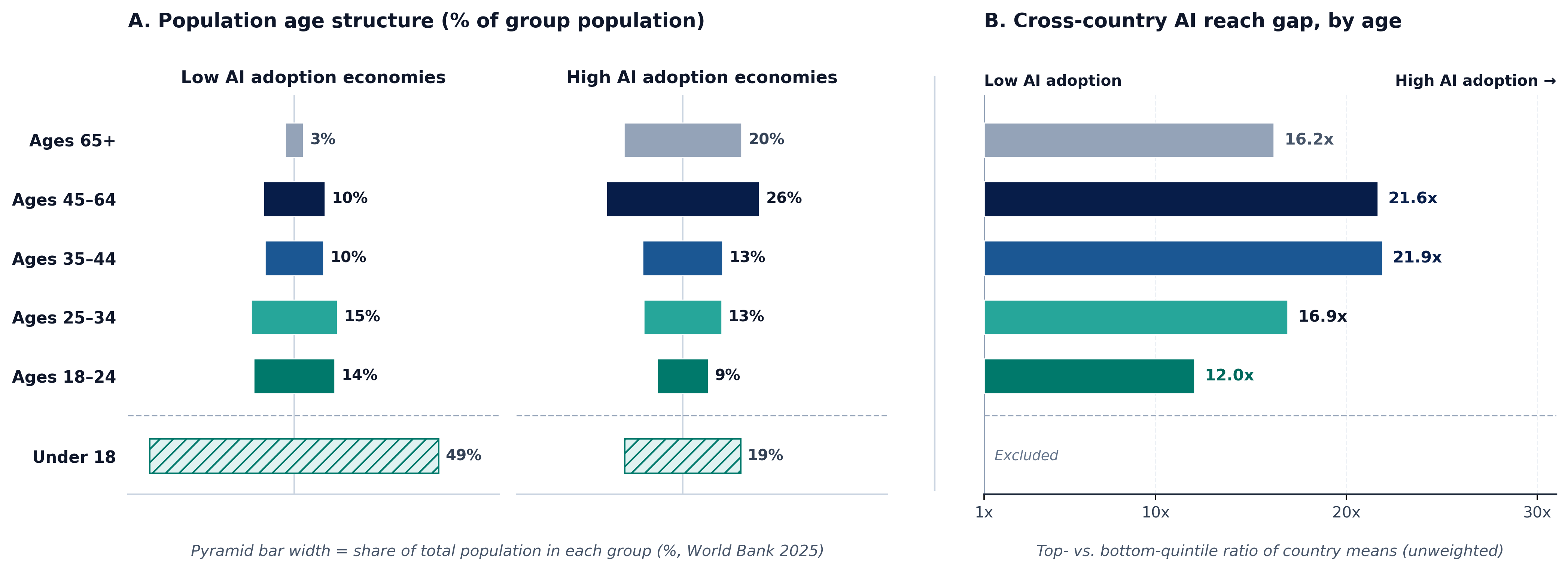}
  \label{fig:3_7}
  \fignotes{Comparison of high-adoption (top quintile, Q5) and low-adoption (bottom quintile, Q1) countries by overall AI adoption reach across N = 150 countries and territories with at least 100 age-classified signed-in adult (18+) Gemini App conversations (August 29--September 25, 2026). Panel A compares pooled \citet{worldbank2025wdi} total-population age structures for low-adoption economies (77\% under age 35, including 49\% under 18) versus high-adoption economies (46\% aged 45 and older, 19\% under 18). Panel B shows the top-to-bottom quintile ratio of unweighted country mean adult AI reach within each adult age bracket, allocating penetration-adjusted Gemini App weekly active users via signed-in distinct-user age shares. Under-18 users are excluded. Sources: ATLAS 2.0 data, \citet{worldbank2025wdi}.}
\end{figure}

High-adoption and low-adoption countries differ by their age pyramids as well as their adoption patterns (Figure~\ref{fig:3_7}, Panel A). High-adoption countries are mostly higher-income economies in the OECD, such as the Netherlands and Australia, along with hubs like Singapore. Low-adoption countries are mainly lower-income economies in Sub-Saharan Africa and South Asia, such as Ethiopia. These two have very different demographic profiles. In low-adoption countries, 77\% of the population is under age 35. In high-adoption countries, 46\% of the population is aged 45 and older.

The higher AI usage by younger adult cohorts in lower-adoption countries is not simply an artifact of their younger age pyramids. Turning from age gaps within countries (Figure~\ref{fig:3_6}) to gaps between high- and low-adoption countries within each age group, the cross-country AI reach gap varies sharply across the lifecycle (Figure~\ref{fig:3_7}, Panel B). The AI reach difference between high-adoption and low-adoption countries is narrowest among 18-to-24-year-olds, at 12.0x. It then widens across working age to 21.6x among 45-to-64-year-olds (and 21.9x among 35-to-44-year-olds). Past age 65, the gap narrows back to 16.2x. The narrow gap past age 65 is not due to older adults in low-adoption countries catching up; instead, AI use falls more than 2.5x after retirement in high-adoption countries.

While the gap between high-adoption and low-adoption countries is narrowest among young adults, a 12x difference still remains. We find that the largest part of this difference between young adults is due to the access constraint examined in Section~\ref{sec:intl_access} rather than weaker youth demand for AI. In high-adoption countries, 92\% of residents are online,\footnote{Measured using ITU national Internet access \citep[2024 via the World Bank;][]{itu2024individuals}, averaging 92.1\% in high-adoption versus 27.9\% in reporting low-adoption countries (a 3.3x access ratio).} more than three times the 28\% rate in low-adoption countries. Adjusting for national Internet access narrows the youth reach gap from 12x to roughly 3.6x per Internet user (3.2x on country medians). For young adults in low-adoption countries who are online, their AI uptake already looks closer to that of peers in high-adoption countries.

Looking ahead, 49\% of the population in low-adoption countries is under age 18, compared with 19\% in high-adoption countries. Those large under-18 cohorts mean a major wave of young people in low-adoption countries will soon enter the adult user pool. Combined with the narrower AI adoption gap among young adults, this demographic shift raises a key question for the future. Can youthful populations and generational turnover close the global AI divide as these cohorts grow older? The answer depends on two factors. First, it depends on whether high youth adoption is a lasting generational habit or a temporary effect tied to schooling. Second, it depends on how connected incoming young cohorts will be in the future. On the first question, a single cross-section cannot separately identify \glossterm{lifecycle_cohort}{lifecycle (age) effects from generational (cohort) effects}. On one hand, current use among 18-to-24-year-olds leans heavily toward schooling, where cross-country gaps are small, while only 7\% of their conversations are work-related. The work-related share rises to 10\% at ages 35 to 44 before falling past retirement. This raises the risk that youth adoption could fade once students leave school and enter jobs with lower AI task fit. On the other hand, historical evidence from US university students who started using the Internet in the mid-1990s shows they kept using it after graduation and helped bring their households online \citep{goldfarb2006universities}, indicating a lasting habit. Early habits can last if wider connectivity and adaptable tools support young people as they move into work.

\begin{figure}[htbp]
  \centering
  \caption{Lasting generational habits and wider youth connectivity could cut the reach gap between high- and low-adoption countries from 26x to $\sim$10x by 2050}
  \includegraphics[width=0.98\textwidth,height=0.48\textheight,keepaspectratio]{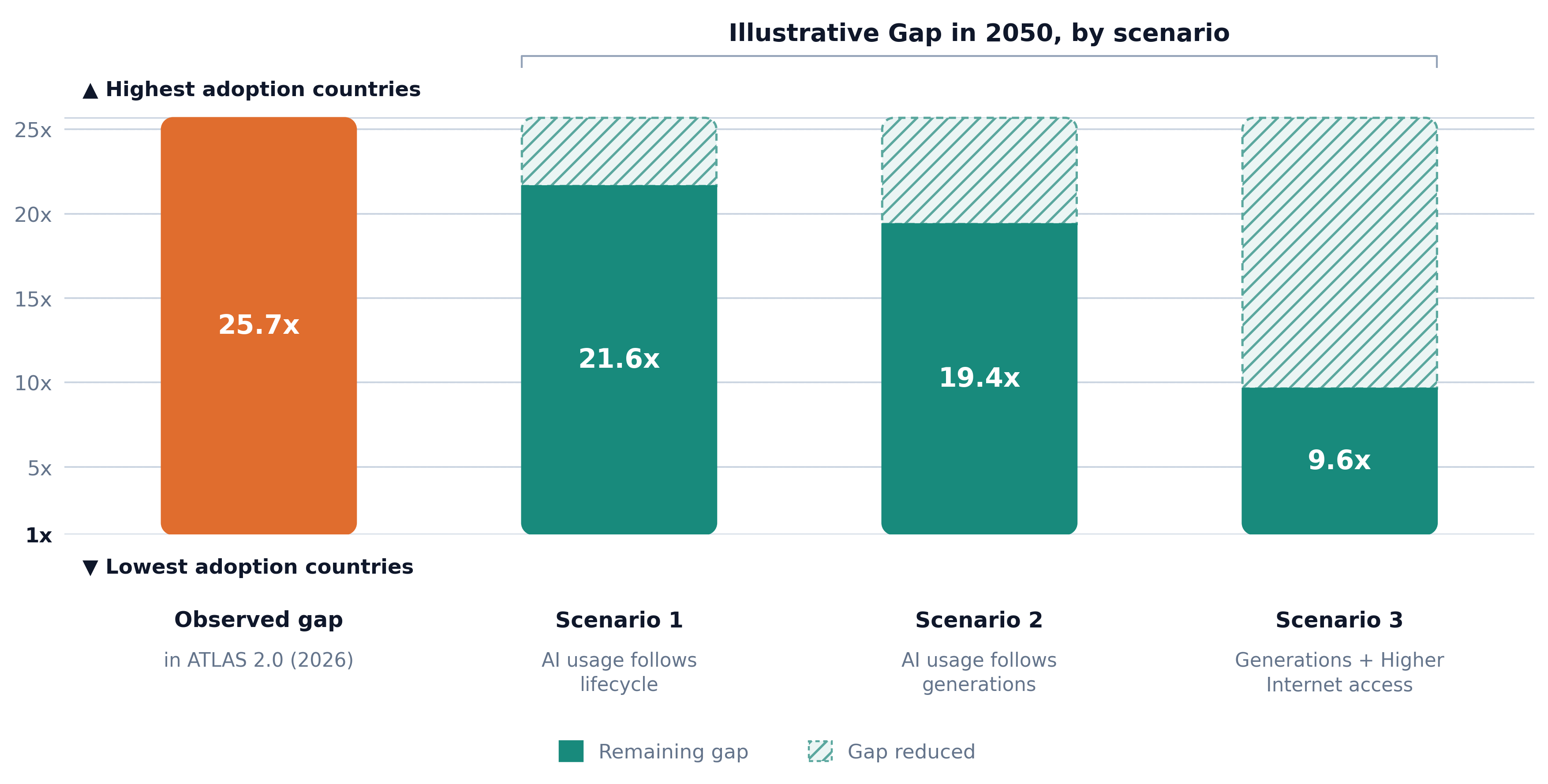}
  \label{fig:3_8}
  \fignotes{Projected ratio of average weekly AI users per capita between the top and bottom quintiles of countries from September 2026 through 2050 across 150 countries, combining 2026 adoption rates by age with United Nations population projections. Scenario 1 assumes adults' AI usage falls as they age to match older age groups today, so only population age structures change (21.6x in 2050). Scenario 2 assumes young adults keep their current usage rates as they age through working life, while each incoming cohort of 18-year-olds starts at its country's 2026 rate (19.4x in 2050). Scenario 3 assumes, in addition, that expanding Internet access gradually closes the youth connectivity gap for incoming 18-year-olds by 2050, bringing youth adoption disparities closer to the connected-youth benchmark (9.6x in 2050).}
\end{figure}

To explore how these forces could play out, we build three illustrative scenarios through 2050 (Figure~\ref{fig:3_8}). These scenarios are not forecasts or predictions. They simply combine 2026 age-specific adoption rates across 150 countries with UN population projections. In reality, the diffusion of a new technology like AI will be far more complex. Still, these scenarios are useful for isolating the relative roles of demographics, lasting generational habits, and youth connectivity in narrowing the global AI divide:

\begin{itemize}
  \item \textbf{Scenario 1 (Lifecycle effect):} In this scenario, we assume each age group keeps its 2026 AI usage rate. Incoming cohorts start at their country's 2026 young-adult rate when they turn 18, but their usage drops as they grow older to match today's older age groups. That reflects a world where today's narrower gap among young adults is purely a temporary life-stage effect like schooling, leaving only population age structures to change over time.
  \item \textbf{Scenario 2 (Lasting generational habits):} In contrast, we assume young adults keep their current AI usage rates as they age through working life, while each new cohort of 18-year-olds enters at its country's 2026 18-to-24-year-old rate. That reflects a world where early AI use becomes a lasting generational habit that carries over from school into work.
  \item \textbf{Scenario 3 (Lasting habits plus youth connectivity):} Building on Scenario 2, we assume young adults keep their usage rates through working life while national Internet access in low-adoption countries converges linearly toward high-adoption levels (95\%) by 2050. As connectivity expands, each incoming cohort of 18-year-olds enters at a proportionally higher adoption rate, further narrowing the youth entry gap toward the $\sim$3.6x connected-youth benchmark, while already-adult cohorts carry forward their earlier rates.
\end{itemize}
Figure~\ref{fig:3_8} shows how the per capita AI reach gap between high-adoption and low-adoption countries (the top and bottom countries in reach quintiles today) evolves from 2026 to 2050 under each scenario. Today, that gap stands at 25.7x per capita, or 16.9x per adult. In Scenario 1, the gap narrows only modestly, to 21.6x by 2050. That drop is mostly mechanical. Falling fertility shrinks the under-18 share in low-adoption countries, while high-adoption countries age into the low-usage 65-and-older bracket. Measured per adult (18+), Scenario 1 barely moves the gap, from 16.9x to 16.2x. In Scenario 2, lasting generational habits lower the per capita gap further, to 19.4x. Per adult, the gap falls to 14.5x. Roughly two-thirds of the per capita decline is therefore demographic rather than behavioral. Carrying today's young adults' higher usage longer into working life lifts AI reach in low-adoption countries as older, lower-usage cohorts age out. Even so, the gap remains wide for two reasons. First, incoming 18-year-olds in low-adoption countries still start from a 12x youth gap because most are not yet online. Second, high-adoption countries also get a lift because their younger cohorts use AI more than today's 45-to-64-year-olds and carry those higher rates into middle age. In Scenario 3, expanding youth Internet access drives most of the real catch-up. It cuts the per capita gap by nearly two-thirds, to 9.6x. Per adult, the gap falls by more than half, to 7.2x. Bringing unconnected young people online nearly doubles reach in low-adoption countries while leaving already-connected high-adoption countries largely unchanged.

Even in Scenario 3, a roughly tenfold gap remains by 2050. Generational turnover takes decades, and connected youth still face the task-fit barriers examined in Section~\ref{sec:intl_task_fit}. These scenarios show that young populations alone will not close the global AI divide. Expanding youth Internet access is the main lever, while generational turnover helps only if young adults keep using AI as they move from school into work. Over the coming decade, hundreds of millions of young people in low-adoption countries will enter adulthood and the workforce. Turning this wave into lasting catch-up requires pairing wider, more affordable Internet access with AI capabilities better suited to their livelihoods, including voice and camera tools in local languages and practical applications beyond office work.

\section{Within National Borders: Sub-National Diffusion and Local Economies}
\label{sec:subnational}
A longstanding debate in urban economics asks whether digital technologies flatten geographic disparities by lowering communication costs or reinforce the agglomeration advantages of dense, skill-abundant cities \citep{gaspar1998information, forman2005location, glaeser2009wealth}. Whereas the creation of frontier technologies and specialized technical hiring historically originate in a handful of pioneer metropolitan hubs and disperse slowly over decades \citep{kalyani2025diffusion}, general-purpose digital tools can in principle reach users wherever connectivity exists. Section~\ref{sec:international} showed wide cross-country disparities in conversational AI reach are closely tied to Internet access and occupational structure, raising the question of how adoption behaves \textit{inside} national borders. Examining sub-national variation, among communities that share national languages, institutions, and regulatory environments, allows us to test whether conversational AI remains confined to urban office centers or diffuses into rural regions and adapts to local economic structures.

Using sub-national location data in ATLAS 2.0, we measure conversational AI reach, depth, and the mix of work-related tasks across states, provinces, and rural districts in September 2026. Our analysis spans more than 40 million de-identified conversational AI interactions across two complementary geographic scopes: first, we examine how much AI usage concentrates in primary cities worldwide using first-level states, provinces, and metropolitan areas across 87 economies with at least 10 million residents; second, we focus on the United States and Europe, where most of the population is already connected to the Internet, using 50 US states and 1,445 small regions across 36 European countries and territories (nested within 324 broader regions). Throughout, we track the same two adoption margins defined in Section~\ref{sec:international}: AI adoption reach (weekly active users per capita, adjusted for Google's national conversational AI penetration) and AI adoption depth (weekly conversations per active user), alongside each region's occupational mix of work-related conversations.

To place these regional AI patterns in economic context, we pair ATLAS 2.0 usage with official sub-national statistics from three main sources. For the 87-economy global sample, sub-national population shares come from GeoNames and official national censuses, alongside the World Bank income classifications and ITU Internet-access benchmarks introduced in Section~\ref{sec:international}. For the United States, state populations come from US Census Bureau 2024 population estimates; urban--rural tiers follow 2020 US Census urban population shares (grouping states into highly urban at over 80\% urban, intermediate at 65\%--80\%, and least urban or predominantly rural below 65\%\footnote{Only four US states have rural population shares above 50\%: Vermont, Maine, West Virginia, and Mississippi. To avoid small sample impacts, we expanded this group to include 11 additional states with the largest rural population shares: Montana, Arkansas, South Dakota, Alabama, New Hampshire, Kentucky, North Dakota, Wyoming, Iowa, Oklahoma, and Alaska.}); and state-level median household income and college attainment (bachelor's degree or higher) come from the 2024 US Census Bureau American Community Survey (ACS). For Europe, regional populations, regional GDP per capita, coastal classifications, and population-density tiers---urban ($\geq$300 inhabitants/km$^2$), intermediate (100--300/km$^2$), and rural ($<$100/km$^2$)---come from Eurostat regional statistics (with World Bank administrative boundaries used for non-European local-economy benchmarks in Section~\ref{sec:subnational_local}). Section~\ref{sec:subnational_regional} documents regional disparities in adoption reach and depth, Section~\ref{sec:subnational_local} examines how work-related AI usage reflects local specialization, and Section~\ref{sec:subnational_divide} synthesizes what these within-country patterns imply for geographic digital divides.

\subsection{Disparities in AI diffusion at the regional level}
\label{sec:subnational_regional}
\begin{figure}[htbp]
  \centering
  \caption{In low-adoption countries, the top region has nearly 5 times the national average of AI users, narrowing to 1.3 times as national reach expands}
  \includegraphics[width=0.98\textwidth,height=0.46\textheight,keepaspectratio]{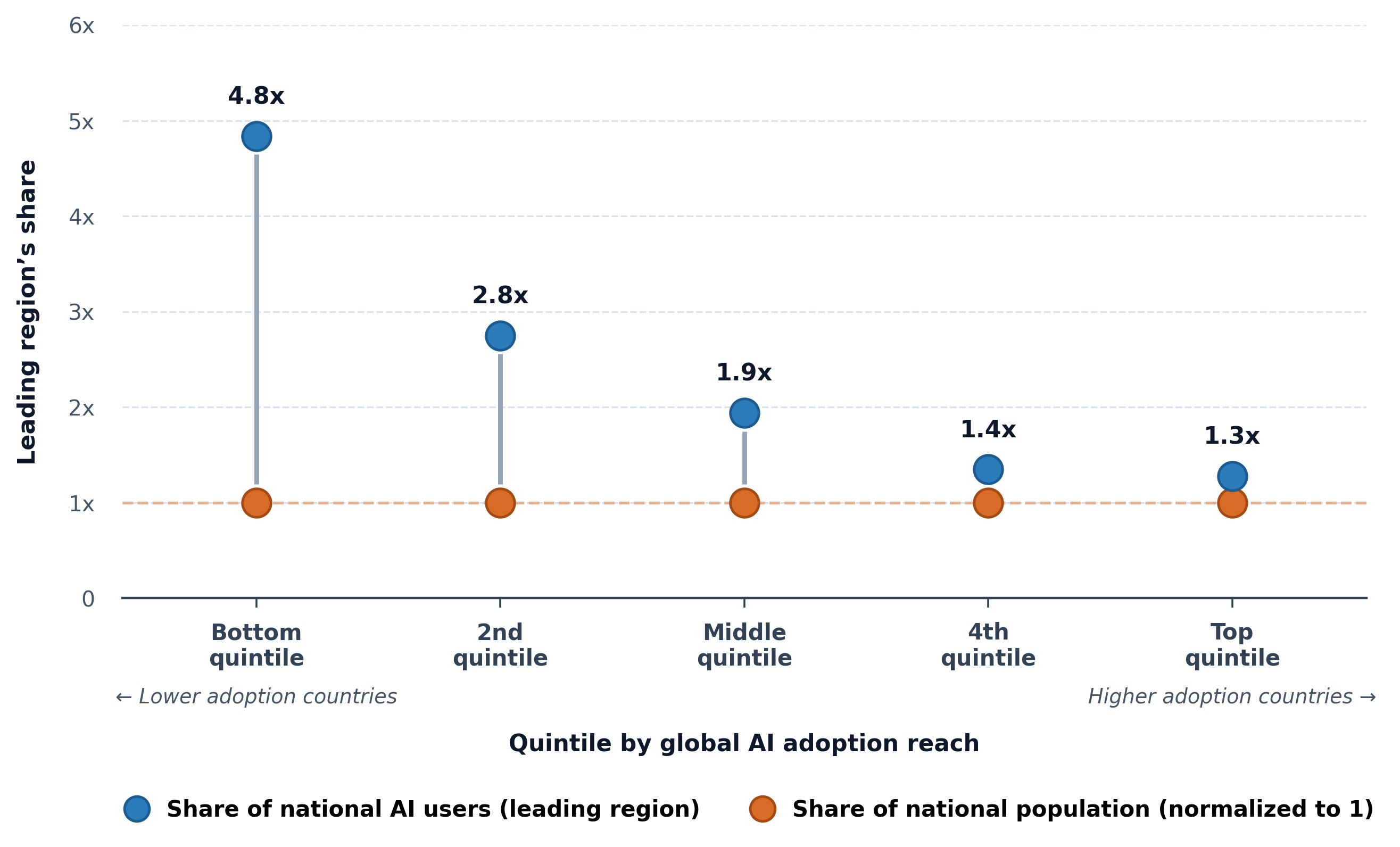}
  \label{fig:4_1}
  \fignotes{This figure shows the over-representation of weekly active conversational AI users (adjusted for Google penetration) in each economy's leading sub-national region by AI user share, across global AI adoption reach quintiles in ATLAS 2.0 (September 2026). Blue dots show the ratio of the leading region's average share of national AI users to its average share of national population; orange dots on the dashed 1x baseline normalize each leading region's population share to 1.0x (parity between AI user share and population share). Sample covers N = 87 economies with $\geq$10 million inhabitants, $\geq$2 regions, and $\geq$500 geo-tagged interactions.}
\end{figure}

The diffusion of conversational AI within countries, whether it stays concentrated or spreads geographically, follows the cross-country access divide documented in Section~\ref{sec:international} (Figure~\ref{fig:4_1}). We find that in economies where AI adoption reach (users per capita) is lowest, AI usage remains heavily concentrated in a single sub-national region (state, province, or metropolitan area). To measure this, we examined 87 economies with at least 10 million residents. For each economy, we identified the single administrative region with the largest share of AI users and compared its share of national weekly active AI users with its share of the national population. In low-adoption countries, we find AI adoption reach to be concentrated in a single region: the leading region for AI usage (state, province, or metropolitan area) accounts on average for 70.5\% of weekly active users despite holding just 14.6\% of the national population, over-representing AI users by a factor of 4.8x. Figure~\ref{fig:4_1} shows the over-representation ratio of the leading region of the country across the global quintiles of AI adoption reach.\footnote{Regional user shares cover first-level administrative regions across economies with at least 10 million residents and at least two sub-national regions in our data (excluding Azerbaijan, where geo-tagged data resolve to a single region). The 10-million cutoff excludes city-states and small economies where a single urban region accounts for most or all of the population, leaving little geographic spread to measure. Regional population shares come from GeoNames and official national censuses. Whereas Section~\ref{sec:international} uses only the larger of the two conversational AI surfaces to avoid double counting national adoption levels, here we sum weekly active users across both (with Gemini App adjusted for Google's estimated national penetration) so within-country shares reflect all observed usage; applying Section~\ref{sec:international}'s larger-surface rule per region yields nearly identical quintile ratios. Because sub-national location relies in part on IP addresses, leading-region shares may be overstated in lower-connectivity economies where Internet traffic is routed through gateways in the capital. Restricting to interactions not located solely via IP routing produces a similar decline, from 4.3x in the bottom quintile to 1.2x in the top.} This over-representation factor falls steadily as national reach expands, dropping to 2.75x in the second quintile, 1.94x in the middle, and 1.35x and 1.28x in the top two quintiles. We see a similar pattern across income tiers, with high geographic concentration of AI users in low-income countries,\footnote{Appendix~\ref{app:income_concentration} (Figure~\ref{fig:b_1}) reports the corresponding breakdown by World Bank income group (4.77x in low-income economies to 1.34x in high-income economies).} reflecting the well-established correlation between income and AI adoption reach (Section~\ref{sec:international}).

The geographic concentration of AI in lower-adoption countries reflects the same factors that shape cross-country adoption in Section~\ref{sec:international}: Internet access and user mix. First, Internet infrastructure and affordable data reach towns along cable fiber routes well before rural areas \citep{hjort2019arrival}. Second, early adopters of modern technologies, e.g., university students, civil servants, and office professionals, tend to cluster around the primary metropolis \citep{glaeser2009wealth}. We next look into how AI adoption and usage depth diffuses across regions in the United States and European economies, both high-connectivity economies.

\begin{figure}[htbp]
  \centering
  \caption{Differences in AI adoption reach between urban and predominantly rural regions in Europe and the US are modest compared with differences across countries}
  \includegraphics[width=0.98\textwidth,height=0.46\textheight,keepaspectratio]{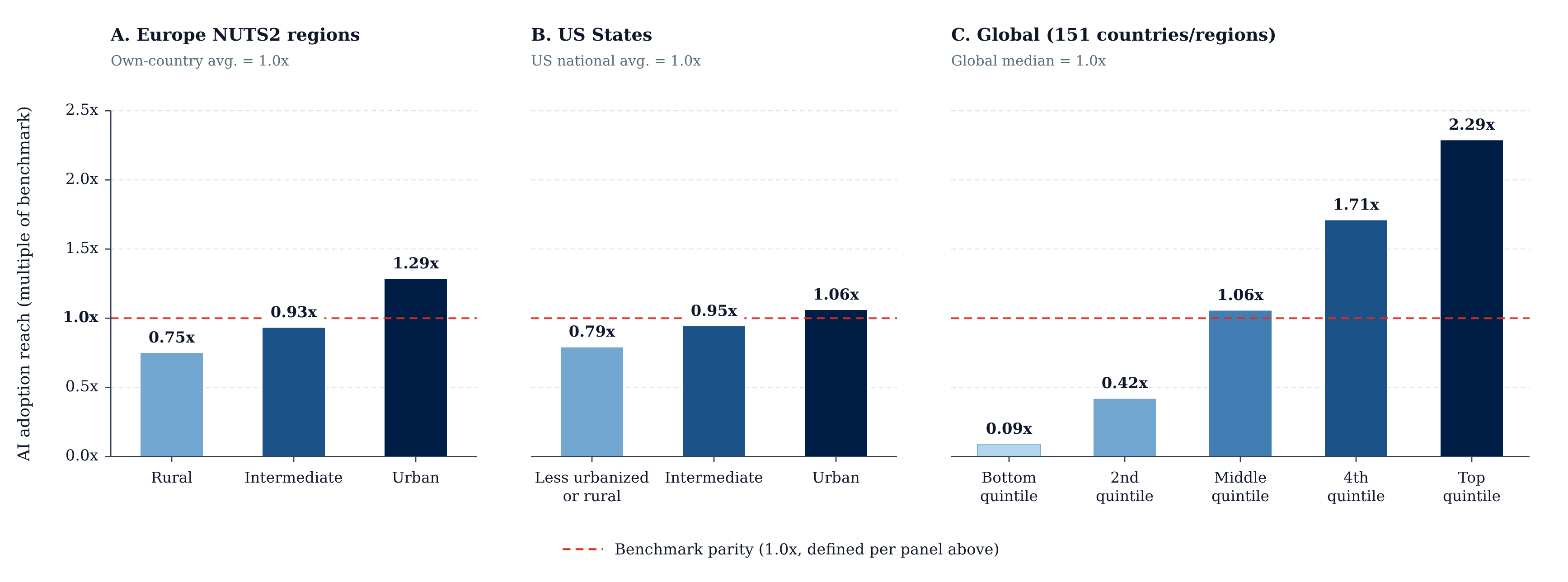}
  \label{fig:4_2}
  \fignotes{Weekly active conversational AI users per capita (adjusted for Google's national penetration; August 29--September 25, 2026), indexed to each panel's 1.0x benchmark (dashed line). Panel A: population-weighted averages across 324 European NUTS2 regions (36 countries/territories) vs.\ own-country average, by Eurostat density ($<$100, 100--300, and $\geq$300 inhabitants/km$^2$). Panel B: population-weighted averages across 50 US states (excluding DC) vs.\ US national average, by 2020 Census urban share ($<$65\%, 65\%--80\%, and $>$80\%). Panel C: unweighted quintile means across 151 countries/territories vs.\ the global median. Sources: ATLAS 2.0 data, Eurostat, US Census Bureau, \citet{worldbank2025wdi}.}
\end{figure}

In the well-connected United States and European economies, where national Internet access exceeds 80\% in every country and averages over 90\%, regional disparities in AI adoption appear mainly in reach, or how many people use AI each week. By contrast, depth, or how often active users engage, is nearly uniform everywhere. Across the 50 US states, the top fifth average 1.5x as many weekly users per capita as the bottom fifth. Along urban--rural lines, highly urban states record roughly 1.3x the median reach of least urban or predominantly rural states.\footnote{Because US states aggregate both urban and rural residents, this state-level comparison could understate finer local urban--rural differences.} Europe shows a similar pattern across its regions, though with a wider population-weighted urban--rural spread (Figure~\ref{fig:4_2}). On a population-weighted basis across NUTS2 regions, urban areas average 1.7x as many weekly users per capita as rural areas overall and 1.9x for work-related use.\footnote{Comparing median NUTS2 regions within each country yields a narrower 1.2x gap, from 0.95x in rural regions to 1.13x in urban regions.} Even this gap may be inflated by daytime commuters, whose workplace AI usage is recorded in cities rather than where they live. Once people adopt conversational AI, however, they use it at nearly the same intensity regardless of location. Weekly conversation volume per active user is virtually identical across urban and rural areas in both the US and Europe.

Put in context, these regional gaps are smaller than global disparities in AI adoption and track existing differences in income and education. A 1.3x to 1.7x urban--rural gap is a small fraction of the 26x divide separating the top and bottom fifths of countries worldwide (Figure~\ref{fig:4_2}; Section~\ref{sec:international}).\footnote{In Figure~\ref{fig:4_2} (Panel B), both the intermediate (0.95x) and less urbanized or rural (0.79x) US state tiers fall below 1.0x because more than half (56\%) of the US population lives in the 18 urban states ($>$80\% urban), placing the population-weighted national average close to the urban tier (1.06x). Normalizing instead to the median US state centers the three tiers at 0.85x, 1.01x, and 1.13x while leaving the 1.3x urban--rural gap unchanged.} Sub-national AI adoption mirrors broader economic geography. Across US states, the 1.5x spread in weekly AI users per capita matches state-level differences in median household income (1.5x) and college attainment (1.5x). In Europe, the 1.7x population-weighted urban--rural gap in AI reach is narrower than the roughly 2x gap in nominal regional GDP per capita.

\begin{figure}[htbp]
  \centering
  \caption{Within European countries, urban regions have more AI users per capita than rural regions, while usage depth per active user is nearly equal}
  \includegraphics[width=0.98\textwidth,height=0.52\textheight,keepaspectratio]{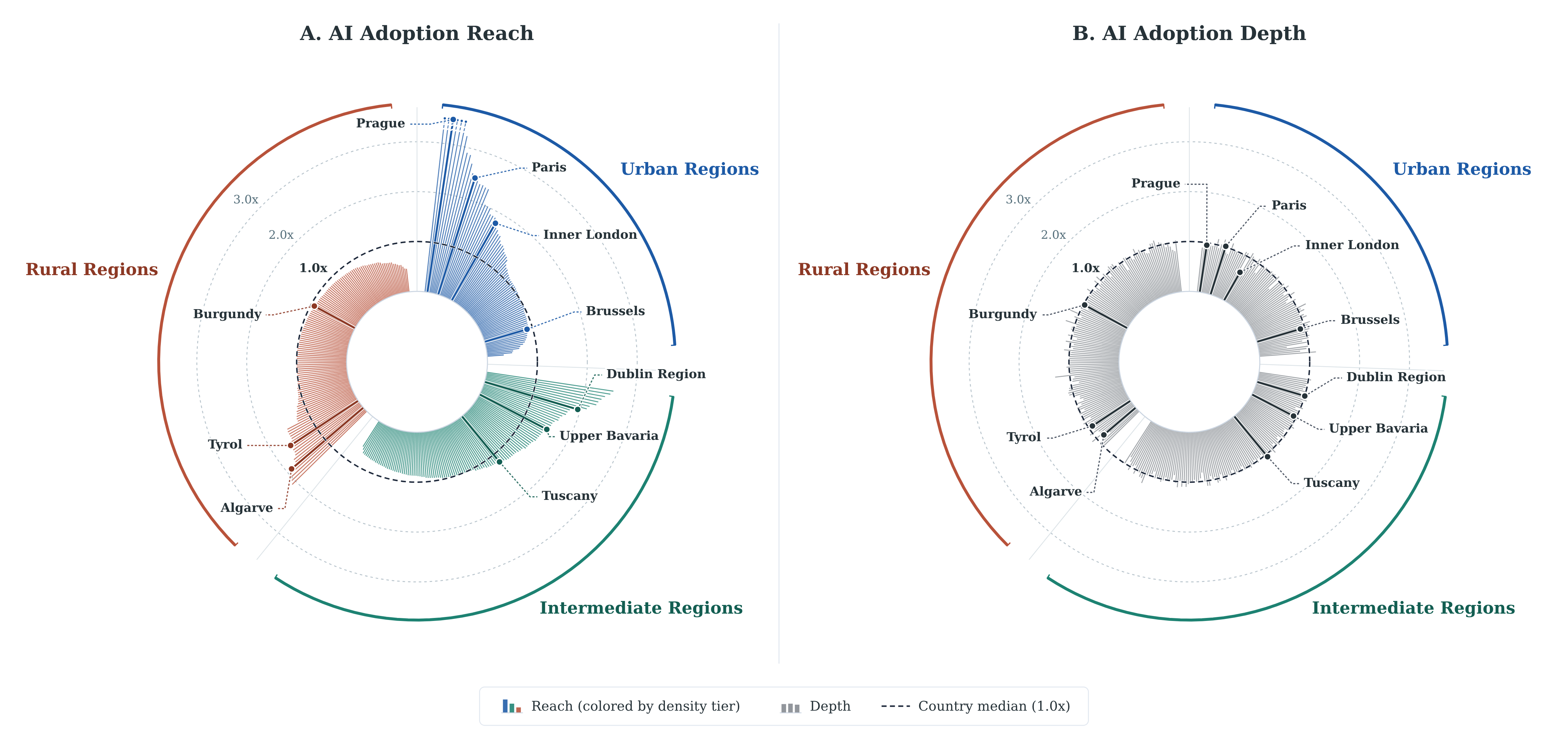}
  \label{fig:4_3}
  \fignotes{AI adoption reach (Panel A, colored bars) and usage depth (Panel B, gray bars) across 324 European NUTS2 regions in 36 countries and territories (Aug 29--Sep 25, 2026), grouped by population density---urban ($\geq$300/km$^2$), intermediate (100--300/km$^2$), and rural ($<$100/km$^2$)---and sorted clockwise by reach. Bars start at zero on a shared linear scale relative to each country or territory's median (1.0x, dashed circle); six urban hubs are capped at 3.5x. Reach is weekly active AI users per capita (penetration-adjusted Gemini App plus Search AI Mode); depth is weekly conversations per active user across both surfaces. Excludes two regions below privacy thresholds ($<$50 users or $<$200 conversations). Sources: ATLAS 2.0 data, Eurostat.}
\end{figure}
Even so, these local gaps remain significant. Over 90\% of Europe's regional variation in AI reach occurs within individual countries rather than between them (Figure~\ref{fig:4_3}, Panel A). This mirrors Europe's real regional GDP per capita, where roughly three-quarters of total inequality is also within-country.\footnote{We decompose total population-weighted inequality across European regions into a between-country component (differences in national averages) and a within-country component (dispersion among regions inside each country). For conversational AI adoption reach (weekly active users per capita, adjusted for local Google AI penetration), within-country differences account for 93\% of total regional variation across NUTS2 regions and 97\% across finer NUTS3 regions. Applying the same population-weighted Theil decomposition to Eurostat NUTS3 GDP per capita across our matched sample ($N = 1,417$ regions in 34 countries; $N = 1,132$ in the EU27), scaled to real purchasing-power terms using national PPP-to-nominal GDP per capita ratios, yields a within-country share of 78\% (71\% to 74\% by log-variance, versus 39\% to 43\% in unadjusted nominal euros).} This echoes a broader pattern across advanced economies, where gaps between prosperous metropolitan hubs and lagging regions within the same country have become a primary axis of spatial inequality \citep{moretti2012new, iammarino2019regional}.

Similar to the early spread of basic commercial Internet access across US counties \citep{forman2005location}, conversational AI is diffusing broadly once connectivity is in place. It is not exclusive to dense metropolitan regions. At the same time, it differs in an important way from traditional computer use. Using telemetry from 40 million US Windows devices, \citet{pereira2024new} find wide urban--rural and within-metro gaps in intensity and complexity of household software use. Those gaps are widest for advanced creative and computational tools, and they persist even where broadband is nearly universal. In conversational AI, by contrast, rural and urban users engage at virtually the same weekly depth (Figure~\ref{fig:4_3}, Panel B).

\subsection{Local economies and work-related AI}
\label{sec:subnational_local}
Given that rural and urban populations across the United States and Europe adopt conversational AI at comparable rates and similar weekly number of conversations, a natural question is whether the \textit{content} of their AI usage varies across local economies. We focus on work-related conversations, which tend to reflect local livelihoods and industry mix. If conversational AI were applicable solely to standardized corporate office workflows, work-related conversations outside major cities would simply replicate metropolitan task mixes at slightly lower per capita volume. Analyzing 706,861 geo-mapped work-related conversations across 1,445 sub-regions in our 36-country European sample---where Internet access is widespread---allows us to compare the occupational tasks that rural, intermediate, and urban workers bring to conversational AI.

\begin{figure}[htbp]
  \centering
  \caption{In rural regions, work-related AI usage skews toward farming, skilled trades, and local services}
  \includegraphics[width=0.98\textwidth,height=0.46\textheight,keepaspectratio]{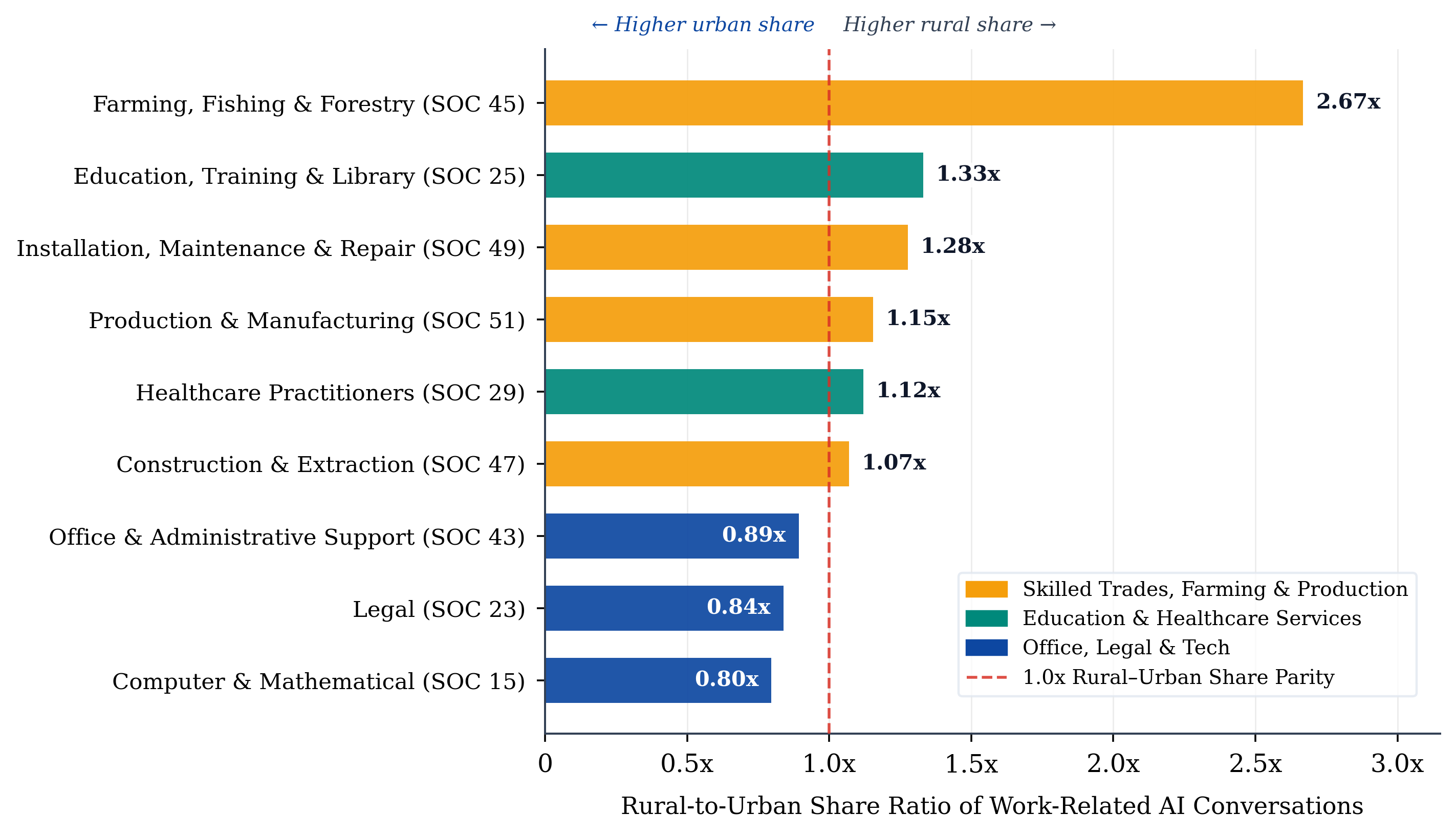}
  \label{fig:4_4}
  \fignotes{Ratio of each 2-digit SOC occupational family's share of work-related conversational AI interactions in predominantly rural ($<$100 inhabitants/km$^2$) versus predominantly urban ($\geq$300 inhabitants/km$^2$) Eurostat NUTS3 regions in September 2026 (1,445 regions across 36 European countries/regions; 706,861 geo-mapped work conversations satisfying ATLAS privacy thresholds; dashed line = 1.0x rural--urban share parity).}
\end{figure}

Administrative, managerial, and professional occupations account for the majority of work-related AI conversations in every population density tier, representing 86.7\% of work conversations in predominantly rural European regions compared with 88.3\% in predominantly urban regions, where computer and mathematical (0.80x), legal (0.84x), and office and administrative support (0.89x) occupations account for larger shares (Figure~\ref{fig:4_4}). Relative to urban centers, however, rural areas devote 26\% more of their work-related conversations to farming, construction, installation and repair, and manufacturing, with the combined share rising from 7.6\% in cities to 8.8\% in intermediate regions and 9.6\% in rural regions. Relative to per-occupation shares of AI usage observed in urban regions, rural work-related AI usage over-indexes most strongly in farming, fishing, and forestry (2.67x), education and training (1.33x), and installation, maintenance, and repair (1.28x, representing 5.4\% of all rural work conversations), alongside production and manufacturing (1.15x), healthcare practitioners (1.12x), and construction and extraction (1.07x).\footnote{These specialization ratios compare occupational shares of AI work conversations across regions rather than per-worker adoption rates. Because overall work-related AI reach is higher in cities, a rural ratio above 1.0x shows that AI usage adapts directionally to local industries, not necessarily that rural workers adopt AI at higher per-worker rates.} Consistent with task-based models of occupational work \citep{autor2003skill, autor2015why}, even manual and skilled-trade occupations bundle physical execution with non-routine cognitive planning, diagnostics, and regulatory documentation. Work conversations in these rural-over-indexed occupations do not aim to automate physical labor. Instead, they complement tasks such as crop and livestock management, agricultural machinery maintenance and parts procurement, heavy-duty diesel diagnostics, electrical installation and troubleshooting, food-safety and winemaking quality control, classroom curriculum planning, and clinical or veterinary documentation.

\begin{figure}[htbp]
  \centering
  \caption{Regional AI usage patterns mirror local economies; for example, AI users in coastal areas lean toward maritime-related work}
  \includegraphics[width=0.98\textwidth,height=0.46\textheight,keepaspectratio]{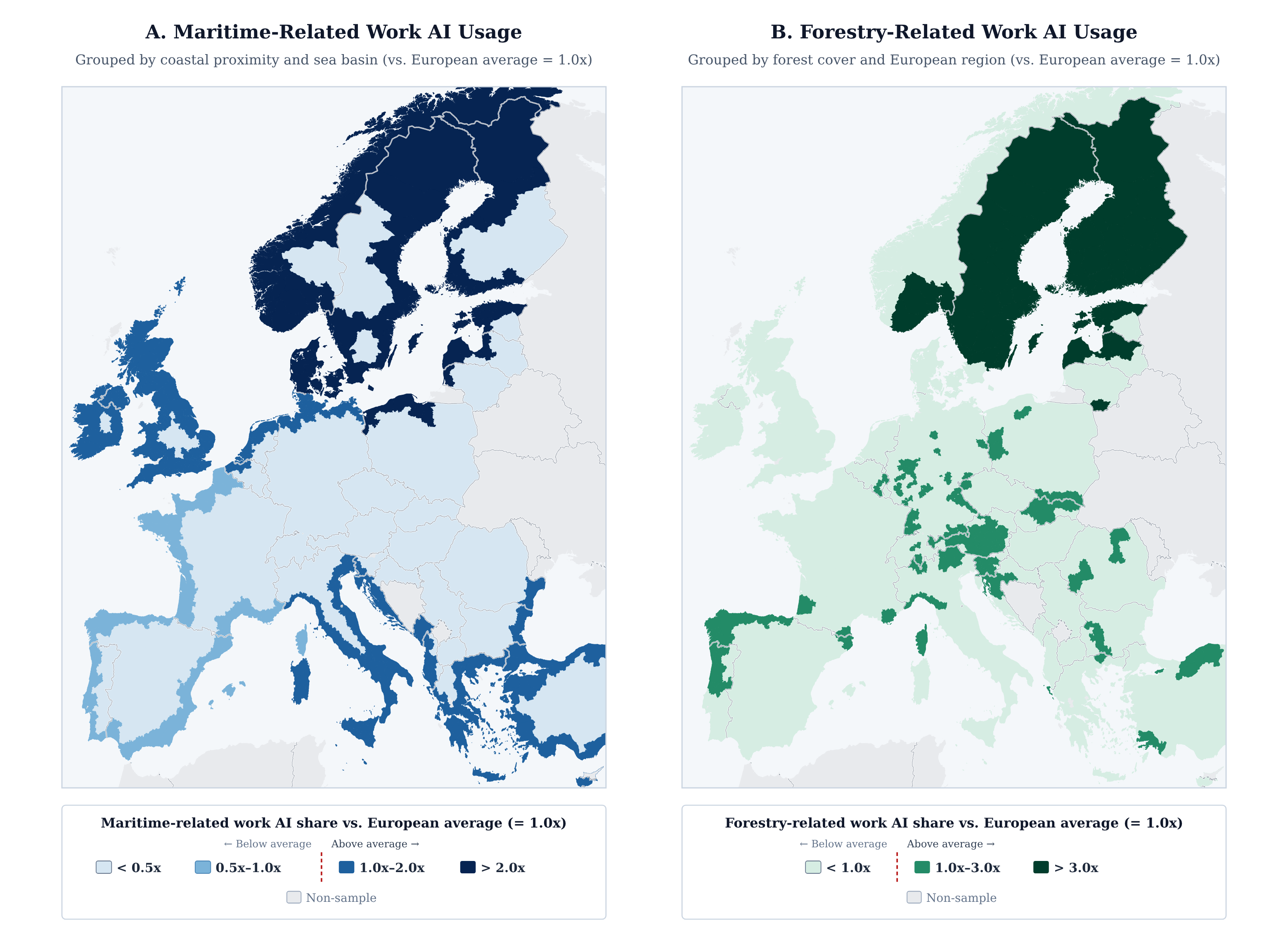}
  \label{fig:4_5}
  \fignotes{Regional specialization in work-related conversational AI relative to the European work-related AI average (= 1.0x) across 706,861 geo-mapped work interactions in 1,445 Eurostat NUTS3 sub-regions across 36 European countries and territories (August 29--September 25, 2026; non-sample areas are shown in gray). Each group's multiplier divides its share of work-related AI interactions in the focal US SOC occupational group by the European average. Panel A maps maritime, marine engineering, and commercial fishing occupations grouped by Eurostat coastal proximity and European region into four specialization tiers ($<$0.5x, 0.5x--1.0x, 1.0x--2.0x, and $>$2.0x). Panel B maps forestry and conservation occupations grouped by EarthEnv 1 km forest cover and European region into three tiers ($<$1.0x, 1.0x--3.0x, and $>$3.0x). The sub-regions are pooled into multi-region groups defined by coastal proximity or forest cover intersected with European macro-regions, with each sub-region shaded by its stratum average. All plotted groups meet ATLAS privacy and materiality thresholds. Sources: ATLAS 2.0 data, Eurostat, and EarthEnv.}
\end{figure}

Looking beyond the rural--urban divide, geographic patterns in work-related AI conversations suggest that usage reflects broad features of local economic activity (Figure~\ref{fig:4_5}). Grouping European sub-regions by coastal proximity and forest cover reveals clear spatial concentrations relative to the European work-related AI average.\footnote{Geo-mapped work-related conversations in Europe are matched at the place level to 6-digit US Standard Occupational Classification (SOC) codes. Figure~\ref{fig:4_5} Panel A (Maritime, Marine Engineering \& Commercial Fishing) groups water-transport, marine engineering, and commercial fishing occupations (SOC 17-2121, 45-3031, 53-5011/21/22/31), evaluated by Eurostat coastal proximity (and sea basin in the threshold-bucket map). Panel B (Forestry \& Conservation) groups conservation scientists, foresters, and forest, conservation, and logging workers (SOC 19-1031/32, 45-40), evaluated by EarthEnv 1 km land tree cover. Every pooled group clears ATLAS privacy thresholds.} In Panel A, the share of work-related AI conversations related to maritime shipping, marine engineering, and commercial fishing occupations is 1.7x the European average in sea-border coastal regions---spanning Europe's Atlantic, North Sea, Baltic, Mediterranean, Adriatic, and Aegean coastlines---and 1.5x in near-coast regions (within 50 km of the sea), compared with 0.5x in landlocked interiors. In Panel B, regions with high forest cover (over 50\% forest), led by the boreal timber belts of Sweden, Finland, and the Baltics alongside Alpine and Iberian forested districts, over-index in forestry occupations by 3.2x relative to the European average, compared with 0.8x in moderately forested regions (20\%--50\%) and 0.8x in low-forest regions (under 20\%).

\begin{figure}[htbp]
  \centering
  \caption{Work-related AI usage tends to show specialization reflecting local economic corridors}
  \includegraphics[width=0.98\textwidth,height=0.46\textheight,keepaspectratio]{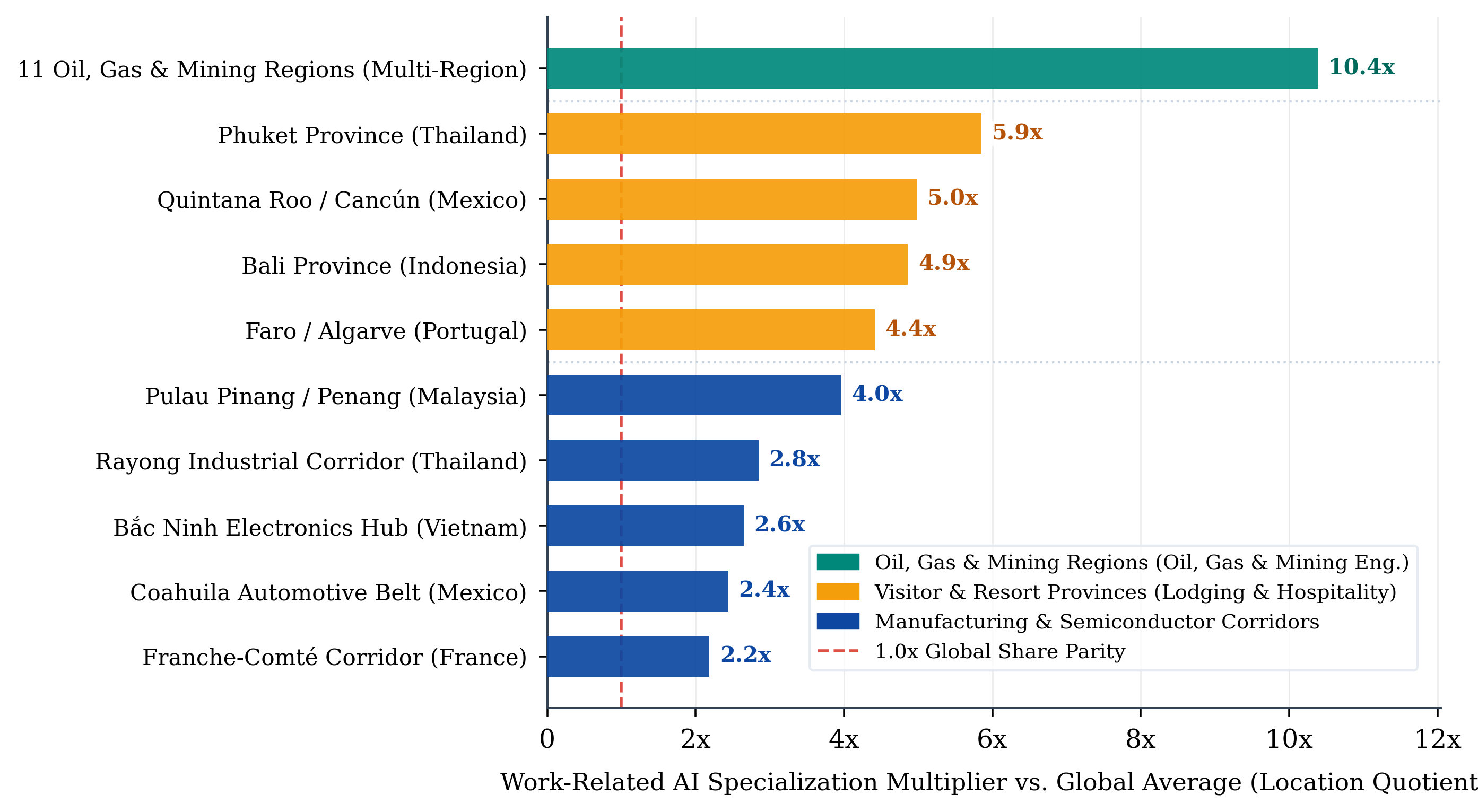}
  \label{fig:4_6}
  \fignotes{Work-related AI specialization multipliers across 10 illustrative examples in ATLAS 2.0 (August 29--September 25, 2026): 11 oil, gas, and mining regions combined across six continents, four visitor provinces, and five manufacturing and semiconductor corridors. Each Location Quotient divides a region's share of work conversations in that occupational group by the global work-related AI average (1.0x = parity, dashed line). All bars meet ATLAS privacy and materiality thresholds. Sources: ATLAS 2.0 data.}
\end{figure}

Illustrative sub-national economies worldwide further show that domain-specific engineering, manufacturing, and hospitality AI usage clusters where extraction sites, factories, and resorts physically operate, rather than solely in distant administrative capitals (Figure~\ref{fig:4_6}). Whereas earlier waves of communication technology facilitated functional specialization---separating corporate headquarters and business services in major metropolises from production facilities in smaller regions \citep{duranton2005sectoral}---technical AI workflows appear directly alongside physical production. Across 11 major oil, gas, and mining regions across six continents (including Western Australia, Alberta, and Antofagasta), petroleum, mining, and geological engineering tasks reach 10.4x the global work benchmark. Prominent visitor provinces (such as Phuket at 5.9x, Mexico's Quintana Roo at 5.0x, Bali at 4.9x, and Portugal's Algarve at 4.4x) specialize 4.4x--5.9x in hospitality operations, while export-manufacturing and semiconductor corridors (such as Malaysia's Penang at 4.0x, Thailand's Rayong at 2.8x, Vietnam's B\abreveacute c Ninh at 2.6x, Mexico's Coahuila at 2.4x, and France's Franche-Comt\'{e} at 2.2x) over-index 2.2x--4.0x in industrial production and mechanical engineering.

Even among major metropolitan areas, white-collar AI usage tracks local sectoral specialization rather than concentrating uniformly in technology hubs. Across 27 benchmark cities---comprising 9 financial centers, 6 legal and regulatory capitals, and 12 university towns---23 exhibit their highest specialization in their signature domain, averaging 2.3x in financial analysis (e.g., London, Singapore, Zurich), 1.7x in legal and regulatory tasks (e.g., Brussels, Washington, DC, The Hague), and 4.1x in scientific research and university teaching (e.g., Oxford, Berkeley, Heidelberg). This alignment carries two broader economic implications. First, consistent with theories of general-purpose technologies \citep{bresnahan1995general, brynjolfsson2021productivity}, broad uptake across sectors and adaptation to local workflows indicate that conversational AI is being integrated on-site across diverse regional industries rather than remaining confined to frontier R\&D hubs. Second, building on research that uses non-traditional spatial and digital trace data to measure sub-national economic activity where official regional statistics lag or lack granularity \citep{henderson2012measuring, glaeser2018nowcasting, chetty2024economic}, de-identified AI task distributions can offer a high-frequency empirical lens into what connected local economies produce---and suggest that open, locally grounded economic data could help make AI tools more useful across regional economies where sub-national data are scarce.

\subsection{Access, task fit, and the geographic divide}
\label{sec:subnational_divide}
Taken together, sub-national evidence indicates that where Internet access is widespread, conversational AI diffuses well beyond metropolitan technology hubs and adapts to local economic specialization. Across the United States and Europe, residents of less urbanized US states and rural European regions adopt conversational AI at roughly 60\% to 75\% of the per capita rate of urban residents and match urban users in weekly engagement depth. Within countries, however, substantial regional gaps remain: over 90\% of Europe's regional variation in AI reach occurs within national borders, reflecting the concentration of administrative, technical, and professional work in major metropolitan business hubs relative to lower-income industrial and agricultural provinces. Even so, workers across agricultural plains, repair trades, coastal visitor economies, mining basins, manufacturing corridors, and university towns already deploy conversational AI in support of local production.

Viewing these within-country patterns alongside Section~\ref{sec:international} clarifies why spatial divides appear stark across countries yet comparatively muted within countries with widespread Internet access. Where Internet access is limited---as in lower-income countries where roughly two-thirds of active users cluster around the largest metropolitan area---geography constrains diffusion primarily through infrastructure and device or data affordability. By contrast, where Internet access spans urban and rural communities alike, as in high-income countries, distance from major cities is not an independent barrier; instead, remaining regional disparities reflect local occupational composition and the fit of current AI capabilities for non-office livelihoods across skilled trades, small businesses, and local public services such as schools and clinics.

\section{AI \& Lifelong Learning}
\label{sec:education}
Despite the importance of human capital as a driver of worker earnings and long-run economic growth \citep{becker1964human, lucas1988mechanics, goldin2008race}, well-established frictions lead individuals to underinvest in human capital. These include credit constraints \citep{lochner2011nature}, limited access to schooling \citep{duflo2001schooling}, behavioral frictions \citep{lavecchia2016behavioral}, and the difficulty of learning without instruction suited to the learner \citep{muralidharan2019disrupting, nickow2024impressive, eames2026computer}.\footnote{These frictions bind most tightly in the developing world and among working-age adults, for whom formal schooling is often impractical.} Generative AI may relax some of these constraints by sharply lowering the cost of providing on-demand, personalized instruction across a wide range of domains.

For followers of trends in education, this promise may sound familiar. Previous waves of educational technology, from educational television to massive open online courses (MOOCs), lowered the cost of accessing instructional content, but many argue they have not fundamentally transformed the distribution of educational opportunities \citep[e.g.,][]{hansen2015democratizing}. The effects of generative AI on human capital accumulation will depend on who uses AI to learn, whether AI expands access to educational opportunities or substitutes for existing educational investments, and how individuals incorporate AI into the process of learning.

As a first step toward understanding the role of generative AI in human capital production, this section characterizes adults' educational uses of AI: who uses AI to learn, the contexts in which they learn, what they learn, and how they use AI in the process of learning. We develop these insights using a sample of US non-work consumer Gemini App conversations (excluding Workspace and enterprise accounts), between August 29 and September 25, 2026. The sample focuses on conversations classified under the American Time Use Survey's ``Education'' category among adult users. Based on the context and the content of conversations, we classify education conversations into conversations about formal coursework and independent self-directed learning.

\begin{figure}[htbp]
  \centering
  \caption{70\% of learning and education conversations are driven by personal interest rather than formal coursework}
  \includegraphics[width=0.98\textwidth,height=0.48\textheight,keepaspectratio]{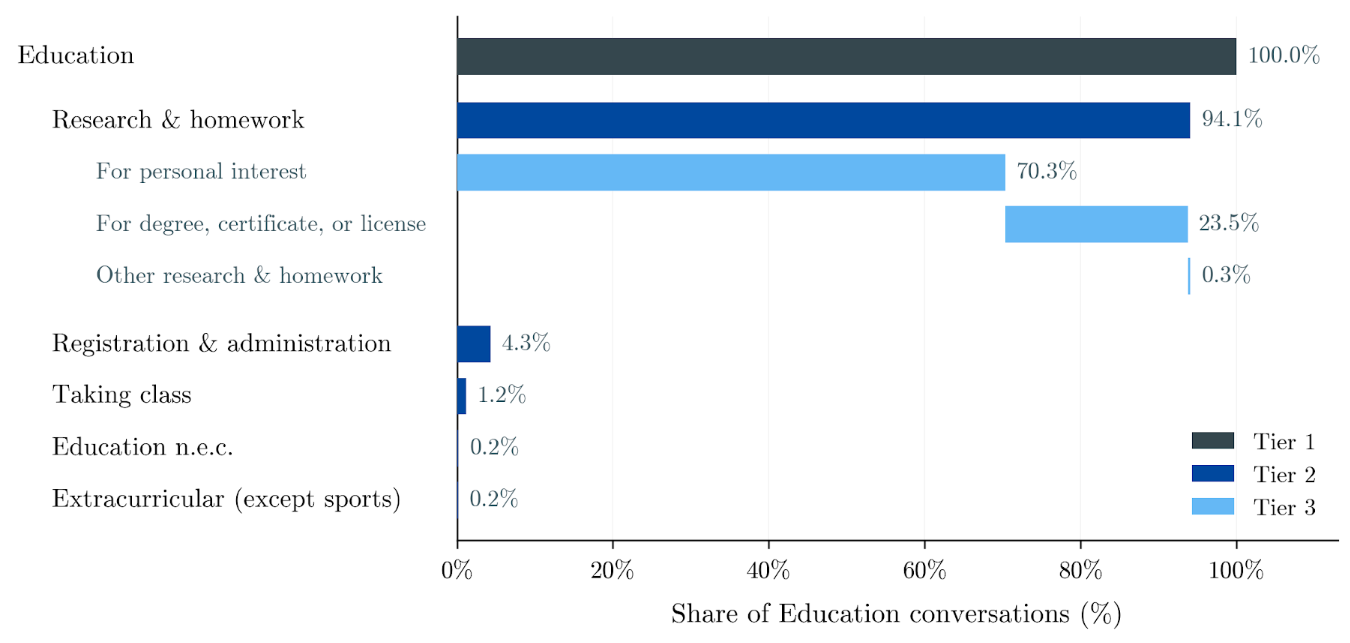}
  \label{fig:5_1}
  \fignotes{This figure describes Education conversations (ATUS Tier 1) in the Gemini App in the United States between August 29 and September 25, 2026, restricted to non-work conversations from accounts with a known adult age (18+). Bars decompose Education into its ATUS Tier 2 and Tier 3 subcategories (indented), showing shares of all Education conversations so Tier 2 shares sum to 100\% and Tier 3 shares sum to their Tier 2 parent.}
\end{figure}

Our first finding is that adult users of all ages use generative AI for educational purposes, though the type of educational discussions varies across users. Figure~\ref{fig:5_1} decomposes overall Education conversations into the official ATUS Tier 2 and Tier 3 components. The overwhelming majority of Education-related conversations classify into what ATUS names Research and homework (94.1\%); within this category, the classifier identifies the majority of the conversations as education for personal interest (70.3\% of all Education conversations) rather than degree, certificate, or license (23.5\%).\footnote{Of course, this could also represent selection into the tool, including the wide distribution of Gemini and the fact that we do not have enterprise (including any universities signing this type of contract) data in this analysis.} Registration and administrative activities for these courses (4.3\%), taking classes (1.2\%), and extracurricular school activities (0.2\%) comprise smaller shares of Education-related AI use.\footnote{Compared with all other non-work conversations, Education conversations are slightly longer (6\% more turns on average) and 24\% more likely to involve analyzing images or files (with virtually all of this difference coming from coursework conversations). Users also show greater domain knowledge (rated by an LLM classifier as low, medium, or high based on the interaction): medium domain expertise is 34\% relatively more common in Education, and high domain expertise is 12\% more common on average.}

Multiple factors likely contribute to the finding that Education conversations skew disproportionately towards personal learning, rather than formal education, in our sample. In restricting to adult users with consumer accounts (and excluding, therefore, enterprise accounts linked to many universities), our sample excludes many school-aged users and adults who are likely to use AI disproportionately for formal learning. The estimates, therefore, should be interpreted not as describing comprehensively how AI can be used for Education. Regardless, it seems that learning with AI is not constrained to formal education (or, as we will see later, younger ages).\footnote{More information about the accuracy and validation can be found in Appendix~\ref{app:edu_validation}.}

\begin{figure}[htbp]
  \centering
  \caption{Younger AI users lean more toward education conversations, while personal-interest learning rises with older ages}
  \includegraphics[width=0.98\textwidth,height=0.46\textheight,keepaspectratio]{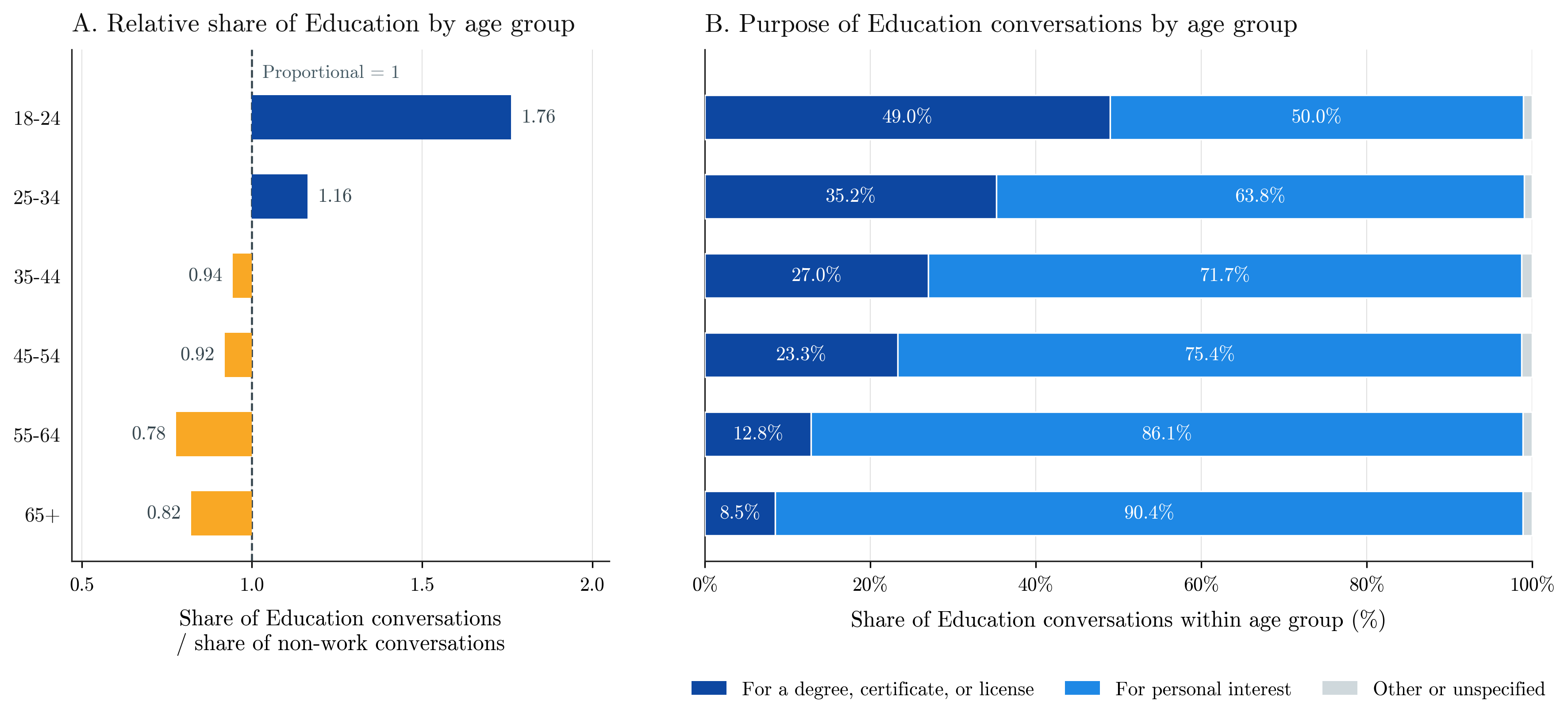}
  \label{fig:5_2}
  \fignotes{This figure describes the age composition of Education conversations (ATUS Tier 1: Education) in the Gemini App in the United States between August 29 and September 25, 2026, restricted to non-work conversations from accounts with a known adult age (18+), based on the account's age bucket. Panel A shows, for each age group, the over-representation ratio: the age group's share of Education conversations divided by its share of all adult non-work conversations, so that values above 1 indicate that the group accounts for a larger share of Education conversations than of non-work conversations overall. Panel B shows, for each age group, the share of Education conversations by purpose: for a degree, certificate, or license (the ATUS Tier 3 categories for taking classes, research and homework, and administrative activities for a degree, certification, or licensure), for personal interest (the corresponding categories for personal interest), and other or unspecified.}
\end{figure}

Although users of all ages engage in Education conversations, the importance of these conversations varies across age groups. In Figure~\ref{fig:5_2}, we decompose the type of Education category by age band. Panel A shows each age group's share of Education conversations relative to its share of all adult non-work conversations. Young adults have an over-represented share of education conversations compared to other non-work conversations, normalized to 1x for the average user in our sample. Those between ages 18--24 have an over-representation ratio of about 1.8x, and those aged 25 to 34 are also over-represented, but more moderately at about 1.2x. From age 35 onward, the ratio falls below one, reaching about 0.8 for users aged 55 and older. Panel B shows that the purpose of these conversations also shifts monotonically with age. Even among 18--24 year olds, Education conversations are split evenly between coursework for a degree, certificate, or license and learning for personal interest, at about half each. The share tied to formal coursework then falls steadily, from 35.2\% among the 25--34 group to 8.5\% among those 65 and older, while learning for personal interest rises to over 90\% of Education conversations among users 65 and older. In contrast, formal coursework represents more than 90\% of ATUS education time in the 18--34 age group, and more than 30\% for the combined 55--64 and 65+ groups. This suggests that adults are using AI (more precisely, the surfaces that we covered in the ATLAS dataset) disproportionately (compared to time use) for informal, personal-interest education, rather than formal coursework.

Next, we study the subjects of users' education conversations. To do this, we match our US adult Education Gemini conversation clusters to a standardized taxonomy of 173 categories (171 academic sub-disciplines linked to 4-digit National Center for Education Statistics \glossterm{cip}{Classification of Instructional Programs, or CIP, codes} as in \citealp{light2026exposed}) as well as two other categories (``Other'' and ``Interdisciplinary''). These classifiers were created using course description text linked to academic sub-disciplines collected from college course catalogs based on a sample of more than 1,000 US two- and four-year colleges and universities. The data also contain section-level enrollment from 2025--26. We aggregate the enrollment data to enrollment shares by discipline, which serve as a benchmark against which we compare Education-related Gemini conversations.\footnote{Following the same workflow as in previous research \citep{iscenko2026atlas, codreanu2026science}, classification operates strictly on de-identified cluster summaries rather than raw conversation transcripts, restricted to clusters meeting our k-anonymity threshold of more than 10 users. Using OCTO's hierarchical taxonomy-mapping pipeline with Gemini 3.1 Flash Lite, each cluster is routed through a three-tier hierarchy: 9 broad academic divisions, 33 department groups, and 173 leaf categories. Given the tendency of LLMs to classify conversations in ``Other'' and as ``interdisciplinary,'' we instruct the classifier to assign the primary discipline when two or more related fields are mentioned based on where the core task sits, saying they should only assign ``Interdisciplinary'' for genuine multi-field topics and ``Other'' for genuinely unknowable conversations. About 84.9\% of field-mapped US adult Education conversations map to a specific academic field rather than a residual or unclassified category.}

\begin{figure}[htbp]
  \centering
  \caption{Quantitative and STEM subjects dominate formal coursework-related AI conversations, while humanities and languages drive personal-interest learning}
  \includegraphics[width=0.98\textwidth,height=0.52\textheight,keepaspectratio]{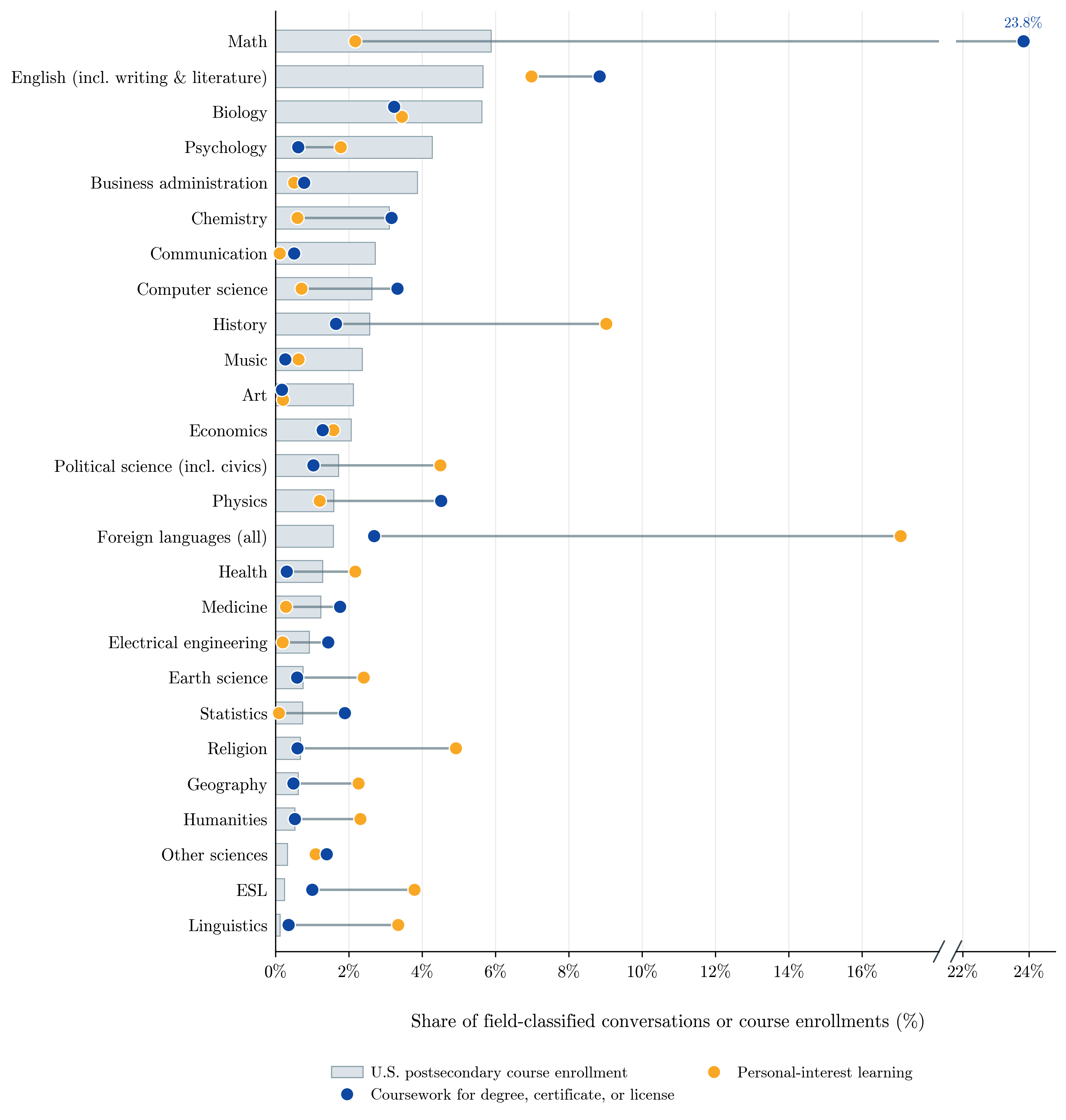}
  \label{fig:5_3}
  \fignotes{This figure shows the field distribution of US adult non-work Education conversations in the Gemini App (August 29--September 25, 2026) against US postsecondary course enrollment shares across major fields. Horizontal bars show US section-level course enrollment shares from \citet{light2024student, light2026exposed}. Navy circles show each field's share of field-classified coursework conversations for a degree, certificate, or license, and gold circles show personal-interest shares (with an axis break for Mathematics coursework); fields with a personal-interest share based on fewer than 10 users are not shown. Foreign languages (all) includes Romance, East Asian, Germanic, Slavic, Middle Eastern, and other foreign language categories. Cluster summaries are mapped through a three-tier academic taxonomy; Interdisciplinary, Other, and unclassified clusters are excluded from denominators, while non-subject institutional categories remain in denominators so series sum to 100\% but are omitted from display.}
\end{figure}
Figure~\ref{fig:5_3} shows the field distribution for both personal learning conversations as well as coursework AI interactions against US course enrollment shares across a set of major fields.\footnote{These are the top 13 fields by course enrollment, coursework, and personal-interest learning.} Pooled AI educational usage correlates positively with US college course enrollments (with a correlation of 0.5). Unsurprisingly, formal coursework tracks actual course enrollments much more closely, with a correlation of 0.65 compared to about 0.4 for personal-interest learning.

Within the category of formal coursework conversations, AI usage concentrates heavily in more quantitative coursework. Mathematics is at the top, accounting for 23.8\% of all field-classified coursework conversations, which is more than four times its share of college course enrollments, compared with just 2.2\% of personal-interest learning. Substantial over-representation in coursework relative to enrollments also exists in physics, statistics, computer science, and medicine.

The category of personal-interest learning has a much higher over-representation toward the humanities and languages, civic or cultural, and religion topics. Language learning and linguistics together represent nearly a quarter of all field-classified personal-interest conversations, led by foreign languages at 17\% of personal-interest conversations (versus about 2\% of college enrollments), alongside English as a second language (at 3.8\%) and linguistics such as grammar and etymology (3.3\%). History is the largest non-language personal-interest field that AI users want to learn about (and second overall) at 9\% of conversations, about three and a half times its 2.6\% share of college enrollments and more than five times its 1.6\% share of formal coursework. Strong personal-interest over-representation also appears in religion, political science (including civics), earth science, humanities, and geography.

These patterns are in line with task-level exposure, which is higher in mathematical, programming, and structured writing tasks and lower in physical and interpersonal ones \citep{light2026exposed}. The contrast between coursework and personal learning also points to two different roles for AI in human capital formation. In formal coursework, AI lowers the cost of tasks students must already complete, by helping with them or by doing them outright. Because short-run shifts in course choice appear modest \citep{light2026exposed}, the relevant comparison is the same learning done with other tools, and AI's value depends on whether it supports that learning or replaces it. Personal learning, by contrast, concentrates in history, languages, religion, and civic topics, where no grade or credential is at stake. Here, AI saves people the effort of finding a book or an authoritative source or tutor or mechanism of learning, so the more likely alternative is that the learning would not happen at all.

\begin{figure}[htbp]
  \centering
  \caption{Older adults devote personal-interest learning conversations more to history, religion, and civics, while younger users focus more on languages and STEM}
  \includegraphics[width=0.98\textwidth,height=0.50\textheight,keepaspectratio]{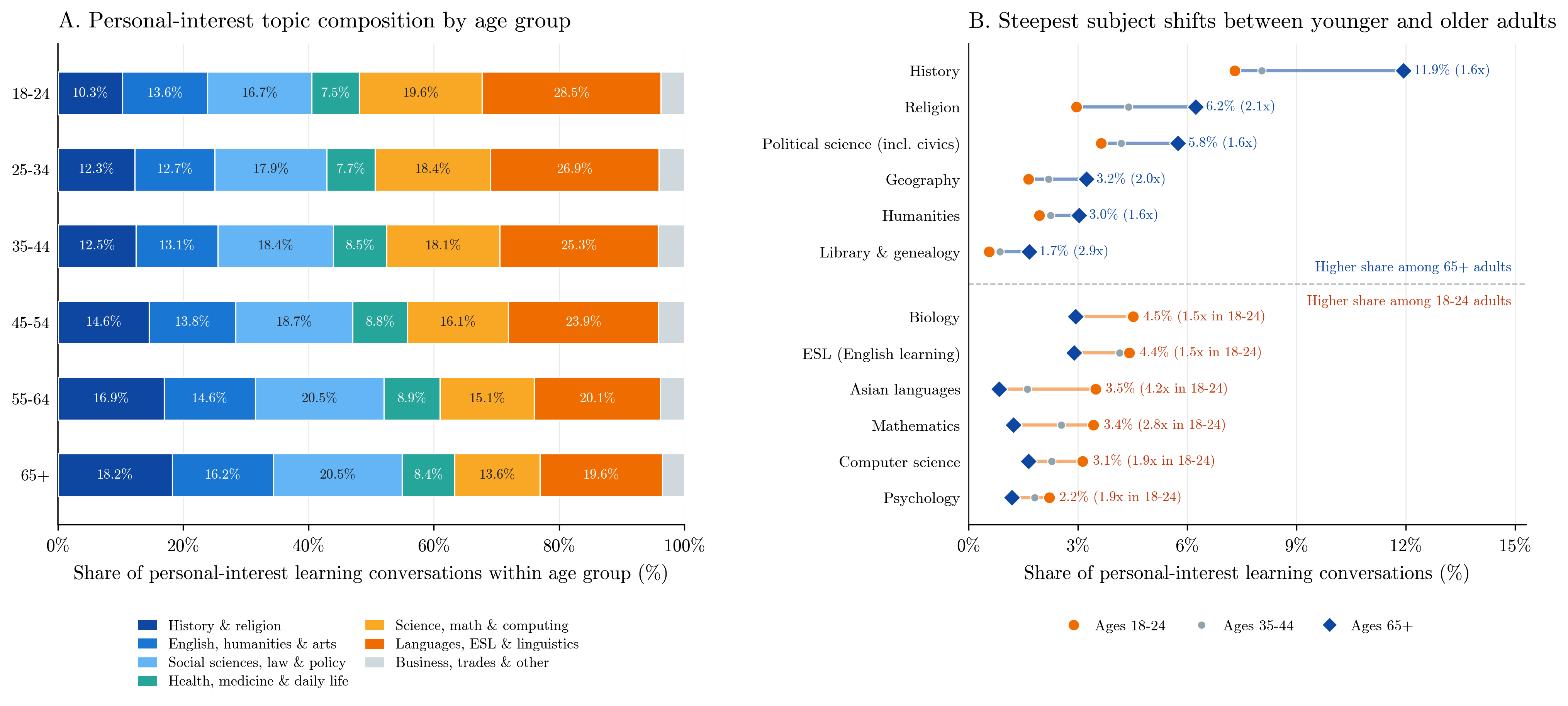}
  \label{fig:5_4}
  \fignotes{This figure shows how substantive topics within non-work personal-interest learning conversations vary across US adult age groups in the Gemini App (August 29--September 25, 2026). Cluster summaries (above 10 users) are mapped to the \citet{light2024student, light2026exposed} taxonomy as in Figure~\ref{fig:5_3}; Interdisciplinary, Other, and unmapped clusters are excluded so shares sum to 100\% within each age group. Panel A partitions all substantive broad academic departments into seven mutually exclusive domain groups for each age group. Panel B plots age-group shares at ages 18--24 (orange circles), 35--44 (gray circles), and 65+ (navy diamonds) for twelve selected departments and sub-disciplines strongly over-represented at ages 65+ versus 18--24 (top) and at 18--24 versus 65+ (bottom), with parenthetical endpoint ratios.}
\end{figure}

Finally, in Figure~\ref{fig:5_4} we disaggregate the US adult personal-interest learning conversations across six age brackets from 18--24 to 65 and older using the same subject taxonomy described above. In Panel A, the share of personal-interest learning devoted to history and religion rises monotonically with age, from 10.3\% among the 18--24 group to 18.2\% among adults 65 and older. The share of English, humanities, arts and social sciences, law, and policy also moderately moves up. By contrast, the share of science, mathematics, and computer science declines from 19.6\% among 18--24 year olds to 13.6\% among those 65 and older.

Panel B highlights the twelve major subjects with the largest relative shifts between ages 18--24 and 65 and older. Besides history, political science (including civics), and humanities, whose shares each rise about 1.6x for the older age group relative to the younger, the shares of religion, geography, and library \& genealogy roughly double or more. On the other hand, younger users devote substantially larger shares than seniors to Asian languages, mathematics, computer science, psychology, biology, and English learning. Even within self-directed study, younger adults tilt more toward science-related skills and languages, while older adults lean more toward cultural and historical questions.

Finally, we observe that outside formal schooling, conversational AI serves as a tutor for language learning worldwide, with variations likely reflecting the economic importance of a language in the region. Across the six language categories that are also present globally, learning English (as a non-native language) leads at about 43\% of conversations (roughly two-thirds written in non-English prompts), followed by Romance (22\%) and East Asian languages (19\%), with Mideast, Germanic, and Slavic languages making up the rest.\footnote{These shares exclude a residual category of other languages (such as Southeast Asian, Turkic, and African languages), which Figure~\ref{fig:5_3} pools with foreign languages but which does not map to a single language family.}

Demand for English learning is highest in South Asia, where English as a Second Language learning accounts for about 79\% across these six language categories, and lowest in Europe \& Central Asia, as well as Latin America and Caribbean. Romance languages lead in Latin America, East Asian languages lead in East Asia, and Europe and Central Asia split more evenly across Romance, Germanic, and Slavic languages.\footnote{We also note that because the taxonomy is US-based, these regional shares do not distinguish foreign-language learning from native speakers seeking grammar or writing help in their own language.}

Taken together, these patterns indicate that outside formal schooling, conversational AI serves as an informal tutor for language learning worldwide.

\section{Conclusion and Open Questions}
\label{sec:discussion}
Economists have long noted that General Purpose Technologies, from electricity to the computer, rarely reshape the economy all at once \citep{bresnahan1995general, lipsey2005economic}. They instead start with narrow use cases and early adopters before diffusing widely but often unevenly. ATLAS 2.0 is the largest dataset of AI use in work and daily life at the time of writing, expanding on our first report \citep{iscenko2026atlas} in both scale and scope across 60 million de-identified interactions, 151 countries, and over 1,400 regions. We find conversational AI proving broadly useful and becoming ubiquitous, yet its diffusion uneven: nearly 100 countries have crossed \citeauthor{rogers1962diffusion}' (\citeyear{rogers1962diffusion}) 16\% adult-adoption threshold into mainstream uptake, but indicating how early we are globally on the diffusion curve, only a few economies exceed 50\% in a conservative estimate, many populous economies in Sub-Saharan Africa and South Asia, home to roughly 1 billion adults, remain below 16\%, and work-related use while broad still covers only a thin slice of most jobs.

The new geographic and demographic lenses in ATLAS 2.0 shed additional light on a central puzzle from our first report: why cross-country AI adoption remains so uneven. Over 90\% of cross-country disparities come from reach (26x higher in the top fifth of countries than the bottom fifth) rather than weekly depth among active users (1.3x). Conditioning on Internet users shrinks the reach gap from 26x to 7x, with domestic occupational mix accounting for a meaningful share of the remainder. Where connectivity is widespread, as across the United States and Europe, rural areas reach 60 to 75\% of urban levels at near-identical weekly depth and adapt AI to local work such as farming and skilled trades; globally, specialized corridors likewise apply AI on-site in mining, manufacturing, and tourism. Young adults aged 18 to 34 lead adoption everywhere, and cross-country gaps narrow by roughly half among ages 18 to 24. Even so, our scenarios through 2050 indicate that youthful age structures alone will not close the global divide unless expanded Internet access brings incoming cohorts online.

Our expanded work activity mapping provides a mechanism through which AI usage can span almost every job while remaining shallow within most of them. Jobs covering 92\% of employment now show meaningful AI usage on a like-for-like basis, and occupations in the most AI-intensive 10\% of the workforce fell from 69\% to 63\% of work conversations as other occupations caught up. Yet usage still clusters in a small set of cross-cutting cognitive activities shared across many roles: just 250 activities out of all 2,083 O*NET Detailed Work Activities account for nearly three-quarters of work usage and appear in nearly 80\% of occupations, but represent at least half of work activities for only 11\% of occupations. Office roles continue to dominate work conversations, though physical and manual work accounts for just under 10\%, led by skilled trades. Together, these patterns point to steady task augmentation rather than sudden displacement.

Outside the workplace, where nine in ten AI conversations still occur, conversational AI is shifting toward practical daily utility and informal learning. Between April and September 2026, the share of non-work conversations devoted to productive household tasks grew from 19\% to 24\% globally, with heavy US demand for health, legal, financial, and government services outside working hours. Learning and education rank second worldwide at 17\% of conversations, ahead of work. Among US adults, 70\% of learning and education use is self-directed personal learning (rising above 90\% for adults over 65), skewed toward languages and the humanities rather than formal quantitative coursework. Standard GDP measures miss these gains in household welfare and informal tutoring \citep{reid1934economics}.

While ATLAS 2.0 is our largest sample yet, much of the landscape remains uncharted. Several core questions from ATLAS 1.0 remain open, and ATLAS 2.0 introduces new ones.

First, usage logs alone cannot tell us whether time saved on tasks translates into realized productivity gains, stronger enterprise performance, macroeconomic growth, or measurable household welfare \citep{brynjolfsson2021productivity}. Conversation counts capture only one dimension alongside tokens, user time, and economic value. Determining whether differences in AI reach and depth between and within countries translate into real economic outcomes will require time-series data, broader statistical sources, complementary instruments such as surveys (as recently begun in our study of AI in science; \citealp{codreanu2026science}) and natural experiments.

Second, while ATLAS 2.0 primarily maps broad diffusion, it offers early glimpses of where the adoption frontier sits across both geography and work, from manufacturing corridors over-indexing up to 4 times in industrial production and engineering to software design sitting over 10 times its employment share. Much remains unknown about what that frontier looks like among the most AI-intensive workers, firms, and sectors: whether leading adopters are speeding up isolated tasks or reorganizing production with novel tasks that blur job boundaries beyond taxonomies like O*NET \citep{chatterji2026organizations}, or driving new business formation altogether.

Third, beyond immediate task gains, sustained AI use is likely to create second- and third-order ripple effects that cross-sectional snapshots cannot observe. Over time, relying on AI could reshape how individuals build skills, progress in careers, or face changing wages and hiring dynamics, just as on-demand tutoring may either deepen mastery or substitute for effort in learning \citep{kestin2025tutoring, light2026exposed}. Similarly, only longitudinal and experimental evidence can reveal whether high young-adult adoption forms a lasting habit that carries over into their careers.

ATLAS 2.0 is a step forward, but is by no means the end or the ideal state of our journey. By documenting what we can measure and being clear about what we cannot, we hope it gives researchers, policymakers, and builders a more grounded view of the economic changes unfolding and ahead.

\clearpage
\bibliography{references_downloaded,references_manual}

\newpage
\appendix
\noindent\textbf{\Huge Appendix}
\vspace{0.5em}
\renewcommand{\thetable}{\Alph{section}.\arabic{table}}
\renewcommand{\thefigure}{\Alph{section}.\arabic{figure}}

\section{Synthetic Validation of Education Field Classification}
\label{app:edu_validation}
Building on the \glossterm{synthetic_validation}{synthetic validation} technique in \citet{iscenko2026atlas} and \citet{codreanu2026science}, we evaluate the Education classification pipeline on a synthetic set of clusters across the \citet{light2024student, light2026exposed} set of disciplines and ATUS Education subcategories. Roughly two-thirds of synthetic clusters are drawn from a stratified sample of fields, while the remainder stress-test key ``harder'' challenges: distinguishing college students completing subject coursework from instructors preparing lessons, separating foreign-language learning and practice from linguistics and literature, handling interdisciplinary queries, academic logistics, short or incomplete upload stubs, and non-education household usage. We use the same breakdown as in \citet{iscenko2026atlas} in terms of prompting the generated synthetic prompts to be representative of short \& incomplete fragments, long and complex requests, as well as have style variation and informal text.

To ensure an accurate test of the pipeline, synthetic conversations are stripped of their ground-truth labels and passed through the data pipeline and non-work summarization prompts, as well as Stage 2 cluster-labeling. Running the same pipeline, we recover 68.4\% of ground-truth broad academic departments (54 in Light's catalog, distinct from the routing hierarchy in Section 5), 58.5\% of 129 4-digit NCES CIP codes, and 55.6\% of the 173 leaf categories. Stage 1 misclassification of Education conversations into Work is 2.6\%.

\FloatBarrier
\section{AI User Concentration by World Bank Income Group}
\label{app:income_concentration}
\begin{figure}[htbp]
  \centering
  \caption{Geographic concentration of AI usage is higher in low-income countries than high-income countries}
  \includegraphics[width=0.98\textwidth,height=0.40\textheight,keepaspectratio]{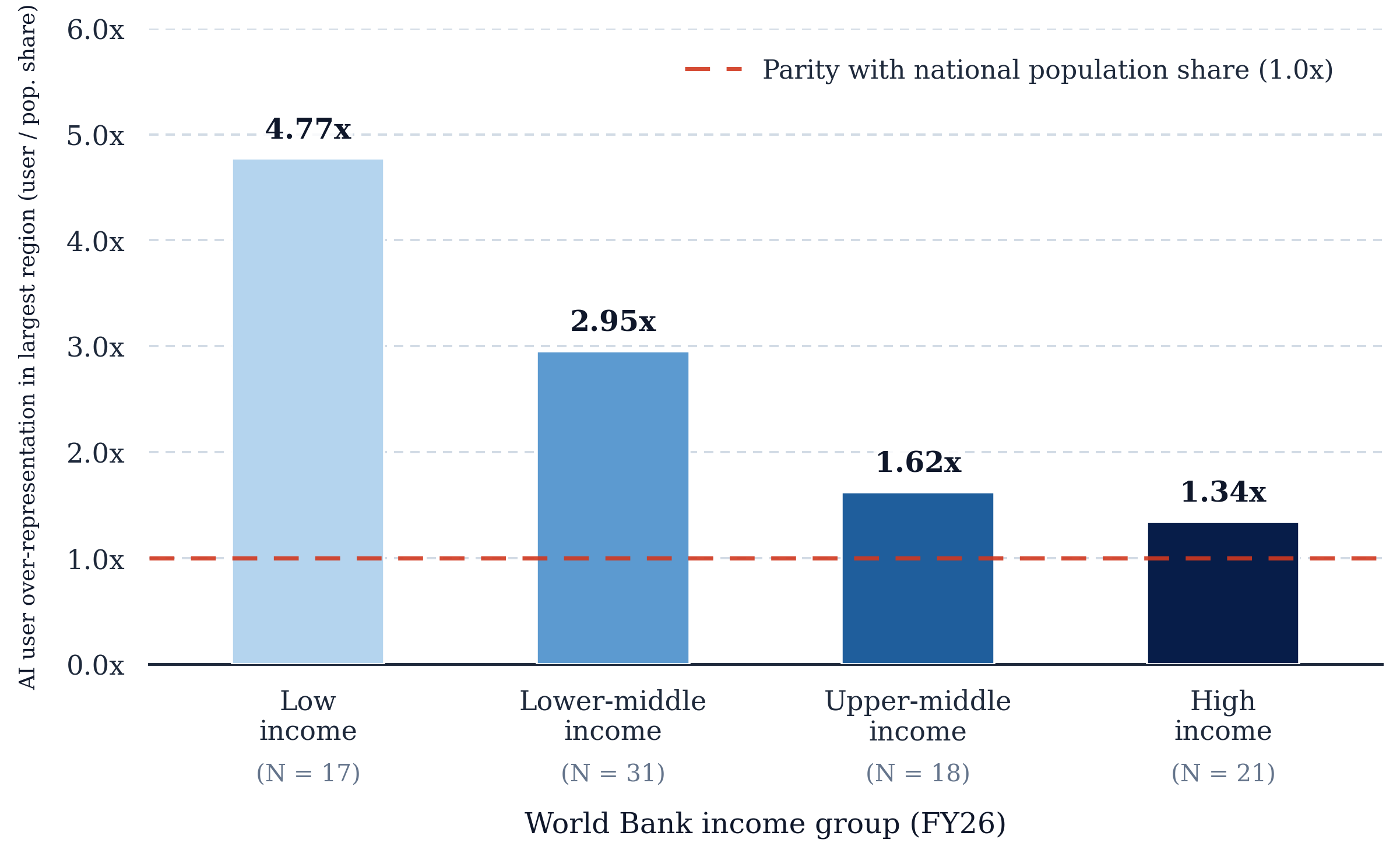}
  \label{fig:b_1}
  \fignotes{Within each World Bank FY26 income group, ratio of the unweighted economy-level average share of weekly active conversational AI users (adjusted for Google's local penetration) in each economy's leading first-level administrative or metropolitan region by AI user share to those regions' average share of national population in September 2026 (N = 87 economies with $\geq$10 million inhabitants, $\geq$2 regions, and $\geq$500 geo-tagged interactions; dashed red line = 1.0x parity). Prior World Bank tiers are retained for unclassified Ethiopia (low income) and Venezuela (upper-middle income) to match Figure~\ref{fig:4_1}; IP-derived location may reflect capital-routed gateways.}
\end{figure}

Grouping Section~\ref{sec:subnational_regional}'s 87 populous economies by an exogenous benchmark---World Bank income group---confirms that Figure~\ref{fig:4_1}'s geographic concentration gradient is not an artifact of sorting economies by overall AI reach (Figure~\ref{fig:b_1}). Across unweighted economy-level averages, weekly active conversational AI users in each economy's largest first-level administrative or metropolitan region are over-represented by 4.77x relative to population in low-income economies (67.5\% of users versus 14.1\% of population; N = 17) and 2.95x in lower-middle-income economies (56.2\% versus 19.0\%; N = 31). Concentration drops sharpest between lower- and upper-middle-income economies---to 1.62x (30.5\% versus 18.8\%; N = 18; $p < 0.001$ on log economy ratios)---before narrowing modestly to 1.34x in high-income economies (35.5\% versus 26.4\%; N = 21; $p = 0.15$), where usage is more spread out.

This middle-income step-down indicates that economies need not reach high-income GDP levels for conversational AI to diffuse beyond primary capitals, though broader uptake in low- and lower-middle-income economies still hinges on easing secondary-city connectivity, affordability, and occupational bottlenecks. The gradient holds when applying Section~\ref{sec:international}'s larger-surface rule per region instead of summing both conversational AI surfaces (4.69x to 1.33x), using within-group economy medians (5.15x to 1.44x), or restricting to the N = 85 sample excluding temporarily unclassified Ethiopia and Venezuela (4.59x to 1.34x).

\FloatBarrier
\section{Cross-Country AI Usage Regression}
\label{app:cross_country}
In this section we report descriptive OLS regressions supporting Section~\ref{sec:international}. Out of the sample of 151 economies, 144 have income, Internet access, and mobile data prices, and 101 also have post-2018 ILO occupational data. All variables except adult schooling are in logs. Outcomes cover consumer conversational AI only, excluding Google Workspace, Gemini Enterprise, Vertex AI, and Gemini API. Work and non-work conversations combine market-share-adjusted Gemini App and unscaled Search AI Mode volumes, split by each country's consumer work share. We use HC3 robust standard errors. With pairwise correlations of 0.40 to 0.88 across the five regressors, these estimates reflect conditional associations, not causal effects.

In univariate regressions (Panel~A of Table~\ref{tab:c_1}), income, Internet access, office and professional job share (ISCO 1--4), and schooling each explain 68\% to 77\% of reach variation. In Panel~B (Column~1), adding Internet access, data prices, and job mix cuts the income slope from 0.93 to 0.32. The Internet elasticity is 0.98, matching Section~\ref{sec:international}'s comparison of usage per Internet user versus per capita. Doubling the office job share corresponds to 47\% higher AI reach (coefficient 0.55). Without income, those three factors still explain 85\% of reach variation, versus 87\% with it.

\textbf{Mobile data prices:} In Panel~A, nominal USD prices show a positive univariate slope (+0.54) because telecom prices rise with income (Balassa--Samuelson effect). Controlling for income and connectivity (Panel~B), nominal prices turn negative and insignificant at 5\% ($-$0.18, $p = 0.093$). Using PPP-adjusted data prices gives a similar multivariate elasticity of $-$0.19 ($p \geq 0.20$), close to the $-$0.18 nominal estimate.

\textbf{Work and non-work conversations:} In Columns~3--6, non-work conversations mirror overall AI reach, with a job-mix elasticity of 0.63 (falling 16\% to 0.53 with schooling). For work conversations, the job-mix slope is roughly half as large (0.33 and 0.21) and insignificant at 5\%, while income and schooling stay significant. Three factors may underlie this difference, though cross-country data cannot separate them. First, excluding enterprise AI from our data may undercount work use most in office-intensive, high-income economies, whereas workers in lower-income countries rely more on free consumer plans. Second, office shares may generate workplace spillovers or proxy for urban markets and formal institutions raising non-work demand. Third, ISCO 1--4 pools high-use desk jobs with lower-use clinical and teaching roles.

\textbf{Identification limits:} Cross-country regressions cannot separate income, job mix, and schooling. Formal education is closely correlated with office work, especially in lower-income countries. Omitted differences in language, institutions, or digital infrastructure may also matter, since our regressors leave 13\% of AI reach variance unexplained ($R^2 = 0.87$). Causal identification requires firm- or worker-level data or quasi-experiments such as infrastructure rollouts \citep{hjort2019arrival}. Within OECD economies, national income, connectivity, and schooling are similar. Yet clerical workers generate roughly twice as many work conversations per worker as health professionals and three times as many as teachers, despite less formal education. Descriptively, work use varies with occupation-specific tasks alongside schooling, not schooling alone.

\begin{table}[htbp]
  \centering
  \caption{Conversational AI Use and Country Characteristics. Dependent variables: log weekly users per capita (reach), log work conversations per capita, and log non-work conversations per capita.}
  \label{tab:c_1}
  \scriptsize
  \setlength{\tabcolsep}{4pt}
  \par\noindent\textbf{Panel A: Univariate regressions ($R^2$ in brackets)}\par\vspace{0.3em}
  \begin{tabularx}{\textwidth}{>{\raggedright\arraybackslash}X c}
    \toprule
    & \textbf{AI Reach} \\
    \midrule
    Log GDP per capita (PPP) & 0.93 (0.05) [0.75] \\
    Log share of population online & 2.07 (0.19) [0.77] \\
    Log mobile data price (USD) & 0.54 (0.16) [0.13] \\
    Log office and professional share of jobs & 1.43 (0.06) [0.75] \\
    Years of schooling & 0.31 (0.02) [0.68] \\
    \bottomrule
  \end{tabularx}

  \vspace{0.8em}
  \par\noindent\textbf{Panel B: Multivariate regressions}\par\vspace{0.3em}
  \begin{tabularx}{\textwidth}{>{\raggedright\arraybackslash}X cccccc}
    \toprule
    & \multicolumn{2}{c}{\textbf{Reach}} & \multicolumn{2}{c}{\textbf{Work}} & \multicolumn{2}{c}{\textbf{Non-work}} \\
    \cmidrule(lr){2-3} \cmidrule(lr){4-5} \cmidrule(lr){6-7}
    & (1) & (2) & (3) & (4) & (5) & (6) \\
    \midrule
    Log GDP per capita (PPP) & 0.32 & 0.25 & 0.57 & 0.43 & 0.43 & 0.31 \\
    & (0.11) & (0.12) & (0.12) & (0.11) & (0.14) & (0.13) \\[0.3em]
    Log share of population online & 0.98 & 0.97 & 0.72 & 0.71 & 1.02 & 1.01 \\
    & (0.25) & (0.24) & (0.26) & (0.24) & (0.29) & (0.27) \\[0.3em]
    Log mobile data price (USD) & $-$0.18 & $-$0.18 & $-$0.13 & $-$0.12 & $-$0.20 & $-$0.19 \\
    & (0.11) & (0.11) & (0.09) & (0.09) & (0.12) & (0.12) \\[0.3em]
    Log office and professional share of jobs & 0.55 & 0.49 & 0.33 & 0.21 & 0.63 & 0.53 \\
    & (0.17) & (0.17) & (0.18) & (0.17) & (0.18) & (0.17) \\[0.3em]
    Years of schooling & & 0.04 & & 0.08 & & 0.07 \\
    & & (0.03) & & (0.03) & & (0.03) \\
    \midrule
    $R^2$ & 0.87 & 0.87 & 0.87 & 0.88 & 0.88 & 0.89 \\
    Countries & 101 & 101 & 101 & 101 & 101 & 101 \\
    \bottomrule
  \end{tabularx}
  \fignotes{OLS across 101 countries, heteroskedasticity-robust standard errors in parentheses. Panel~A shows separate univariate regressions with $R^2$ in brackets; Panel~B enters factors together. Usage measures cover August 29 to September 25, 2026, adjusted for Google's local penetration as in Section~\ref{sec:international}. Sources: World Bank (2024 PPP GDP per capita) \citep{worldbank2025wdi}, ITU (2024 Internet share and USD 2 GB mobile data price) \citep{itu2024individuals, itu2024ipb}, ILOSTAT (2019--2025 ISCO-08 groups 1--4) \citep{ilo2025ilostat}, and UNDP (2023 adult mean years of schooling) \citep{undp2025hdr}.}
\end{table}

\clearpage
\section{Glossary of Key Terms in ATLAS 2.0}
\label{app:glossary}
\noindent\textit{Terms are in alphabetical order. Closely related concepts are grouped.}

{\scriptsize
\setlength{\tabcolsep}{5pt}
\begin{longtable}{>{\raggedright\arraybackslash}p{0.27\textwidth} >{\raggedright\arraybackslash}p{0.68\textwidth}}
  \caption{Glossary of Key Terms in ATLAS 2.0} \label{tab:d_1} \\
  \toprule
  \textbf{Term} & \textbf{Definition} \\
  \midrule
  \endfirsthead
  \multicolumn{2}{c}{\tablename\ \thetable\ -- \textit{Continued from previous page}} \\
  \toprule
  \textbf{Term} & \textbf{Definition} \\
  \midrule
  \endhead
  \midrule
  \multicolumn{2}{r}{\textit{Continued on next page}} \\
  \endfoot
  \bottomrule
  \endlastfoot
  \glosstarget{adoption_index}{Conversational AI Adoption Index} & Average weekly consumer AI conversations per capita in a country, covers Gemini App and AI Mode in Search, indexed to the global median (1.0x). Can be decomposed into AI Adoption Reach $\times$ AI Adoption Depth. Gemini App is adjusted for Google's local penetration share. \\
  \glosstarget{adoption_depth}{Depth, AI Adoption} & Average weekly conversations per active conversational AI user (the intensive margin of adoption). \\
  \glosstarget{adoption_reach}{Reach, AI Adoption} & Average weekly active conversational AI users per capita, adjusted for Google's local penetration (the extensive margin of adoption). The terms ``AI adoption reach'' and ``AI reach'' are used interchangeably throughout this report. \\
  \glosstarget{aim}{AI Mode in Search (AIM)} & Google's conversational AI interface inside Search. Distinct from AI Overviews (automated summaries atop standard Search results), which are excluded. \\
  \glosstarget{ai_surfaces}{AI Surfaces} & The Google AI products sampled in ATLAS: the Gemini App and Google AI Mode in Search, plus the free-tier Gemini API. Enterprise products, AI Overviews, NotebookLM, and agentic coding tools (e.g., Antigravity) are excluded. When specific surfaces are used for analyses, we point it out. \\
  \glosstarget{atlas}{ATLAS} & Activity, Task, Landscape, and Adoption Study: Google's privacy-preserving research initiative mapping real-world AI use at work and in daily life (ATLAS 1.0: April 2026; ATLAS 2.0: August--October 2026). \\
  \glosstarget{atus}{ATUS (American Time Use Survey)} & American Time Use Survey: the US Bureau of Labor Statistics' three-tier taxonomy of daily activities \citep{bls_atus_lexicon_2024}; used in ATLAS to classify non-work AI conversations. \\
  \glosstarget{broad_shallow}{Broad-but-shallow adoption} & Core ATLAS 1.0 finding: Observed AI use touches tasks in occupations covering most of the workforce (broad), yet concentrates in a narrow subset of tasks within each job (shallow). \\
  \glosstarget{cip}{CIP codes} & Classification of Instructional Programs: US federal 4-digit codes for academic fields, linked via \citeauthor{light2024student}'s (\citeyear{light2024student}, \citeyear{light2026exposed}) discipline catalog to benchmark Education conversations against US college enrollments. \\
  \glosstarget{conv_cluster}{Conversation cluster} & A group of semantically similar, de-identified conversation summaries formed by OCTO and mapped to a single taxonomy node; a core mechanism for linking conversations to economically meaningful taxonomies. \\
  \glosstarget{conv_ai}{Conversational AI} & Consumer AI interactions in the Gemini App and Google AI Mode in Search, used across all consumer analyses. \\
  \glosstarget{domain_expertise}{Domain expertise (LLM rating)} & An automated rating (low, medium, or high) of the specialized language and conceptual sophistication a user displays in a query, distinct from the inherent difficulty of the task itself (ATLAS 1.0). \\
  \glosstarget{end_to_end}{End-to-end task automation} & Asking AI to execute a core work task or major sub-task from start to finish, as opposed to collaborative uses such as partial drafting, review, ideation, or information retrieval (ATLAS 1.0). \\
  \glosstarget{coursework_vs_personal}{Formal coursework vs.\ personal-interest learning} & ATLAS 2.0's split of ATUS Education conversations into study for a degree, certificate, or license versus self-directed learning with no credential at stake. \\
  \glosstarget{gini}{Gini Coefficient} & A summary measure of concentration ranging from 0 (equal distribution across groups) to 1 (all usage concentrated in a single group). \\
  \glosstarget{high_low_adoption}{High- and low-adoption countries} & Report shorthand for countries in the top fifth (Q5) versus bottom fifth (Q1) of AI adoption reach (unless another adoption metric is specified). \\
  \glosstarget{ilostat}{ILOSTAT} & The International Labour Organization's global database of national employment shares by occupation (ISCO-08) \citep{ilo2025ilostat}. \\
  \glosstarget{isco}{ISCO-08} & International Standard Classification of Occupations (2008): the ILO's global occupation taxonomy, used in ATLAS 2.0 to compare workplace AI use against national employment. \\
  \glosstarget{k_anonymity}{k-anonymity (and materiality thresholds)} & A privacy rule suppressing any conversation cluster with fewer than $k = 10$ unique users. Geographic and occupational reporting applies higher minimum user counts to filter out segments that may be driven by noise or economically insignificant topics. \\
  \glosstarget{lifecycle_cohort}{Lifecycle (age) vs.\ generational (cohort) effects} & Whether age differences in AI use reflect a temporary life stage (e.g., schooling or retirement) or durable habits that a birth cohort carries as it ages. \\
  \glosstarget{penetration_adj}{Local Penetration Adjustment} & Scaling Gemini App counts by Google's estimated local share of standalone AI assistant traffic (via \citealp{sensortower2026app} and \citealp{statcounter2026aichatbot}) so cross-country comparisons reflect market-wide conversational AI rather than Google product popularity. \\
  \glosstarget{location_quotient}{Location quotient (specialization multiplier)} & A ratio comparing an occupation's share of work conversations in a region to its share in a broader continental or global benchmark (1.0x = average). \\
  \glosstarget{lorenz}{Lorenz Curve} & A curve plotting cumulative AI usage against cumulative population or employment to illustrate concentration relative to an equal 45-degree line. \\
  \glosstarget{blue_collar}{Manual Roles / Blue-Collar Roles (ISCO)} & Physical and hands-on occupations covering trades, agriculture, machine operation, and elementary labor (ISCO-08 major groups 6--9). \\
  \glosstarget{multimodal}{Multimodal} & AI conversations combining text or voice prompts with visual or file inputs, such as camera photos, images, or uploaded documents. \\
  \glosstarget{octo}{OCTO} & Observation Clustering and Taxonomy Organisation: Google DeepMind's automated pipeline that groups de-identified conversation summaries into clusters and maps them to statistical taxonomies. \\
  \glosstarget{oews}{OEWS} & Occupational Employment and Wage Statistics: the US Bureau of Labor Statistics program providing national employment counts across detailed civilian occupations \citep{bls2025oews}. \\
  \glosstarget{onet}{O*NET} & The US Department of Labor's Occupational Information Network database cataloging occupations, their specific tasks, and cross-occupation work activities \citep{onet2026database}. \\
  \glosstarget{onet_domains}{O*NET Content Model domains} & Five high-level work categories in O*NET used to characterize AI concentration: Mental Processes, Complex \& Technical Work Output, Information Input, Interacting With Others, and Physical \& Manual Work Output. \\
  \glosstarget{onet_work_activities}{O*NET Work Activities (DWAs, IWAs, GWAs)} & O*NET's three-tier hierarchy of cross-occupation activities: Detailed Work Activities (2,083 specific activities), Intermediate Work Activities (332 broader functions), and Generalized Work Activities (41 economy-wide categories). \\
  \glosstarget{parity_ratio}{Parity Ratio (AI usage intensity)} & A group's share of AI conversations divided by its share of employment, population, or baseline conversations (1.0x = parity; above 1.0x = over-represented). \\
  \glosstarget{productive_household}{Productive household tasks} & Unpaid non-work activities satisfying \citeauthor{reid1934economics}'s (\citeyear{reid1934economics}) third-person criterion: tasks a household could theoretically pay someone else to perform (e.g., household management, DIY repair, purchase research). \\
  \glosstarget{rogers}{Rogers' early-majority threshold (16\%)} & The benchmark in Everett \citeauthor{rogers1962diffusion}'s (\citeyear{rogers1962diffusion}) \textit{Diffusion of Innovations} where cumulative adoption passes innovators (2.5\%) and early adopters (13.5\%), entering mainstream uptake. \\
  \glosstarget{subnational_regions}{Sub-national regions (Admin-1, NUTS2, NUTS3)} & Nested sub-national geographic tiers: Admin-1 (first-level states, provinces, or metro areas worldwide), NUTS2 (Eurostat intermediate regions), and NUTS3 (smaller Eurostat local districts). \\
  \glosstarget{synthetic_validation}{Synthetic validation} & Evaluating classifier accuracy on artificially generated, ground-truth-labeled prompts designed to mimic real-world queries without exposing private user data (introduced in ATLAS 1.0). \\
  \glosstarget{task_fit}{Task fit (appropriate technology)} & How well AI's current capabilities match an economy's occupational structure, skills, languages, and daily tasks---grounded in the economic concept of appropriate technology \citep{basu1998appropriate, acemoglu2001productivity}. \\
  \glosstarget{tokens}{Tokens} & Standard units of text (roughly words or word fragments) processed as input and output, used to measure conversation length. \\
  \glosstarget{turns}{Turns} & Individual back-and-forth user messages within a single AI conversation. \\
  \glosstarget{white_collar}{White-Collar Roles (ISCO)} & Occupations covering managers, professionals, technicians, clerical staff, and service and sales (ISCO-08 major groups 1--5). Office and professional occupations refer to groups 1--4 in particular.  \\
  \glosstarget{work_activities}{Work Activities} & See \hyperlink{gloss:onet_work_activities}{O*NET Work Activities (DWAs, IWAs, GWAs)}. \\
\end{longtable}
}

\end{document}